\documentclass[aps,prb,reprint,amsmath,amssymb,superscriptaddress,floatfix,nofootinbib]{revtex4-2}

\usepackage[T1]{fontenc}
\usepackage{graphicx,bm,booktabs,tikz}
\usepackage{braket}
\definecolor{sea}{HTML}{216187}
\definecolor{lightblue}{HTML}{9DC3E6}
\definecolor{midblue}{HTML}{7598C0}
\definecolor{deepblue}{HTML}{1F4E79}
\definecolor{ink}{HTML}{152E44}
\definecolor{gridline}{HTML}{D4E1EA}
\definecolor{windTwo}{HTML}{FFAECC}
\definecolor{windThree}{HTML}{C41B60}
\tikzset{
 edclosed/.style={draw=midblue!80,line width=.32pt,line join=round},
 edopen/.style={draw=midblue!75,line width=.32pt,dash pattern=on 2pt off 1.6pt},
 edwind1/.style={fill=white,draw=ink!80,line width=.26pt},
 edwind2/.style={fill=windTwo,draw=none},
 edwind3/.style={fill=windThree,draw=none},
 edwind4/.style={fill=black,draw=none}}
\usepackage[colorlinks=true,linkcolor=sea,citecolor=sea,urlcolor=sea]{hyperref}

\newcommand{\bk}{{\vec k}}

\DeclareRobustCommand{\sitepos}{\mathbf R}
\DeclareRobustCommand{\torustau}{\tau}

\makeatother

\begin{document}
\raggedbottom

\title{A Lattice Representation of the Laughlin Liquid}

\author{Carolina Paiva}
\affiliation{Raymond and Beverly Sackler School of Physics and Astronomy, Tel Aviv University, Tel Aviv, Israel}
\author{Raquel Queiroz}
\email{raquel.queiroz@columbia.edu}
\affiliation{Department of Physics, Columbia University, New York, NY 10027, USA}
\affiliation{Center for Computational Quantum Physics, Flatiron Institute, New York, New York 10010, USA}

\begin{abstract}
We construct the $\nu=1/3$ Laughlin ground space on a torus from the first Haldane pseudopotential $V_1$, without assuming a trial wavefunction. For this, we construct a minimal triangular lattice and enlarge its unit cell to enclose three flux quanta, so that it contains one electron on average. At each site an electron may occupy any of three projected cell natural orbitals with angular momentum $m=0,1,2$, which we call \emph{bubbles}. Bubbles in different cells overlap, because the nonzero Chern number forbids an orthonormal basis of exponentially localized orbitals. In the Laughlin state, their relative occupations become highly correlated.  Remarkably, these correlations take the form of local and global rules determined by $V_1$ and the single-particle orbital overlaps. We find that, in the lattice, an electron in the $m=0$ bubble excludes both $m=1$ and $m=2$ occupations on the same site, but $m=1$ and $m=2$ can be occupied together. With one site per electron,  these two local rules leave exponentially many states. However, $V_1$ also requires pair amplitudes to cancel coherently across the lattice. Together, these conditions enforce a cubic zero wherever two electrons meet and leave only the three Laughlin states, which are thus the exact zero modes of a frustration-free lattice Hamiltonian. In this representation, the Laughlin state can be interpreted as a \emph{bubbling liquid}, in which each site fluctuates among five orbital occupations: it can be empty (a holon), singly occupied in any of the three bubbles, or doubly occupied (a doublon), in a fully correlated manner which leaves the density uniform. Analogous pair constraints can be obtained from the single-particle wavefunctions even beyond the lowest Landau level, such as in Chern bands.
\end{abstract}

\maketitle

\newif\ifshowmaincontents
\showmaincontentsfalse
\ifshowmaincontents
  \begingroup
  \makeatletter
  \let\l@title\@gobbletwo
  \let\l@abstract\@gobbletwo
  \let\l@subsubsection\@gobbletwo
  \makeatother
  \tableofcontents
  \endgroup
\fi

\section{Introduction}

Fractional quantum Hall liquids show that repulsive interactions can organize electrons into states with a fractionally quantized Hall response~\cite{Tsui_1982} and excitations carrying fractional charge~\cite{Laughlin_1983} and obeying fractional statistics~\cite{Arovas_1984}. In the lowest Landau level (LLL), the Laughlin state at filling $\nu=1/3$ encodes the correlation hole around each electron through a cubic zero when two electrons coincide~\cite{Laughlin_1983,Haldane_Rezayi_1985}. Flux attachment describes the same correlations by binding three flux quanta to each electron to form a composite boson~\cite{Girvin_MacDonald_1987,Zhang_1989,Read_1989}, or two to form a composite fermion~\cite{Jain_1989}. Fractional Hall phases can also emerge in partially filled Chern bands~\cite{Neupert_2011,Sheng_2011,Regnault_2011}, with experimental evidence in twisted bilayer MoTe$_2$~\cite{Cai_2023,Zeng_2023,Park_2023,Xu_2023} and rhombohedral multilayer graphene~\cite{Lu_2024}. There, exact Laughlin-like wavefunctions rely on special properties of the band and the interaction that a generic lattice model need not have~\cite{Ledwith_2020,Jie_2021,Crepel_2023,Parker_2023,Herzog_2026,Zhao_2026}. This suggests looking for a description that does not rely on a particular wavefunction. We ask to what extent local constraints on the electrons can determine the entire ground space of a fractional Hall liquid.

\begin{figure}[!b]
    \centering
    \includegraphics[width=\columnwidth]{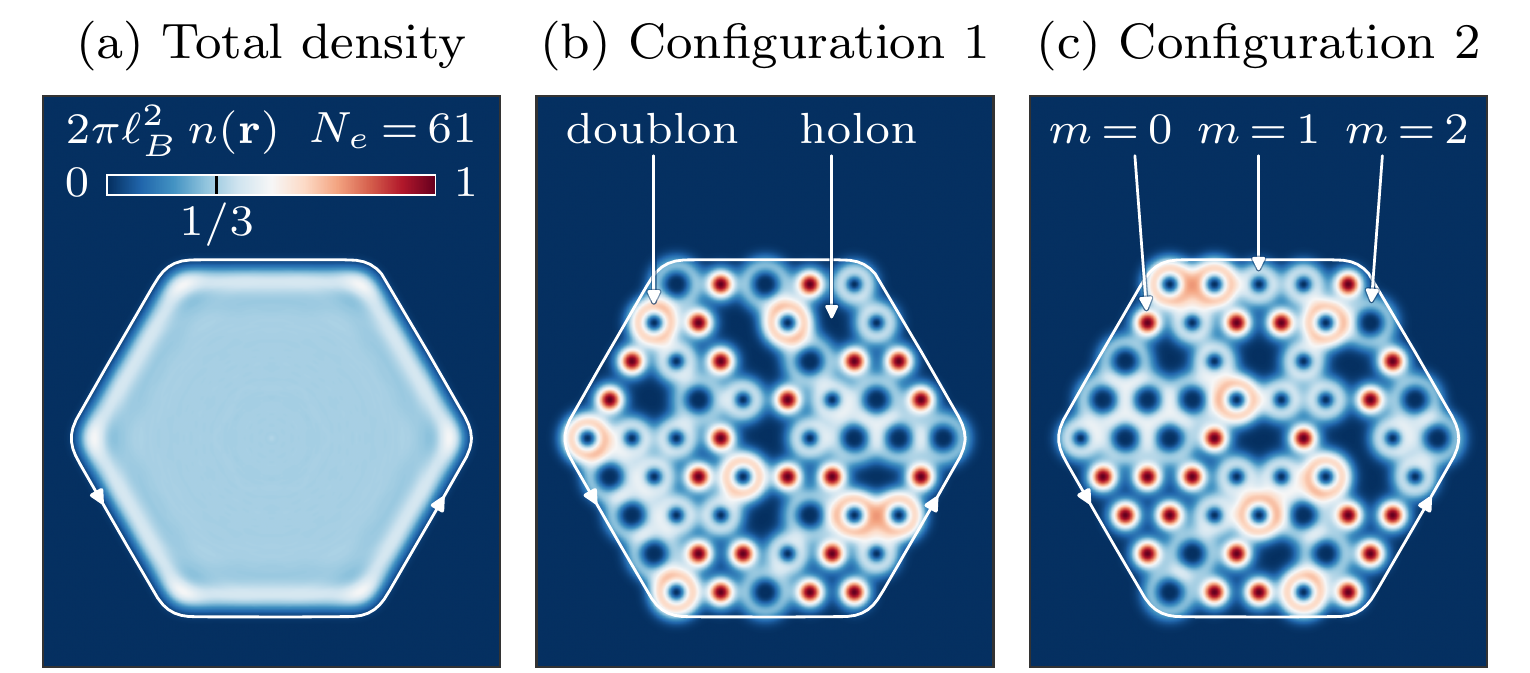}
    \caption{\textbf{The Laughlin state as a bubbling liquid.} (a) Local filling $2\pi\ell_B^2 n(\mathbf r)$ of 61 electrons in a soft hexagonal potential. We minimize the confinement energy over 168 Laughlin edge states and evaluate matrix elements and density by Monte Carlo. Corner rounding depends on this basis. The white contour marks filling $1/30$ and the arrows indicate edge chirality. (b),(c) Two illustrative arrangements on 61 triangular-lattice sites, each with seven holons and seven doublons. Labels identify a holon and a doublon in (b) and the three single occupations in (c). Colors show the one-electron density of the Slater determinant for each arrangement, including bubble overlaps. The contour is from (a).}
    \label{fig:bubbling_liquid}
\end{figure}

\begin{table*}[t]
\caption{\textbf{Number of independent states at $\nu=1/3$ ($N_e\geq3$).} On sublattice $A$, we count the zero modes of $\mathcal R_A^{\mathrm L}+\mathcal R_A^{\mathrm G}$ by imposing the two local rules and adding the three global rules one at a time. On the full lattice, $\mathcal R_A^{\mathrm L}+\mathcal R_B^{\mathrm L}+\mathcal R_C^{\mathrm L}$ imposes only the two local rules. Both frustration-free lattice Hamiltonians select the same three Laughlin states.}
\label{tab:lattice_constraints}
\centering
\small
\setlength{\tabcolsep}{1.2pt}
\renewcommand{\arraystretch}{1.37}
\newcommand{\stacktwo}[2]{\begin{tabular}[c]{@{}l@{}}#1\\#2\end{tabular}}
\begin{tabular*}{\textwidth}{@{\extracolsep{\fill}}lllccccc@{}}
\toprule
Rule & Pairs & Condition at $\mathbf R$ & Eq. & Large-$N_e$ scaling & $N_e=3$ & $N_e=12$ & $N_e=64$\\
\midrule
\multicolumn{3}{@{}l}{\textbf{Full Landau level}} & \eqref{eq:dual_many_body_expansion} & $(27/4)^{N_e}/\sqrt{N_e}$ & 84 & $ 1\,251\,677\,700$ & $\mathord{\simeq}\,7.26\times10^{51}$\\
\midrule
\multicolumn{8}{@{}l}{\textbf{Sublattice $A$ ($ 3\Phi_0$ per unit cell)}} \\[1pt]
\stacktwo{\phantom{$+\;$}Local rule 1}{$+\;$Local rule 2} &
\stacktwo{$ 01$}{$ 02$} &
\stacktwo{$\mathcal W(z_{\mathbf R})|\Psi\rangle=0$}{$\mathcal W'(z_{\mathbf R})|\Psi\rangle=0$} & \eqref{eq:local_exclusion} &
$5^{N_e}/\sqrt{N_e}$ & 45 & $ 44\,241\,261$ & $\mathord{\simeq}\,4.27\times10^{43}$\\[3pt]
$+\;$Global rule 1 & $ 03,12$ & $\mathcal W''(z_{\mathbf R})|\Psi\rangle=0$ & \eqref{eq:kappa_cancellation} & $ 3^{N_e}$ & 27 & $ 531\,441$ & $\mathord{\simeq}\,3.43\times10^{30}$\\
$+\;$Global rule 2 & $ 04,13$ & $\mathcal W^{(3)}(z_{\mathbf R})|\Psi\rangle=0$ & \eqref{eq:higher_global_rules} & $\geq 4$ & 9 & 4 & 4\\
$+\;$Global rule 3 & $ 05,14,23$ & $\mathcal W^{(4)}(z_{\mathbf R})|\Psi\rangle=0$ & \eqref{eq:higher_global_rules} & $ 3$ & 3 & 3 & 3\\
\midrule
\multicolumn{8}{@{}l}{\textbf{Full lattice $A\cup B\cup C$ ($\Phi_0$ per unit cell)}} \\
Translation & $ 01,02$ & Local rules 1 and 2 & \eqref{eq:local_rule_kernel} & $ 3$ & 3 & 3 & 3\\
\bottomrule
\end{tabular*}
\end{table*}

Part of the answer is known. On the plane, when an electron of the $\nu=1/3$ Laughlin liquid occupies the central orbital at a given point, the next two angular momentum orbitals around that point are empty~\cite{Ortiz_2013,Johri_2016}. This is the correlation hole in Haldane's formulation, a group of orbitals around a point that are unavailable to other electrons~\cite{Haldane_2023,Zhu_2026}. Pair-annihilation constraints also determine the zero modes of pseudopotentials in second quantization~\cite{Ortiz_2013,Chen_Seidel_2015,Mazaheri_2015}, and squeezing rules and recursion relations determine the occupation-number expansions of model states~\cite{Bernevig_Haldane_2008,Bernevig_Regnault_2009}. However, the exclusions around one point do not determine the liquid. They specify which occupations are forbidden there, but not how the amplitudes at different points are related. On a torus, these relations must also account for the threefold ground-state degeneracy characteristic of the Laughlin topological order. Pair constraints imposed at every site of a lattice are known to select the Laughlin states~\cite{Herzog_2026,Zhao_2026}. The question is then how few single-particle orbitals are enough, and what is needed besides the exclusions.

In Kitaev's toric code, commuting local  projectors select a topologically ordered ground space~\cite{Kitaev_2003}. With on-site $U(1)$ symmetry, however, such finite-range lattice models have zero Hall conductance~\cite{Kapustin_Fidkowski_2020}. In our construction, orbitals at different sites overlap, so the local constraints generally do not commute. This overlap is unavoidable for a complete set of exponentially localized Wannier orbitals in the LLL, whose nonzero Chern number obstructs orthonormality~\cite{Brouder_2007,Vanderbilt_2012}. The Laughlin states nevertheless minimize all these terms simultaneously, a property we will exploit to construct our frustration-free lattice Hamiltonians.

Here we show that, with one site per electron, the two local rules leave exponentially many states. Three additional global rules relate pair amplitudes across sites. On a torus with $N_\phi=3N_e$ and $N_e\geq3$, these five rules select precisely the three Laughlin ground states. The count uses neither a trial wavefunction nor an assumption about the energy gap. We describe the LLL with overlapping orbitals centered on an auxiliary triangular lattice, which we call \emph{bubbles}, and expand the many-electron state in the orbitals dual to them. We partition the auxiliary lattice into three equivalent sublattices of $N_e$ sites each.

Our starting point is the construction of cell natural orbitals (CNOs), which uses the band projector and a real-space cut to identify orbitals concentrated around a chosen position~\cite{mahalingam_2026,Nish_2026}. In the LLL, we center these cuts on the sites of the auxiliary triangular lattice.

The bubbles are the normalized LLL projections of these CNOs.
For a circular cut on the plane, they are angular-momentum orbitals about the center of the cut, labelled by $m$.

For zero modes of the first Haldane pseudopotential $V_1$~\cite{Haldane_1983,Trugman_1985}, an electron in the central bubble $m=0$ excludes a second electron from the $m=1$ and $m=2$ bubbles. The $m=1$ and $m=2$ bubbles can be occupied together provided the amplitudes for removing the $ 12$ and $ 03$ pairs cancel with the weights fixed by $V_1$. 
The first three bubbles therefore admit five local occupations: an empty site (\emph{holon}), a single electron in any of the three orbitals, or a pair in the $m=1$ and $m=2$ bubbles (\emph{doublon}). The state is a \emph{bubbling liquid}, in which each site fluctuates among these occupations. The fluctuations preserve the correlation hole, since a doublon can form only where the center is empty. At uniform filling $\nu=1/3$, the three bubbles at a site contain one electron on average, so holons and doublons are equally likely. 
Their common probability $p$ ($p\simeq0.1225$ for 64 electrons) fixes the probabilities of all five local occupations and the coefficient of $r^6$ in the pair distribution at short distances. Figure~\ref{fig:bubbling_liquid} shows the calculated density of a confined Laughlin droplet and illustrative arrangements of these allowed occupations.

On a single sublattice $A$, three bubbles per site give $3N_e=N_\phi$ orbitals. This is the smallest possible single-particle basis for the Laughlin ground space. Indeed, every normalized LLL orbital has mean occupation $1/3$ in the equal mixture of the three ground states (Sec.~\ref{sec:local_occupation_probabilities}). 
When these orbitals span the LLL, we can expand each $m=3$ bubble in the $m=0,1,2$ bubbles across $A$. Substituting this expansion into the pair constraint gives the first global rule. In this rule, the amplitude for removing an allowed pair at one site is fixed by a coherent sum of amplitudes for removing the two electrons at different sites across the lattice. In the dual basis, the rules become exact relations between the expansion coefficients, despite the overlaps. 
With this rule, the $3^{N_e}$ amplitudes with one electron per site determine every amplitude with holons and doublons. Two further global rules tie these amplitudes together until only three remain.
On the full lattice, with one site per flux quantum, it suffices to impose the two local rules on $A$, $B$, and $C$. The price is an overcomplete set of $3N_\phi$ bubbles for the same $N_\phi$-dimensional LLL. Consider, for example, the $01$ exclusion at a site of $B$. It sets the amplitude for removing two electrons from the $m=0$ and $m=1$ bubbles at that site to zero. Each of these bubbles is a superposition of orbitals on different sites of $A$. In this basis the same exclusion requires a weighted sum of pair-removal amplitudes across $A$ to vanish. Taken together, the local rules on the three sublattices enforce all three global rules on $A$ (Sec.~\ref{sec:full_lattice_vs_one_sublattice}). Both constructions select the same three Laughlin states (Table~\ref{tab:lattice_constraints}).\par With all but one electron held fixed, the zeros and magnetic boundary conditions of the remaining orbital allow us to reconstruct the three Laughlin wavefunctions, with the three remaining zeros identifying the superposition. 

Removing an electron from a central bubble leaves its correlation hole in the remaining state. This hole can separate into three quasiholes, each carrying charge $e/3$ when well separated and screened. In the incompressible phase, the St\v{r}eda response follows from counting the orbitals missed by the bubbles. 
In a filled level, one additional orbital accommodates one electron. In the Laughlin liquid, an electron and its correlation hole require three.

To formulate the two local rules and all three global rules,
we need only local orbitals, their overlaps, and the projected interaction. All three are defined in a Chern band, so we can test for analogous constraints even when the many-electron wavefunctions are unknown. In a companion paper, we apply this construction to fractional Chern insulators in twisted MoTe$_2$~\cite{Queiroz_FCI_dual}.

The paper is organized as follows. Section~\ref{sec:local_orbitals} introduces the local orbitals, and Sec.~\ref{sec:local_correlations_exclusion_rules} derives the local and global rules from the interaction. Section~\ref{sec:global_compatibility_electronic_organization} reconstructs the three Laughlin states on a single sublattice. Section~\ref{sec:choice_sublattice} shows why the choice of sublattice is arbitrary and why the local rules suffice on the full lattice. Section~\ref{sec:fractionalization_hall_response} discusses fractionalization and the Hall response, and Sec.~\ref{sec:discussion} discusses extensions to other fractional states and Chern bands.

\section{Local orbitals in the lowest Landau level}
\label{sec:local_orbitals}

We consider $N_e$ spin-polarized electrons confined to the LLL on a torus threaded by $N_\phi$ magnetic flux quanta, and work in the Landau gauge throughout. We place the centers of the local orbitals on an auxiliary triangular lattice with primitive vectors $\mathbf a_1,\mathbf a_2$, lattice spacing $a=|\mathbf a_1|$, and one magnetic flux quantum per unit cell, $|\mathbf a_1\times\mathbf a_2|=2\pi\ell_B^2$. The magnetic translations along these vectors commute, allowing a magnetic-Bloch description (see Appendix~\ref{app:ll-gauge}). For a torus aligned with the primitive lattice vectors, we take $\mathbf L_i=N_i\mathbf a_i$, so that $N_1N_2=N_\phi$. Under magnetic translation by a torus period $\mathbf L_i$, an electron acquires the phase $e^{i\varphi_i}$ [Eq.~\eqref{eq:app-torus-boundary-conditions}]. The lattice sites are $\mathbf R=n_1\mathbf a_1+n_2\mathbf a_2$. This auxiliary lattice is a choice of representation, not a microscopic lattice or an assumed electronic density pattern. For $N_1$ and $N_2$ multiples of three, the centers separate into three sublattices $A,B,C$, corresponding respectively to $n_1-n_2=0,1,2$ modulo three [Fig.~\ref{fig:CNO_LLL}(e)]. Each contains $N_\phi/3$ sites with Wigner--Seitz cells of area $6\pi\ell_B^2$, so that at filling $\nu=1/3$ there is one electron per sublattice cell on average. Retaining three orbitals at each site of $A$ therefore gives $N_\phi$ orbitals in total. Their completeness is established below. More generally, the three sublattices are well defined whenever both torus periods are vectors of $A$, so that the periodic boundary conditions preserve the sublattice labels, as on the 64-electron torus with $\mathbf L_1=8(\mathbf a_1+\mathbf a_2)$ and $\mathbf L_2=8(2\mathbf a_2-\mathbf a_1)$.

On the torus, the elementary magnetic translations of all electrons are~\cite{Haldane_translations_1985}
\begin{equation}
\hat T_i
=
\prod_{j=1}^{N_e}
t_j\left(\frac{\mathbf L_i}{N_\phi}\right),
\qquad i=1,2,
\label{eq:many_body_magnetic_translations}
\end{equation}
where $t_j$ acts on the coordinate of the $j$th electron (see Appendix~\ref{app:ll-gauge}).
For $\mathbf L_i=N_i\mathbf a_i$ and $N_\phi=N_1N_2$, the translations of all electrons by a lattice vector are
\begin{equation}
\hat T(\mathbf a_1)=\hat T_1^{N_2},
\qquad
\hat T(\mathbf a_2)=\hat T_2^{N_1}.
\label{eq:sublattice_translations}
\end{equation}

\subsection{Local orbital construction}
\label{sec:local_orbital_construction}

\begin{figure}[t]
    \centering
    \includegraphics[width=\columnwidth]{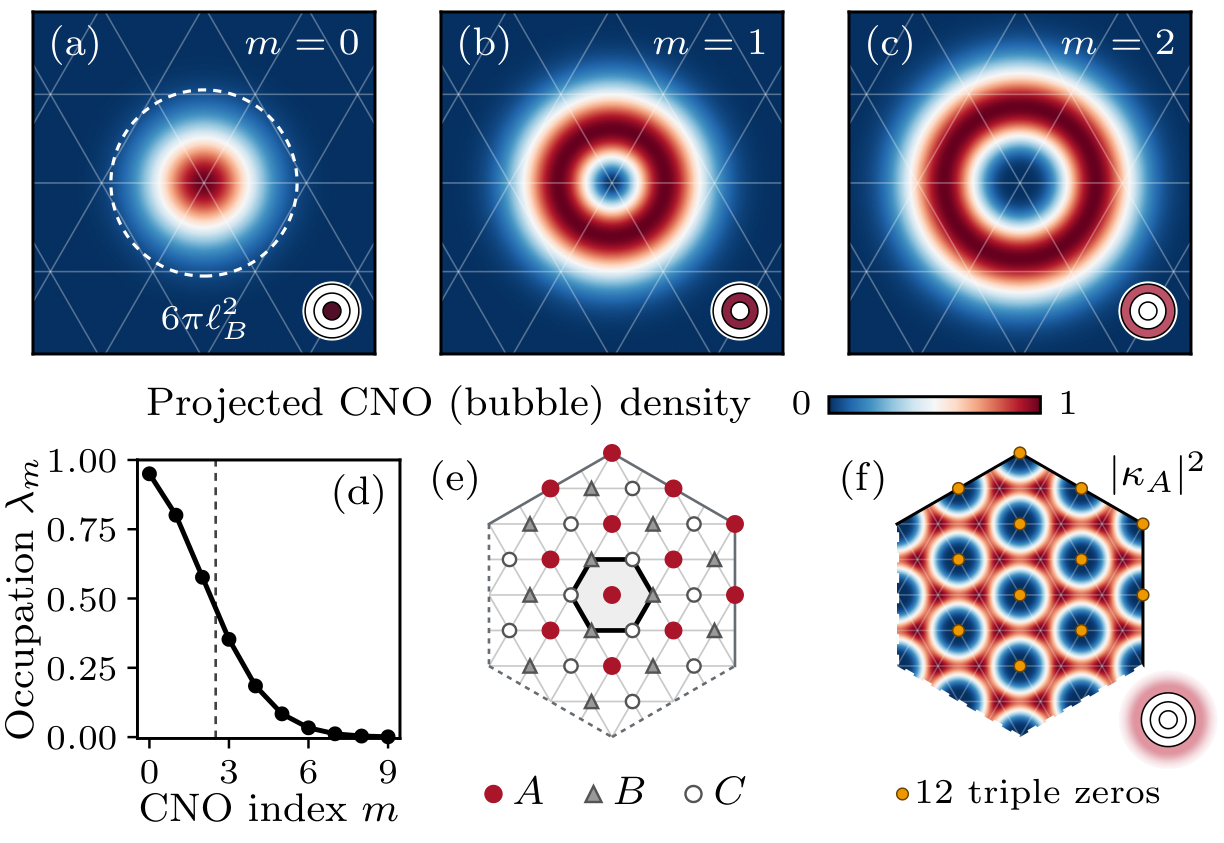}
    \caption{\textbf{Local orbitals in the lowest Landau level.} (a)--(c) Peak-normalized densities of the first three projected cell natural orbitals (CNOs) for a disk of area $6\pi\ell_B^2$ (dashed). Symbols mark the occupied orbital. (d) Probability $\lambda_m$ of finding the electron inside the disk. (e) The $6\times6$ torus has twelve sites per sublattice. The outlined cell of $A$ and the disk each enclose three flux quanta. At the origin and zero twists, the projected CNOs of the cell and disk have squared overlaps above $0.9998$ for $m=0,1,2$. (f) The pair rules use normalized periodized angular-momentum orbitals. At zero twists, the 36 bubbles with $m=0,1,2$ on $A$ span 35 states. The missing state $\ket{\kappa_A}$ (halo) has a triple zero at each gold dot. Its density is normalized to its maximum.}
    \label{fig:CNO_LLL}
\end{figure}

The nonzero Chern number of the LLL obstructs an orthonormal Wannier basis that is exponentially localized in the thermodynamic limit~\cite{Thouless_1984}. We can nevertheless identify the LLL states most concentrated near a given center. Let $\hat P$ project onto the LLL and $\Pi_{\mathbf R}$ onto a region centered at $\mathbf R$, which we call the cut. Cell natural orbitals (CNOs)~\cite{mahalingam_2026,Nish_2026} are the normalized eigenstates $\ket{\tau_{\mathbf R m}}$ of $\Pi_{\mathbf R}\hat P\Pi_{\mathbf R}$ with eigenvalues $\lambda_0\geq \lambda_1\geq \lambda_2 \geq \dots \geq 0$. Each CNO is confined to the cut, and its projection into the LLL has norm $\sqrt{\lambda_m}$. For any cut, including the hexagonal cell that tiles the torus, we define the \emph{bubble} associated with each $\lambda_m>0$ by
\begin{equation}
    \ket{\gamma_{\mathbf R m}}
    =\frac{\hat P\ket{\tau_{\mathbf R m}}}{\sqrt{\lambda_m}},
    \quad
    \hat P\Pi_{\mathbf R}\hat P\ket{\gamma_{\mathbf R m}}
    =\lambda_m\ket{\gamma_{\mathbf R m}}.
    \label{eq:cno_eigenproblem}
\end{equation}
The index $m$ orders the bubbles by decreasing probability $\lambda_m$ of finding the electron inside the cut.

We compare the hexagonal Wigner--Seitz cell of $A$ with a disk of the same area [Fig.~\ref{fig:CNO_LLL}(a,e)]. The disk has radius $r_c=\sqrt{6}\ell_B$ and weight $w(r)=\Theta(r_c-r)$ (Appendix~\ref{app:hard_cut}). For the circular cut on the plane, rotational symmetry makes the bubbles in Eq.~\eqref{eq:cno_eigenproblem} the LLL angular-momentum orbitals centered at $\mathbf R$~\cite{MacDonald_1994}. Writing $z=x+iy$ and $z_{\mathbf R}=R_x+iR_y$ for the complex coordinates of $\mathbf r$ and $\mathbf R$, respectively, the bubbles satisfy
\begin{equation}
    \gamma_{\sitepos m}(z)
    =
    \frac{1}{\sqrt{m!}}
    \left(\frac{z-z_{\sitepos}}{\sqrt{2}\ell_B}\right)^m
    \gamma_{\sitepos 0}(z),
    \label{eq:bubble_wavefunctions}
\end{equation}
up to a choice of orbital phases. Their occupations inside the circular cut~\cite{Rodriguez_Sierra_2009} are
\begin{equation}
    \lambda_m
    =
    1-e^{-3}
    \sum_{k=0}^{m}\frac{3^k}{k!},
    \qquad
    \sum_{m=0}^{\infty}\lambda_m=3,
    \label{eq:CNO_planar_spectrum}
\end{equation}
as derived in Appendix~\ref{app:hard_cut}. Since $\lambda_m$ sum to $3$, a uniform liquid, in which every orbital has mean occupation $1/3$, has one electrons in the disk on average.

Figure~\ref{fig:CNO_LLL}(a)--(c) shows the first three projected CNOs on the torus. The $m=0$ orbital is concentrated at the center, while the $m=1$ and $m=2$ orbitals peak at successively larger distances from the center. For the exact pair rules of Sec.~\ref{sec:local_correlations_exclusion_rules}, we periodize the planar angular-momentum orbitals with the phases set by the boundary twists (Appendix~\ref{app:periodized_bubbles}). Dividing each periodized orbital by its norm $s_{\mathbf R m}$ gives the bubble $\ket{\gamma_{\mathbf R m}}$, with annihilation and creation operators $\gamma_{\mathbf R m}$ and $\gamma^\dagger_{\mathbf R m}$, respectively. From this point onward, $\ket{\gamma_{\mathbf R m}}$ denotes these normalized periodized orbitals.

Bubbles centered at different sites generally overlap. On the plane, bubbles centered at the same site are mutually orthogonal because they carry different angular momenta. On the torus, a threefold rotation about the lattice site $\sitepos$ remains a symmetry whenever the torus periods and boundary twists are compatible with it. Under this rotation the bubble $\ket{\gamma_{\sitepos m}}$ gets the phase $e^{-2\pi i m/3}$, up to a factor common to all $m$ (Appendix~\ref{app:bubble_orthogonality}). Two bubbles $m$ and $m'$ at the same site have different rotation eigenvalues, and are therefore orthogonal, whenever $m-m'$ is not a multiple of $3$. In particular, under these symmetry conditions, the bubbles with $m=0,1,2$ are mutually orthogonal.

\subsection{Missing delocalized state}
\label{sec:kappa_construction}

The $m=0,1,2$ bubbles at the $N_\phi/3$ sites of sublattice $A$ are as numerous as the states of the LLL, but they can miss one of them. A set of $N_\phi$ bubbles spans the LLL if and only if its overlap matrix is invertible. We label the retained bubbles by $\alpha=(\mathbf R,m)$ and $\beta=(\mathbf R',m')$, with $\mathbf R,\mathbf R'\in A$ and $m,m'\in\{0,1,2\}$. Their overlap matrix is
\begin{equation}
S_{\alpha\beta}=\braket{\gamma_\alpha|\gamma_\beta}=\{\gamma_\alpha,\gamma_\beta^\dagger\}.
\label{eq:overlap_equation}
\end{equation}

\begin{figure}[!t]
    \centering
\includegraphics[width=\columnwidth]{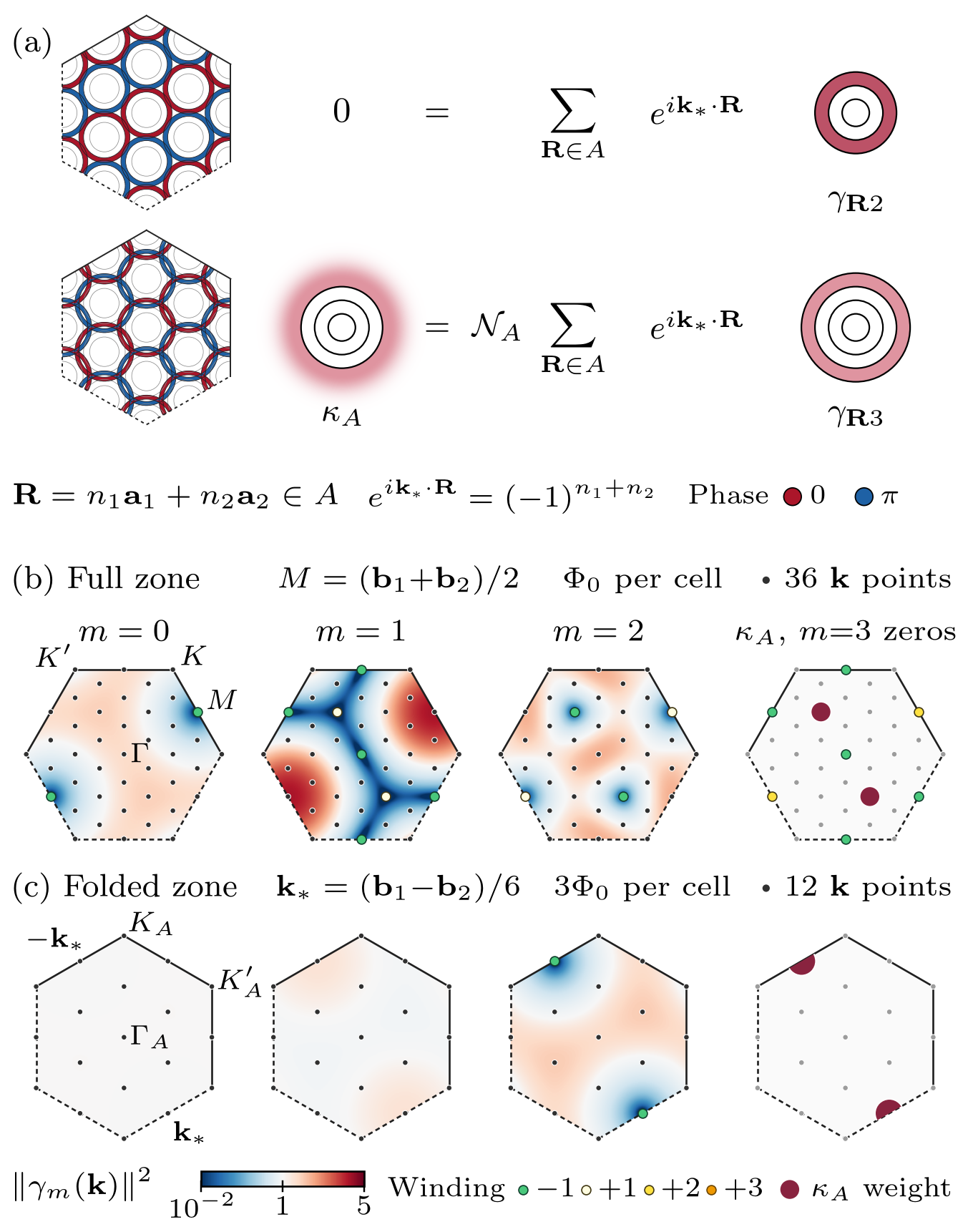}
\caption{\textbf{The missing delocalized state in real and momentum space.} The $6\times6$ torus at zero twists. (a) With the same phases (red $0$, blue $\pi$), the $m=2$ sum vanishes and the normalized $m=3$ sum gives $\ket{\kappa_A}$. The bubbles on $A$ indicate the planar root-mean-square radii $\sqrt{2(m+1)}\,\ell_B$. (b) Burgundy marks the weight $1/2$ of $\ket{\kappa_A}$ at each of the two full-zone momenta $\pm(\mathbf b_1-\mathbf b_2)/6$. (c) The 36 full-lattice momenta fold to twelve on $A$. The two burgundy semicircles mark a single point of total weight one at the folded momentum $\mathbf k_*$. Equivalent boundary points are counted once. Colors give squared Bloch-sum norms per site on a log scale, with white at one. Windings in (b) are measured counterclockwise relative to a smooth local Bloch state. At the $m=2$ zero in (c), the winding $-1$ is that of the determinant of the $m=0,1,2$ Bloch sums expressed in the local $m=0,1,3$ basis. Last-column winding markers refer to the $m=3$ Bloch sums.}
\label{fig:kappa_bloch_sum}
\end{figure}

On the $6\times6$ triangular torus at zero boundary twists, the $m=0$ bubbles at the 36 sites of the full lattice span only 35 states, because their Bloch sum at $\mathrm M$ vanishes~\cite{Perelomov_1971,Rashba_1997} (Appendix~\ref{app:kappa_bloch_sum}) [Fig.~\ref{fig:kappa_bloch_sum}(b)]. With $\Gamma$ at $\mathbf k=0$, the edge midpoint $\mathrm M=(\mathbf b_1+\mathbf b_2)/2$ is a full-zone representative of the reduced momentum $\mathbf k_*=(\mathbf b_1-\mathbf b_2)/6$, where $\mathbf a_i\cdot\mathbf b_j=2\pi\delta_{ij}$. For $\mathbf R\in A$, $e^{\pm i\mathbf k_*\cdot\mathbf R}=(-1)^{n_1+n_2}$.

The 36 bubbles obtained by taking $m=0,1,2$ at each of the twelve sites of $A$ also span $35$ states (Appendix~\ref{app:bubble_completeness}). Each of the twelve momenta of the reduced Brillouin zone contains three LLL states and three Bloch sums, one for each $m$. The sums are independent at eleven momenta, but at the folded momentum $\mathbf k_*$ the $m=2$ sum vanishes (Appendix~\ref{app:kappa_bloch_sum}), giving the single linear dependence among the $m=2$ bubbles [Fig.~\ref{fig:kappa_bloch_sum}(c)].  At this momentum, the $m=0$ and $m=1$ Bloch sums give two independent states. The zero of the $m=2$ sum in Fig.~\ref{fig:kappa_bloch_sum}(c) gives the single linear dependence among the $m=2$ bubbles. The missing delocalized state $\ket{\kappa_A}$ is orthogonal to all $36$ retained bubbles
\begin{equation}
\braket{\gamma_\alpha|\kappa_A}=0.
\label{eq:missing_orbital}
\end{equation}

On this torus, the magnetic sixfold rotation fixes $\mathrm M$ and preserves the folded momentum sector $\mathbf k_*$ (Appendix~\ref{app:kappa_bloch_sum}).
The nonvanishing $m=0,1,3$ Bloch sums at $\mathbf k_*$ have distinct $C_6$ eigenvalues $1$, $e^{-i\pi/3}$, and $-1$, up to a common phase, and are therefore mutually orthogonal. 
The $m=3$ Bloch sum at $\mathbf k_*$ thus supplies the missing state [Fig.~\ref{fig:kappa_bloch_sum}(a)].
\begin{equation}
\begin{aligned}
\sum_{\mathbf R\in A} e^{i\mathbf k_*\cdot\mathbf R}\ket{\gamma_{\mathbf R2}}&=0,\\
\mathcal N_A\sum_{\mathbf R\in A} e^{i\mathbf k_*\cdot\mathbf R}\ket{\gamma_{\mathbf R3}}&=\ket{\kappa_A}.
\end{aligned}
\label{eq:kappa_bloch_sum}
\end{equation}
The magnetic translations in Eq.~\eqref{eq:app-ll-T1T2} fix the phases of the bubbles, and $\mathcal N_A$ fixes the norm to unity (Appendix~\ref{app:kappa_bloch_sum}).

To keep all sites equivalent, we retain all 36 bubbles and add $\ket{\kappa_A}$. These 37 orbitals span the 36-dimensional LLL, with one linear relation among the twelve $m=2$ bubbles. Translating $A$ to $B$ or $C$ carries $\ket{\kappa_A}$ into $\ket{\kappa_B}$ or $\ket{\kappa_C}$, respectively [Eq.~\eqref{eq:kappa_sublattice_covariance}].

\subsection{Linear dependence of the \texorpdfstring{$m\geq 3$}{m >= 3} bubbles}
\label{sec:holomorphic_zeros}

We now establish why at most one orbital can be
missing and express the higher bubbles in the completed set.
The overlaps of an LLL wavefunction with bubbles centered at a point determine the order of a zero of the wavefunction at that point. On the plane, the bubbles in Eq.~\eqref{eq:bubble_wavefunctions} form a complete orthonormal basis of the LLL at fixed $\mathbf R$, so any single-particle LLL wavefunction can be expanded as
\begin{equation}
    \psi(z)
    =
    \gamma_{\sitepos 0}(z)
    \sum_{m=0}^{\infty}
    \frac{c_m}{\sqrt{m!}}
    \left(\frac{z-z_{\sitepos}}{\sqrt{2}\ell_B}\right)^m,
    \label{eq:local_wavefunction_expansion}
\end{equation}
where $c_m=\braket{\gamma_{\sitepos m}|\psi}$. The amplitude $c_m$ is thus proportional to the $m$th derivative of $\psi/\gamma_{\sitepos 0}$ at $\sitepos$. Since the Gaussian orbital $\gamma_{\sitepos 0}(z)$ is nonvanishing, a zero of order at least $q$ at $\mathbf R$ is equivalent to the vanishing of the first $q$ orbital amplitudes,
\begin{equation}
    \psi(z)=O\bigl(|z-z_{\sitepos}|^q\bigr)
    \quad\Longleftrightarrow\quad
    \braket{\gamma_{\sitepos m}|\psi}=0,
    \label{eq:zeros_orbital_exclusion}
\end{equation}
with $m=0,\ldots,q-1$. 

On the torus, the overlap of a wavefunction with a normalized bubble equals its overlap with the corresponding bubble on the plane, integrated over the whole plane, divided by $s_{\mathbf R m}$ (Appendix~\ref{app:periodized_bubbles}). Since $s_{\mathbf R m}>0$, the overlap on the torus vanishes exactly when the one on the plane does, and Eq.~\eqref{eq:zeros_orbital_exclusion} holds on the torus as well.

An orbital orthogonal to the retained bubbles has a zero of order at least three at every site of $A$ [Eq.~\eqref{eq:zeros_orbital_exclusion} and Fig.~\ref{fig:CNO_LLL}]. A nonzero LLL wavefunction on the torus has exactly $N_\phi$ zeros, counted with multiplicity. Since $A$ has $N_\phi/3$ sites, these prescribed zeros exhaust the count. The odd Jacobi theta function $\vartheta_1((z-z_{\mathbf R})/L_1\mid\torustau)$ has a simple zero at $z_{\mathbf R}$ and at each of its periodic images~\cite{Mumford_theta}, where $L_i$ is the complex coordinate of $\mathbf{L}_i$, $L_1>0$ and $\torustau=L_2/L_1$. If such an orbital exists, its holomorphic part in Landau gauge must therefore have the form
\begin{equation}
    f(z)\propto e^{cz}\prod_{\mathbf R\in A}
    \vartheta_1\!\left(\frac{z-z_{\mathbf R}}{L_1}\,\middle|\,\torustau\right)^3 .
    \label{eq:theta_product_A}
\end{equation}
The boundary conditions fix $c$ whenever such
an orbital exists (Appendix~\ref{app:bubble_completeness}).
Any two orbitals with these zeros and the same boundary
conditions have a holomorphic, doubly periodic ratio and are
therefore proportional. Thus, on the $6\times6$ torus at zero boundary twists (Fig.~\ref{fig:kappa_bloch_sum}), $\ket{\kappa_A}$ in Eq.~\eqref{eq:kappa_bloch_sum} is the unique missing state, up to normalization and phase. Its zero at each site of $A$ has order exactly three, so Eq.~\eqref{eq:zeros_orbital_exclusion} gives $\braket{\kappa_A|\gamma_{\mathbf R3}}\neq0$ at every site. Adding a single $m=3$ bubble at any of the twelve sites to the retained bubbles would therefore complete the span. 

A missing state exists if and only if the sum of the positions of the zeros, counting each center three times, agrees modulo the torus periods with the value fixed by the boundary twists in Eq.~\eqref{eq:app-bubble-zero-sum}. For fixed distinct centers this selects a unique pair of boundary twists modulo $ 2\pi$ (Appendix~\ref{app:bubble_completeness}). At all other twists, the retained bubbles form a basis of the LLL. As the twists vary, these $N_\phi$ bubbles form a smooth, periodic family. If their Slater determinant were nonzero everywhere, its normalization would give a global smooth, periodic state of the filled LLL, which is incompatible with its unit Chern number~\cite{Shi_1985}. The zero-sum condition locates this required zero of the determinant.

Whenever $\ket{\kappa_A}$ exists, the $\ket{\gamma_\alpha}$ and $\ket{\kappa_A}$ together span every nonzero periodized bubble with $m\geq3$ at every site of $A$. At the origin, writing $\gamma_m=\gamma_{\mathbf 0m}$, we have
\begin{equation}
\ket{\gamma_m}=C_\kappa^{(m)}\ket{\kappa_A}+\sum_\alpha C_\alpha^{(m)}\ket{\gamma_\alpha}.
\label{eq:third_bubble_projection}
\end{equation}
Here $C^{(m)}_\kappa=\braket{\kappa_A|\gamma_m}$. As in Eq.~\eqref{eq:local_wavefunction_expansion}, $C_\kappa^{(m)*}$ is proportional to the $m$th derivative of $e^{z^2/(4\ell_B^2)}f(z)$ at the origin, with $f(z)$ given by Eq.~\eqref{eq:theta_product_A} (Appendix~\ref{app:bubble_completeness}). The remaining coefficients satisfy $\sum_\beta S_{\alpha\beta}C_\beta^{(m)} =\braket{\gamma_\alpha|\gamma_m}$ and are determined up to the null relation among the $m=2$ bubbles in Eq.~\eqref{eq:kappa_bloch_sum}. We fix this freedom by setting the $\mathbf k_*$ component of the $m=2$ coefficients to zero, $\sum_{\mathbf R\in A}
e^{-i\mathbf k_*\cdot\mathbf R}C_{\mathbf R2}^{(m)}=0$.  With this convention, the single-particle overlaps completely determine $C_\beta^{(m)}$ and, when needed, $C_\kappa^{(m)}$. We can compute these coefficients for any band spanned by the chosen orbitals before specifying the interaction. 

\section{The interaction rules}
\label{sec:local_correlations_exclusion_rules}

The Laughlin states at $\nu=1/3$ have zero energy for the interaction $V_1$. We show that this condition forbids two pairs of orbitals at each site and requires coherent cancellations between pair-removal amplitudes across the lattice. For the equal mixture of the three ground states, a single number fixes the local occupation probabilities and the leading short-distance pair correlation.

\subsection{Zero-energy condition for \texorpdfstring{$V_1$}{V\_1}}

On the plane, a translationally and rotationally invariant two-body interaction projected onto the LLL decomposes into relative angular-momentum channels,
\begin{equation}
    V=\sum_{i<j}\sum_{l=1,3,\ldots}v_l \hat P_l^{(ij)},
    \label{eq:pseudopotentials}
\end{equation}
where $\hat P_l^{(ij)}$ projects electrons $i$ and $j$ onto relative angular momentum $l$, which is odd for spin-polarized electrons, and the Haldane pseudopotential $v_l$ is the energy of a pair in this channel~\cite{Haldane_1983}. We keep the first channel $V_1=v_1\sum_{i<j}\hat P_1^{(ij)}$ with $v_1>0$, which penalizes the term of the wavefunction linear in the separation of two electrons. The Laughlin states at $\nu=1/3$ are exact zero modes of $V_1$ because they vanish at least cubically when two electrons
coincide. On the torus, we use the periodized form of $V_1$ (Appendix~\ref{app:wronskian}). 

To express $V_1\ket{\Psi}=0$ in the bubble basis, we expand the LLL-projected electronic annihilation field about a site $\mathbf R$, as in Eq.~\eqref{eq:local_wavefunction_expansion}, with the operators $\gamma_{\sitepos m}$ in place of the amplitudes $c_m$. On the plane, omitting the common factor $\gamma_{\sitepos0}(z)$, we obtain the holomorphic field
\begin{equation}
    \Gamma(z)=
    \sum_{m\geq 0}\frac{1}{\sqrt{m!}}
    \left(\frac{z-z_{\sitepos}}{\sqrt{2}\ell_B}\right)^m
    \gamma_{\sitepos m}.
    \label{eq:local_field}
\end{equation}
On the torus, the same Gaussian is omitted and the $m$th term acquires the factor $s_{\sitepos m}$, as established in Sec.~\ref{sec:holomorphic_zeros} [Eq.~\eqref{eq:app-local-field-torus}]. 
At $z=z_{\sitepos}$ only the $m=0$ term survives, so removing an electron from the $m=0$ bubble is the same as removing an electron at position $\mathbf R$, up to normalization and phase. On the torus, the $m$th term is multiplied by the bubble norm $s_{\sitepos m}$ of Sec.~\ref{sec:local_orbital_construction}.

The product $\Gamma(z_1)\Gamma(z_2)$ removes two electrons, at $z_1$ and $z_2$. In terms of their midpoint $z=(z_1+z_2)/2$ and separation $\delta z=z_1-z_2$, the coefficient of the term linear in $\delta z$ is the Wronskian operator
\begin{align}
    \mathcal W(z)
    &:=
    \left.
    \partial_{\delta z}
    \left[
    \Gamma\left(z+\frac{\delta z}{2}\right)
    \Gamma\left(z-\frac{\delta z}{2}\right)
    \right]
    \right|_{\delta z=0}
    \nonumber\\
    &=\Gamma'(z)\Gamma(z),
    \label{eq:wronskian_operator}
\end{align}
where the second equality follows from the anticommutation
of the annihilation operators. Integrating over all pair midpoints $z$ gives (see Appendix~\ref{app:wronskian}),
\begin{equation}
    V_1=\frac{2v_1}{\pi}\int d^2 z\,
    e^{-|z-z_{\sitepos}|^2/\ell_B^2}\,
    \mathcal W^\dagger(z)\mathcal W(z),
    \label{eq:V1_wronskian}
\end{equation}
where the Gaussian weight restores the omitted planar factors, so that the result does not depend on the choice of $\sitepos$. The same expression holds on the torus, where the full weighted integrand is periodic and the integral is taken over one torus unit cell. 
Each midpoint contributes a nonnegative energy proportional to $\|\mathcal W(z)\ket{\Psi}\|^2$, so the total energy therefore vanishes if and only if every contribution vanishes:
\begin{equation}
    V_1\ket{\Psi}=0
    \quad\Longleftrightarrow\quad
    \mathcal W(z)\ket{\Psi}=0
    \quad\text{for all }z.
\end{equation}
The Laughlin states thus minimize every term $\mathcal W^\dagger(z)\mathcal W(z)$ separately at every point $z$ on the torus~\cite{Ortiz_2013,Mazaheri_2015}. 

Related forms of $V_1$ integrate the projector onto a pair of bubbles $m=0,1$ over the infinite plane~\cite{Yang_2020,Okuma_2026}, or use a coherent-state field and its gradient on the cylinder~\cite{Qi_2011}.

\subsection{Local rules}

For any zero mode $\ket{\Psi}$ of $V_1$, the Wronskian $\mathcal W(z)$ and all its derivatives annihilate $\ket{\Psi}$ at every midpoint $z$ on the torus, in particular at the sites of sublattice $A$.  Because $\Gamma'(z)\Gamma'(z)=0$ by anticommutation, the first derivative of the Wronskian is $\mathcal{W}'=\Gamma''\Gamma$.
At $z=z_{\sitepos}$, suppressing the site index, the planar normalization gives [Appendix~\ref{app:local_pair_constraints}]
\begin{align}
    \sqrt{2}\ell_B\,\mathcal W(z_{\sitepos})
    &=\gamma_1\gamma_0,
    \nonumber\\
    \sqrt{2}\ell_B^2\,\mathcal W'(z_{\sitepos})
    &=\gamma_2\gamma_0.
    \label{eq:local_pair_constraints}
\end{align}
These two equations yield the two local rules
\begin{equation}
    \gamma_{\sitepos 1}\gamma_{\sitepos 0}\ket{\Psi}
    =
    \gamma_{\sitepos 2}\gamma_{\sitepos 0}\ket{\Psi}
    =0.
    \label{eq:local_exclusion}
\end{equation} 
On the torus, the right-hand sides of Eq.~\eqref{eq:local_pair_constraints} are multiplied by the nonzero factors $s_{\sitepos1}s_{\sitepos0}$ and $s_{\sitepos2}s_{\sitepos0}$, so the local rules are unchanged. Writing $mm'$ for two electrons in bubbles $m$ and $m'$ at the same site, we refer to the $01$ and $02$ exclusions as local rules 1 and 2, respectively. The $01$ exclusion also appears as a local constraint on the Hilbert space~\cite{Yang_2019} and as an on-site condition on a lattice with one flux quantum per site~\cite{Herzog_2026}.

Removing an electron from the central bubble leaves all three bubbles empty: the center by Pauli exclusion and the two bubbles $m=1$ or $m=2$ by Eq.~\eqref{eq:local_exclusion}. These three empty orbitals encode the short-distance correlation hole of the electron. 
For every remaining electron, the order of the zero at $\mathbf R$ thus increases from one, as required by antisymmetry, to at least three [Eq.~\eqref{eq:zeros_orbital_exclusion}]. The two additional zeros correspond to the two vortices bound to each electron in the composite-fermion description~\cite{Jain_1989}.

When the first three bubbles centered at a given site are mutually orthogonal [Sec.~\ref{sec:local_orbital_construction}], the local rules leave five possible local occupation configurations,
\begin{equation}
    \varnothing,\qquad 0,\qquad 1,\qquad 2,\qquad 12,
    \label{eq:allowed_configurations}
\end{equation}
where we list only the occupied orbital indices. We call $\varnothing$ a holon and $12$ a doublon. These labels refer to occupations of the three retained bubbles.

\subsection{Global rules}

The local rules set the Wronskian and its first derivative to zero at the sites of $A$. To guarantee that the Wronskian vanishes everywhere, as it does in the Laughlin states, we can require that its higher derivatives also vanish at these sites.
The second derivative of the Wronskian, $\mathcal W''=\Gamma'''\Gamma+\Gamma''\Gamma'$, also involves the $m=3$ bubble. On the plane, $2\ell_B^3\,\mathcal W''(z_{\sitepos}) =\sqrt{3}\gamma_3\gamma_0+\gamma_2\gamma_1$, which relates two pairs of orbitals~\cite{Yang_2013,Ortiz_2013},
\begin{equation}
    \left(\gamma_{\sitepos 2}\gamma_{\sitepos 1}
    +\sqrt{3}\,\gamma_{\sitepos 3}\gamma_{\sitepos 0}\right)\ket{\Psi}=0.
    \label{eq:pair_cancellation}
\end{equation}
The $12$ and $03$ pairs both survive the local
exclusions, but their contributions to the relative angular-momentum-one channel must cancel. On the plane, this correlated bubbling is the squeezing move $03\to12$ in the angular-momentum basis~\cite{Bernevig_Haldane_2008,Thomale_2011}, in which one bubble expands from $m=0$ to $m=1$ while the other contracts from $m=3$ to $m=2$. On the torus, the coefficient in Eq.~\eqref{eq:pair_cancellation} becomes $\sqrt{3}\,s$, with $s=s_{\sitepos 3}s_{\sitepos 0}/
(s_{\sitepos 2}s_{\sitepos 1})$ [Eq.~\eqref{eq:app-torus-pair-cancellation}]. 

We obtain global rule $1$ by expressing this cancellation 
in the bubble basis, in which $\gamma_{\sitepos3}$ is not an independent orbital. On a finite torus we can choose the boundary twists so that $\mathbf k_*$ lies off the momentum mesh of $A$. The $m=0,1,2$ bubbles then span the LLL, and all three global rules couple these bubbles across $A$ without introducing $\ket{\kappa_A}$. On the $6\times6$ torus (at zero twists), we expand the $m=3$ bubble in the bubbles across $A$ and the delocalized state $\ket{\kappa_A}$ [Eq.~\eqref{eq:third_bubble_projection}]. 
The squeezing move $03\to12$ at one site thus relates amplitudes across the lattice. 
Taking the adjoint conjugates the expansion coefficients; when $\ket{\kappa_A}$ is present, we choose the phase of $\ket{\kappa_A}$ so that $C_\kappa^{(3)}$ is real and positive at the origin. We let $a$ run over the retained bubble labels $\alpha=(\mathbf R',m')$, with $\mathbf R'\in A$ and $m'=0,1,2$, and include $a=\kappa$ only when $\ket{\kappa_A}$ is needed to complete the span. At the origin global rule $1$  
reads
\begin{equation}
\left(\frac{\gamma_2\gamma_1}{\sqrt{3}\,s}+\sum_a C_a^{(3)*}\gamma_a\gamma_0\right)\ket{\Psi}=0,
\label{eq:kappa_cancellation}
\end{equation}
where $\gamma_\kappa$ annihilates an electron in $\ket{\kappa_A}$. Magnetic translations give the rule at every site of $A$ (Appendix~\ref{app:doublon_elimination}), with the sign of the $\gamma_\kappa$ term (when present) set by Eq.~\eqref{eq:kappa_bloch_sum}.

The higher derivatives of the Wronskian give further rules of the same kind. We define global rule $j$ as
\begin{equation}
    \mathcal W^{(j+1)}(z_{\sitepos})\ket{\Psi}=0,
    \quad \sitepos\in A,\quad j=1,2,\dots
    \label{eq:global_rules}
\end{equation}
where the derivative acts on the pair midpoint. For $j=1$ this is the cancellation in Eq.~\eqref{eq:pair_cancellation}. On the plane, suppressing the site index, global rules 2 and 3 read
\begin{equation*}
\begin{aligned}
\left(\gamma_4\gamma_0+\gamma_3\gamma_1\right)\ket{\Psi}&=0,
\\
\left(\sqrt{10}\,\gamma_5\gamma_0+3\sqrt{2}\,\gamma_4\gamma_1+2\gamma_3\gamma_2\right)\ket{\Psi}&=0.
\end{aligned}
\end{equation*}

More generally, on the plane global rule $j$ reads (Appendix~\ref{app:local_pair_constraints})
\begin{equation}
\sum_{\substack{m'>m\geq 0\\m+m'=j+2}}
\frac{m'-m}{\sqrt{m!\,m'!}}\,\gamma_{m'}\gamma_m\ket{\Psi}=0.
\label{eq:global_rule_any_order}
\end{equation}
On a finite torus, each pair in  Eq.~\eqref{eq:global_rule_any_order} acquires the factor $s_m s_{m'}$ (Appendix~\ref{app:local_pair_constraints}), which tends to unity at fixed $m,m'$ in the thermodynamic limit. We expand each higher bubble using
Eq.~\eqref{eq:third_bubble_projection}.
For $j=2,3$ each pair contains one retained bubble $m$ and one higher bubble $m'=j+2-m$. At the origin the two rules then read
\begin{equation}
\sum_{a,m} w_{am}^{(j)}\,\gamma_a\gamma_m\ket{\Psi}=0,\qquad j=2,3,
\label{eq:higher_global_rules}
\end{equation}
where ${w_{am}^{(j)}=(m'-m)s_{m'}s_m C_a^{(m')*}/\sqrt{m!\,m'!}}$ and $m=0,\ldots,j-1$. Importantly, the orbital content and overlaps of the single-particle basis fully determine these coefficients. Once the $C_a^{(m')}$ in Eq.~\eqref{eq:third_bubble_projection} are known, evaluating the weights requires only a few multiplications per pair. The cell natural orbital construction gives the analogous expansion in any partially filled band once the chosen orbitals span it.
At the sixfold-symmetric origin of the torus of Fig.~\ref{fig:CNO_LLL}(e,f) at zero twists, only $m=3$ among $m=3,4,5,6$ has a component along $\ket{\kappa_A}$ (Appendix~\ref{app:local_pair_constraints}). Thus global rules 1, 2 and 3 couple this state to the $m=0$, $1$ and $2$ bubbles, respectively. Every zero mode of $V_1$ satisfies all of these rules, but not all are needed to select the zero modes. At $\nu=1/3$ with $N_e\geq3$, it suffices to impose the local rules on $A$, $B$ and $C$, or the local rules and global rules 1 to 3 on $A$ alone (Table~\ref{tab:lattice_constraints}). We explain why in Secs.~\ref{sec:three_center_of_mass_functions} and~\ref{sec:full_lattice_vs_one_sublattice}.

As an example, we pin ten of the twelve electrons at distinct sites of $A$ on the $ 6\times6$ torus at zero twists, leaving $\mathbf R=\mathbf 0$ and $\mathbf R'$ unpinned. The local rules eliminate contributions from the ten pinned sites to the lattice sums [Eq.~\eqref{eq:local_exclusion}]. Removing the central electron at the origin then fixes $ 33$ of the $ 36$ zeros of the last electron, three at each of the eleven sites, so only the terms at the remaining unpinned site $\sitepos'$ can survive in the retained-bubble part of the sum over $a$. We choose the ground state superposition for which the three remaining zeros coincide at that site. The last electron then occupies $\ket{\kappa_A}$ and these terms also vanish by Eq.~\eqref{eq:missing_orbital}. For the two-electron state $\ket{\Psi_2}$ left after removing the ten pinned electrons, global rules 1--3 then give (Appendix~\ref{app:local_pair_constraints})
\begin{equation}\label{eq:pinned_global_rules}
\begin{aligned}
\Big(C_\kappa^{(3)}\gamma_\kappa\gamma_0+\tfrac{1}{\sqrt3\,s}\gamma_2\gamma_1\Big)\ket{\Psi_2}&=0,\\
\big(C_\kappa^{(3)}\gamma_\kappa+C_{\mathbf R'2}^{ (3)*}\gamma_{\mathbf R'2}\big)\gamma_1\ket{\Psi_2}&=0,\\
\big(C_\kappa^{(3)}\gamma_\kappa-2C_{\mathbf R'1}^{ (3)*}\gamma_{\mathbf R'1}\big)\gamma_2\ket{\Psi_2}&=0.
\end{aligned}
\end{equation}
In each line, removing an electron from the missing state $\ket{\kappa_A}$ cancels against a single pair of bubbles: the $m=1$ and $m=2$ bubbles at the origin in the first line, and one bubble at each of the two sites in the other two. 

\subsection{Local occupation probabilities}
\label{sec:local_occupation_probabilities}

The local rules determine which local configurations can occur, but not how often. Here we show that at $\nu=1/3$ a single number, the doublon probability $p$, fixes the probabilities of all five allowed configurations and the leading short-distance coefficient of the pair distribution function. 
We consider a site, where the first three bubbles are mutually orthogonal, so that their occupations $n_m=\gamma_{\sitepos m}^\dagger\gamma_{\sitepos m}$ can be measured simultaneously and denote the probabilities of the five configurations by $P(\varnothing)$, $P(0)$, $P(1)$, $P(2)$ and $P(12)$. On the torus, we consider the equal mixture of the three Laughlin ground states, which respects magnetic translation symmetry. This symmetry gives the one-particle reduced density matrix $ \rho_1=\hat P/3$ [Eq.~\eqref{eq:app-single-particle-density-matrix}], so every normalized orbital in the LLL has mean occupation $\nu=1/3$. This holds for the bubbles, $ \langle n_m\rangle=\nu$, and also for the missing delocalized state $\ket{\kappa_A}$, which is therefore one third occupied.

Since the $m=0$ bubble can only be occupied alone, whereas either $m=1,2$ bubble can be occupied alone or together with the other bubble, the probabilities of the five allowed configurations are [Appendix~\ref{app:occupation_probabilities}]
\begin{align}
    P(\varnothing)&=1-3\nu+p,\nonumber\\
    P(0)&=\nu,\nonumber\\
    P(1)=P(2)&=\nu-p,\nonumber\\
    P(12)&=p,
    \label{eq:local_occupation_probabilities}
\end{align}
where $p=\langle n_1n_2\rangle$ is the doublon probability. At $\nu=1/3$, a holon and a doublon are equally likely, $P(\varnothing)=P(12)=p$. 

The first global rule expresses $p$ in terms of matrix elements of the conditional one-particle density operator of the remaining electrons after removal through the $m=0$ bubble,
\begin{equation}
    \rho^{(0)}_{ab}
    =
    \frac{\langle
    \gamma_0^\dagger\gamma_b^\dagger
    \gamma_a\gamma_0\rangle}
    {\langle n_0\rangle}.
\end{equation}
The indices $a,b$ independently run over the labels in Eq.~\eqref{eq:kappa_cancellation}. Taking the squared norm of Eq.~\eqref{eq:kappa_cancellation} gives [Appendix~\ref{app:occupation_probabilities}]
\begin{equation}
    p=s^2\sum_{a,b} C_a^{ (3)*}\,\rho^{(0)}_{ab}\,C_b^{(3)}.
    \label{eq:doublon_conditional_density}
\end{equation}
The orbital overlaps determine the coefficients $C_a^{(3)}$, while $\rho^{(0)}$ encodes the many-electron correlations. For $N_e=12$ and $N_\phi=36$, the missing delocalized state and the retained bubbles contribute $0.066402$ and $0.131915$, respectively. Although $\ket{\kappa_A}$ is orthogonal to every retained bubble, the many-electron states left by pair removal need not be orthogonal. Their destructive interference reduces $p$ by $0.075817$ to $p\simeq0.1225003$.

The doublon probability also fixes the leading short-distance coefficient of the pair distribution function. On the plane, the cancellation in Eq.~\eqref{eq:pair_cancellation} implies
\begin{equation}
    p=\langle n_1n_2\rangle
    =3\langle n_0n_3\rangle.
    \label{eq:doublon_third_ring}
\end{equation}
By the local rules, the pair-removal
amplitude starts at order $r^3$, with a coefficient fixed
by the $m=3$ bubble. The corresponding probability density is proportional to $\langle n_0n_3\rangle r^6$, and hence to $p\,r^6$. To make this relation quantitative, we use the pair distribution function
\begin{equation}
    g_{\mathbf R}(\mathbf r)=
    \frac{\rho^{(2)}(\mathbf R,\mathbf R+\mathbf r)}
    {\rho^{(1)}(\mathbf R)
     \rho^{(1)}(\mathbf R+\mathbf r)},
    \label{eq:pair_distribution}
\end{equation}
where $\rho^{(1)}$ and $\rho^{(2)}$ are the one-particle and ordered two-particle densities. On the plane at $\nu=1/3$ this gives (Appendix~\ref{app:pair_distribution})
\begin{equation}
    p=16\lim_{r\to0}(\ell_B/r)^6\,g(r),
    \label{eq:doublon_pair_distribution}
\end{equation}
or $p=(1+c_3)/12$ in terms of the relative-angular-momentum-three coefficient $c_3$ in the expansion of $g(r)$ by Girvin, MacDonald, and Platzman~\cite{Girvin_1986}. On the torus, let $p_{\mathbf R}$ denote the ground state average of $\|\gamma_{\mathbf R2}\gamma_{\mathbf R1}\ket{\Psi}\|^2$, which equals the doublon probability when the $m=1$ and $m=2$ bubbles are orthogonal. We average over the direction of the separation $\mathbf r$ at fixed center $\mathbf R$. Writing $s_m=s_{\mathbf R m}$ for the norms of the periodized bubbles, we obtain (Appendix~\ref{app:pair_distribution})
\begin{equation}
    p_{\mathbf R}=16\left(\frac{s_0^2}{s_1s_2}\right)^2
    \lim_{r\to0}(\ell_B/r)^6\,\bar g_{\mathbf R}(r),
    \label{eq:doublon_pair_distribution_torus}
\end{equation}
\begin{figure}[!t]
    \centering
    \includegraphics[width=\columnwidth]{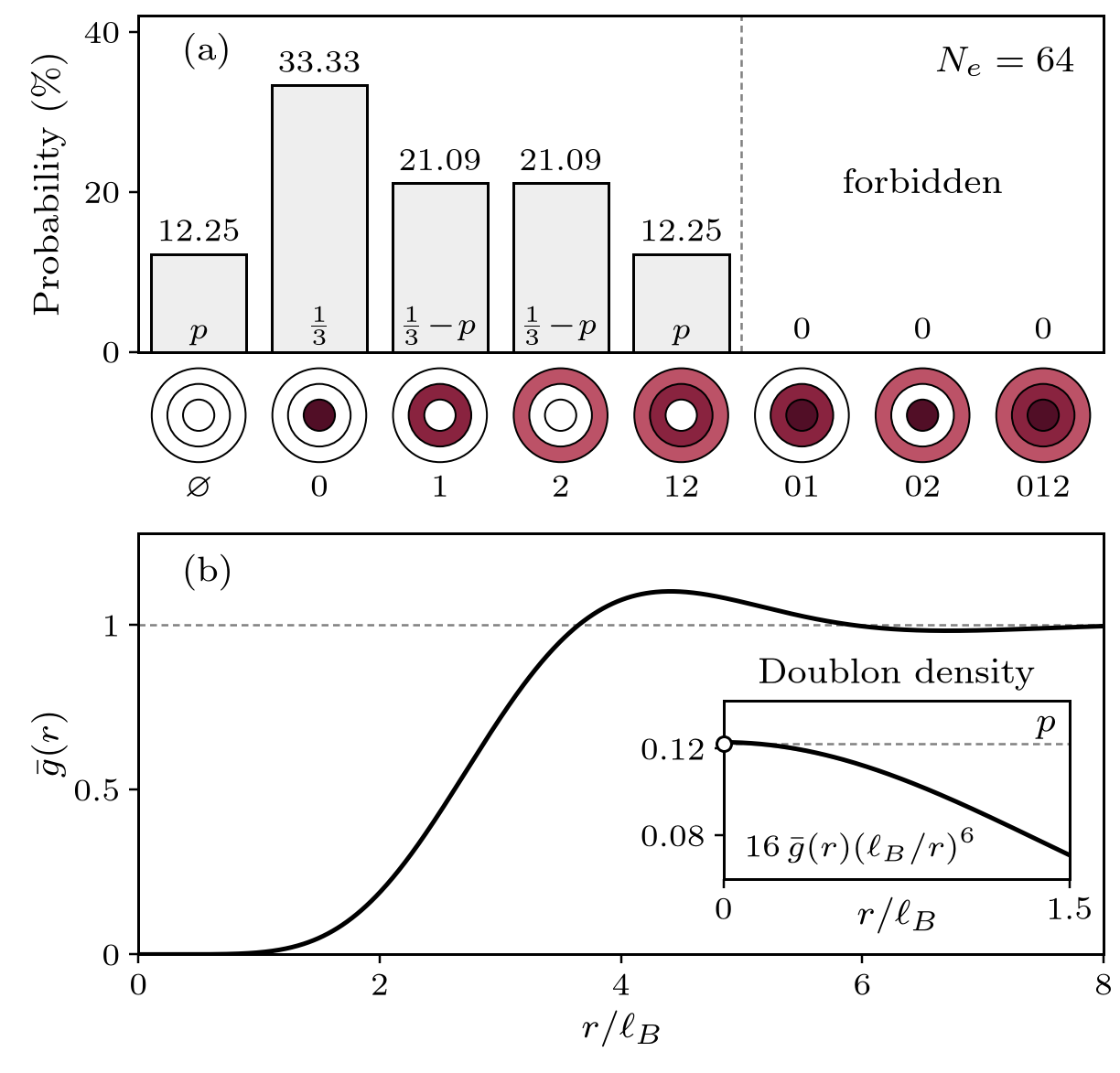}
\caption{\textbf{Local occupations and pair correlations at $\nu=1/3$.} Equal mixture of the three ground states on the triangular torus with $N_e=64$, $N_\phi=192$ and zero twists. (a) Configuration probabilities from Eq.~\eqref{eq:local_occupation_probabilities}. Filled regions mark occupied bubbles. The cubic pair weight gives the doublon probability $p=0.122470(5)$. Holons are equally likely. (b) Pair distribution averaged over position and direction. The inset compares $16\bar g(r)(\ell_B/r)^6$ at short distances with $p$ from (a) (open circle).}
\label{fig:local_occupation_probabilities}
\end{figure}

where each $s_m$ tends to one in the plane limit.

We check Eq.~\eqref{eq:doublon_pair_distribution_torus} on the torus with $N_e=64$ and zero twists. Monte Carlo sampling of the Laughlin states gives $p=0.122470(5)$ the spatially averaged cubic pair weight [Fig.~\ref{fig:local_occupation_probabilities}(a)]. The pair distribution in Fig.~\ref{fig:local_occupation_probabilities}(b), averaged over the origin and evaluated in Fourier space, gives $16\lim_{r\to0}(\ell_B/r)^6\bar g(r)=0.1229(9)$. The two values agree, spatial variations of $p_{\mathbf R}$ and the deviation of $s_0^2/(s_1s_2)$ from unity are negligible at this precision. The doublon probability agrees to within 3\% with the value inferred from the fit of Ref.~\cite{Girvin_1986}.

The cubic pair weight cannot vanish everywhere on the torus. If the $ 12$ amplitude vanished at every position, the pair cancellation in Eq.~\eqref{eq:pair_cancellation} would also eliminate the $03$ amplitude, so every pair zero would be at least fifth order. For $N_e\geq2$, the zero count of Appendix~\ref{app:streda_response} would then require $N_\phi\geq5N_e$, incompatible with $\nu=1/3$. To determine $p$, we must construct the many-body state by combining the constraints at different centers.

\section{Bubbling liquid}
\label{sec:global_compatibility_electronic_organization}

We now use the local and global rules derived in Sec.~\ref{sec:local_correlations_exclusion_rules} to reconstruct the Laughlin states using sublattice $A$. The rules constrain the amplitudes for removing pairs of electrons through the bubbles. Because bubbles at different sites overlap, acting with $\gamma_\alpha$ on a single bubble determinant produces a sum of removal terms. The local rules therefore constrain linear combinations of expansion coefficients. We instead expand in Slater determinants of the dual orbitals $\ket{\eta^\alpha}$, defined so that $\gamma_\alpha$ removes only the orbital with the same label.

In this dual basis, the local rules set to zero every coefficient whose labels contain a $01$ or $02$ pair at the same site. Global rule 1 fixes the coefficients of all configurations with holons and doublons in terms of the $3^{N_e}$ coefficients with one label at each of the $N_e$ sites. The remaining global rules select the three Laughlin ground states.

\subsection{Dual orbitals and allowed configurations}
\label{sec:dual_representation_global_constraints}

\begin{figure}[!t]
  \centering
    \includegraphics[width=\columnwidth]{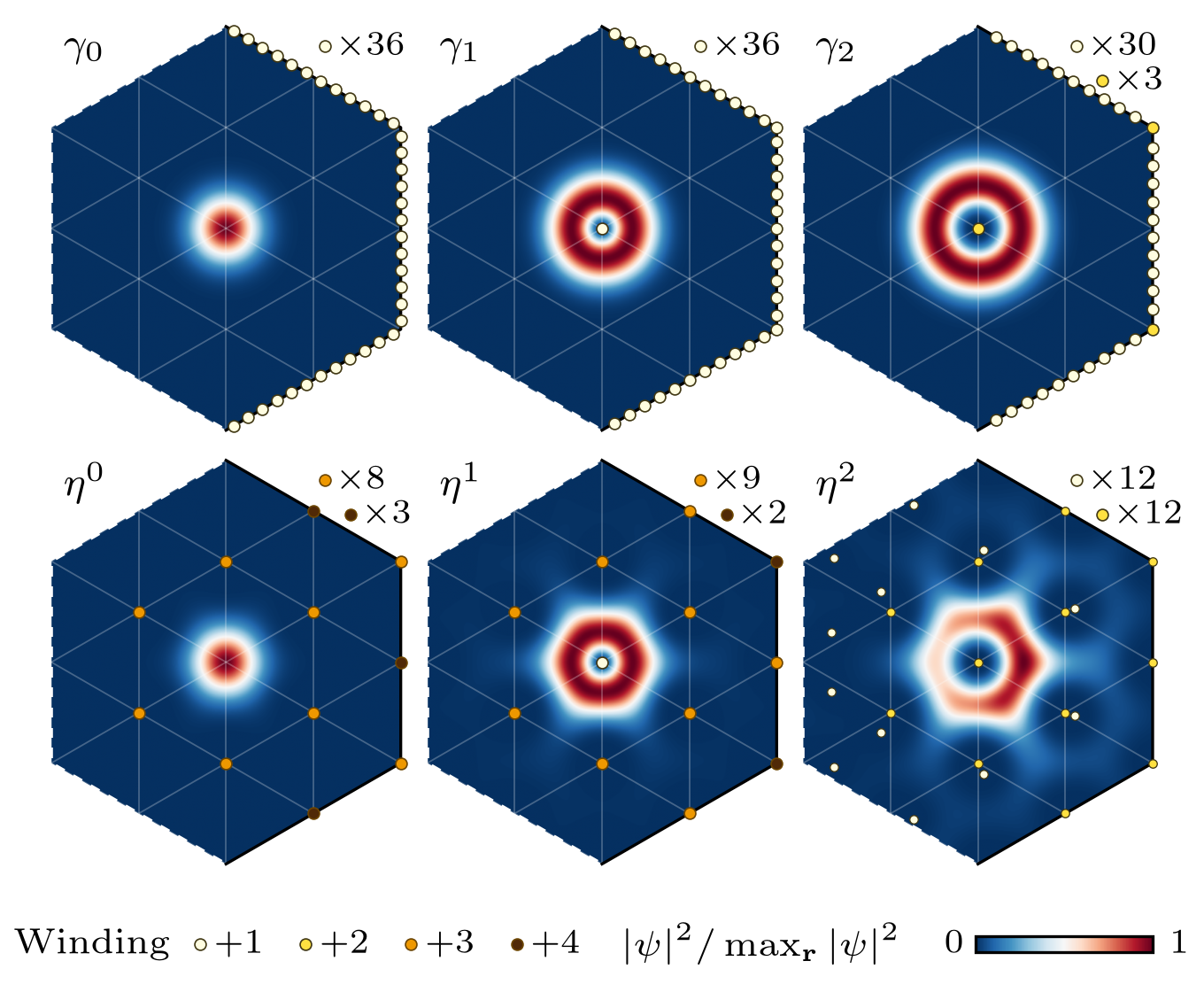}
    \caption{\textbf{Physical bubbles and dual orbitals.} Densities on the $6\times6$ triangular torus at zero boundary twists, each normalized to its maximum. The upper row shows the physical bubbles $\gamma_0,\gamma_1,\gamma_2$. At these twists the original bubbles are linearly dependent, so the lower row shows the duals of the completed basis in Eq.~\eqref{eq:completed_second_ring}, which replaces the vanishing $m=2$ Bloch sum with $\ket{\kappa_A}$. Dots mark zeros and their winding. The duals $\eta^0,\eta^1$ have zeros of order at least three at the eleven other sites of $A$, while $\eta^2$ has a double zero at every site of $A$ and twelve additional simple zeros away
    from the sites.}
    \label{fig:dual_bubbles}
\end{figure}

We first take boundary twists for which the allowed momenta on $A$ do not include $\mathbf k_*$, so the retained bubbles $\ket{\gamma_{\alpha}}$, with $\alpha=(\sitepos,m)$, $\sitepos \in A$ and $m=0,1,2$ form a basis of the LLL (Secs.~\ref{sec:kappa_construction} and~\ref{sec:holomorphic_zeros}). The completed basis illustrated in Fig.~\ref{fig:dual_bubbles}, needed when $\mathbf k_*$ is allowed, is treated in the following subsection.

The interaction fixes the pair annihilation operators, but not the orbitals from which we build the Slater determinants. We build them from the dual orbitals $\ket{\eta^\beta}$, defined by
\begin{equation}
    \{\gamma_\alpha,(\eta^\beta)^\dagger\}=\braket{\gamma_\alpha|\eta^\beta}=\delta_\alpha^{\,\beta}.
    \label{eq:dual_orbitals}
\end{equation}

Since the overlap matrix $S$ [Eq.~\eqref{eq:overlap_equation}] is invertible, the dual orbitals are $\ket{\eta^\beta}=\sum_\alpha \ket{\gamma_\alpha}(S^{-1})_{\alpha\beta}$ and span the same LLL. The nonzero Chern number of the LLL prevents a basis and its dual from both being exponentially localized in the thermodynamic limit. Here the bubbles are exponentially localized by construction, but their duals are not.
Related constructions include the projected dual obtained after removing the null mode of a coherent-state lattice~\cite{Imai_1990}, biorthogonal orbitals in a Chern band~\cite{Okuma_2025}, and duals of linearly independent Landau orbitals sampled on a lattice~\cite{Ji_2026}.

Equation~\eqref{eq:dual_orbitals} implies that each
$\ket{\eta^{\sitepos m}}$ is orthogonal to the first three
bubbles centered at all other sites. In the LLL, this
implies that its wavefunction has a zero of at least third
order at each of these sites [Eq.~\eqref{eq:zeros_orbital_exclusion}]. These are the zeros of an electron in the Laughlin state when the remaining electrons are fixed at these sites.

Fix an ordering of sites and increasing $m$ within each site. For an ordered list $\boldsymbol{\alpha}=(\alpha_1,\ldots,\alpha_{N_e})$ of distinct orbital labels $\alpha_j=(\mathbf R_j,m_j)$, the unnormalized determinants of the bubbles and of their duals are
\begin{equation}
    \ket{\Phi_{\boldsymbol{\alpha}}}=\prod_{j=1}^{N_e}\gamma_{\alpha_j}^\dagger\ket{0},\quad
    \ket{\Phi^{\boldsymbol{\alpha}}}=\prod_{j=1}^{N_e}(\eta^{\alpha_j})^\dagger\ket{0}.
    \label{eq:bubble_determinant}
\end{equation}
Duality gives $\braket{\Phi_{\boldsymbol{\alpha}}|\Phi^{\boldsymbol{\beta}}}=\delta_{\boldsymbol{\alpha}}^{\,\boldsymbol{\beta}}$, so an arbitrary many-electron state can be expanded as
\begin{equation}
    \ket{\Psi}=\sum_{\boldsymbol{\alpha}} u_{\boldsymbol{\alpha}}\ket{\Phi^{\boldsymbol{\alpha}}},
    \qquad u_{\boldsymbol{\alpha}}=\braket{\Phi_{\boldsymbol{\alpha}}|\Psi}.
    \label{eq:dual_many_body_expansion}
\end{equation}
Choosing $N_e$ distinct labels out of $N_\phi$ gives $\binom{N_\phi}{N_e}$ independent determinants, just as in an orthonormal basis of $N_\phi$ orbitals.

The local rules become a selection rule in the dual basis.
In a Slater determinant of dual orbitals, $\gamma_\alpha$ removes the orbital labeled $\alpha$ with the sign fixed by its position in the determinant [Eq.~\eqref{eq:dual_orbitals}], and gives zero if the label is absent. For a fixed pair of labels, distinct determinants containing that pair leave distinct, linearly independent determinants after removal. The local rules at the sites of $A$ [Eq.~\eqref{eq:local_exclusion}] are therefore equivalent to the following restriction on the coefficients in Eq.~\eqref{eq:dual_many_body_expansion}:
\begin{equation}
    u_{\boldsymbol{\alpha}}=0
    \quad\text{if $\boldsymbol{\alpha}$ contains a $01$ or $02$ pair at any site.}
    \label{eq:dual_selection_rule}
\end{equation}
Every zero mode of $V_1$, and in particular each Laughlin state, is therefore a superposition of dual determinants whose labels at each site form one of the five patterns $\varnothing,0,1,2,12$. The correlation hole thus appears directly in the configuration labels: the label $0$ always occurs alone at its site.

In each such configuration, let $N_h,N_s,N_d$ count empty (holons), singly occupied and doubly occupied (doublons) sites. Counting sites and electrons at $\nu=1/3$ gives
\begin{equation}
    N_h+N_s+N_d=N_s+2N_d=N_e,
    \label{eq:holon_doublon_counting}
\end{equation}
so each configuration has as many holons as doublons, $N_h=N_d$. This constraint on individual
configurations is distinct from the single-site equality $P(\varnothing)=P(12)$ in Sec.~\ref{sec:local_occupation_probabilities}. The dual Slater determinants are nonorthogonal, so $|u_{\boldsymbol{\alpha}}|^2$ is not a joint probability for occupations at different sites.

The two local rules are imposed by $\mathcal R_A^{\mathrm L}$ and the three global rules by $\mathcal R_A^{\mathrm G}$. The states satisfying the local rules at every site of $A$ form the kernel of the positive semidefinite operator
\begin{equation}
    \mathcal R_A^{\mathrm L}=
    \sum_{\sitepos\in A}\sum_{m=1,2}
    (\gamma_{\sitepos m}\gamma_{\sitepos 0})^\dagger
    (\gamma_{\sitepos m}\gamma_{\sitepos 0}),
    \label{eq:local_exclusion_operator}
\end{equation}
which enforces the local rules and vanishes within the Laughlin subspace.
With the weights of Eq.~\eqref{eq:higher_global_rules}, we can write the three global pair annihilation operators at the origin as 
\begin{equation*} 
G_{\mathbf 0,j}=\sum_{a,m} w_{am}^{(j)}\,\gamma_a\gamma_m,\qquad j=1,2,3, \end{equation*} 
where $0\leq m<m'$ and $m'=j+2-m$. For $j=1$, $C_a^{(2)}$ is nonzero only for $a=(\mathbf 0,2)$, where it equals one. This term gives the $12$ pair in Eq.~\eqref{eq:kappa_cancellation}. The index $a$ is the same as in that equation. Magnetic translations give $G_{\sitepos,j}$ at every site of $A$. We collect the three global rules on $A$ in the positive semidefinite operator 
\begin{equation*} 
\mathcal R_A^{\mathrm G}=\sum_{j=1}^{3}\mathcal R_A^{\mathrm G_j},\qquad \mathcal R_A^{\mathrm G_j}=\sum_{\sitepos\in A}G_{\sitepos,j}^\dagger G_{\sitepos,j}. 
\end{equation*} 
Its kernel consists of the states satisfying all three global rules at every site of $A$. In the $N_e$-electron sector, the dimension of $\ker\mathcal R_A^{\mathrm L}$ is the number of allowed configurations. A configuration with $N_d$ doublons has $N_d$ holons and $N_e-2N_d$ singly occupied sites. There are $\binom{N_e}{N_d}$ ways to place the doublons on the $N_e$ sites, $\binom{N_e-N_d}{N_d}$ ways to place the holons on the remaining sites, and three labels to choose from at each singly occupied site. Summing over $N_d$ gives
\begin{equation}
    \dim\ker\mathcal R_A^{\mathrm L}=
    \sum_{N_d=0}^{\lfloor N_e/2\rfloor}
    \binom{N_e}{N_d}\binom{N_e-N_d}{N_d}
    3^{N_e-2N_d}.
    \label{eq:allowed_space_dimension}
\end{equation}
For large $N_e$, the dimension of this kernel scales as $5^{N_e}/\sqrt{N_e}$. Table~\ref{tab:lattice_constraints} lists its value for $N_e=3,12$ and $64$. The local rules therefore leave an exponentially large space for the global rules to constrain. At $N_\phi=3N_e$ and $N_e\geq 3$, imposing the three global rules on this space leaves precisely the three Laughlin states, 
\begin{equation*} 
\dim\!\left(\ker\mathcal R_A^{\mathrm L}\cap\ker\mathcal R_A^{\mathrm G}\right)=3. 
\end{equation*}  
Within the LLL, $\mathcal R_A^{\mathrm L}+\mathcal R_A^{\mathrm G}$ thus defines a \emph{frustration-free lattice Hamiltonian} for the Laughlin liquid. Although its terms need not commute, each Laughlin state minimizes them all simultaneously. In the following subsections we show how this reduction comes about by imposing each global rule within the space left by the preceding rules.

\subsection{Basis completion at \texorpdfstring{$\mathbf k_*$}{k*}}

Depending on the lattice and the boundary twists, the allowed momenta may include $\mathbf k_*$, where the $m=2$ Bloch sum vanishes (Appendix~\ref{app:kappa_bloch_sum}). In that case we replace the vanishing sum by $\ket{\kappa_A}$ to obtain an independent
basis with three labels per site. All other Bloch sums and the $m=0,1$ bubbles remain unchanged, while the $m=2$ bubbles are replaced by the completed orbitals
\begin{equation}
\ket{\widetilde\gamma_{\mathbf R2}}=\ket{\gamma_{\mathbf R2}}+\frac{e^{-i\mathbf k_*\cdot\mathbf R}}{\sqrt{N_e}}\ket{\kappa_A}.
\label{eq:completed_second_ring}
\end{equation}
The phase is the one shown in Fig.~\ref{fig:kappa_bloch_sum}(a). We leave these orbitals unnormalized, with squared norm $1+1/N_e$. The correction has norm $1/\sqrt{N_e}$ at each site and vanishes in the thermodynamic limit. We denote the completed basis by $\widetilde\gamma_\alpha$, with $\widetilde\gamma_\alpha=\gamma_\alpha$ for $m=0,1$. The operators $\gamma_{\mathbf Rm}$ in the pair rules and occupation measurements always refer to the bubbles, not to be completed orbitals. When the torus periods and boundary twists preserve the threefold rotation about the origin $\ket{\gamma_2}$ and $\ket{\kappa_A}$ have different eigenvalues under this rotation (Appendix~\ref{app:bubble_orthogonality}). Their superposition $\ket{\widetilde{\gamma}_2}$ therefore lacks the threefold symmetry of $\ket{\gamma_2}$, as does its dual in Fig.~\ref{fig:dual_bubbles}. Alternatively, a generic small shift of the auxiliary lattice origin makes the bubbles independent without completion (Sec.~\ref{sec:holomorphic_zeros}).

We now use $\widetilde\gamma_\alpha$ in
Eqs.~\eqref{eq:dual_orbitals}--\eqref{eq:dual_many_body_expansion}, so the duals, determinants, and expansion coefficients refer to the completed basis. These duals exist because the completed set is independent: the vanishing Bloch sum is replaced by $\ket{\kappa_A}$, which is normalized and orthogonal to all the bubbles. For the same reason, the overlap matrix of the completed basis has eigenvalue one for this sum, so the completed orbitals and their duals give the same state, 
\begin{equation}
\begin{aligned}
\ket{\kappa_A}
&=\frac{1}{\sqrt{N_e}}\sum_{\mathbf R\in A}
e^{i\mathbf k_*\cdot\mathbf R}\ket{\widetilde\gamma_{\mathbf R2}}\\
&=\frac{1}{\sqrt{N_e}}\sum_{\mathbf R\in A}
e^{i\mathbf k_*\cdot\mathbf R}\ket{\eta^{\mathbf R2}} .
\end{aligned}
\label{eq:kappa_self_dual}
\end{equation}

In terms of the bubbles and $\ket{\kappa_A}$, Eqs.~\eqref{eq:completed_second_ring} and~\eqref{eq:bubble_determinant} give
\begin{equation}
    \thinmuskip=1mu \medmuskip=1mu \thickmuskip=2mu
\ket{\Phi_{\boldsymbol{\alpha}}}=\bigl[\textstyle\prod\limits_i\displaystyle\!\gamma_{\alpha_i}^\dagger-\tfrac{\gamma_\kappa^\dagger}{\sqrt{N_e}}\!\textstyle\sum\limits_{\substack{j\\m_j=2}}\displaystyle\!(-1)^j e^{-\mathrm{i}\mathbf k_*\cdot\mathbf R_j}\!\textstyle\prod\limits_{i\ne j}\displaystyle\!\gamma_{\alpha_i}^\dagger\bigr]\ket{0}.
\label{eq:bubble_determinant_expansion}
\end{equation}
In each term of the sum, one electron occupies $\ket{\kappa_A}$ in place of the $m=2$ bubble at $\mathbf R_j$. Moving $\gamma_\kappa^\dagger$ past the preceding $j-1$ creation operators gives the fermionic sign $-(-1)^j=(-1)^{j-1}$. Pauli exclusion allows at most one such replacement. When all $m_j=2$, the first term vanishes by Eq.~\eqref{eq:kappa_bloch_sum}. One electron then occupies $\ket{\kappa_A}$ and the other $N_e-1$ fill the space spanned by the $m=2$ bubbles.

The local rules still refer to the bubbles, so these $\ket{\kappa_A}$ terms do not change the allowed space or its dimension in Eq.~\eqref{eq:allowed_space_dimension}. They only change the expansion coefficients. Local rule 2 does not constrain the terms with an electron in $\ket{\kappa_A}$, so a coefficient with a $02$ pair need not vanish. It is fixed by the coefficients without $01$ or $02$ pairs (Appendix~\ref{app:doublon_elimination}).

\subsection{Global rule 1: \texorpdfstring{$3^{N_e}$}{3\textasciicircum{}(N\_e)} independent amplitudes}
\label{sec:doublon_reconstruction}

For linearly independent bubbles, global rule~1 relates the amplitudes $u_{\boldsymbol{\alpha}}$ in the dual Slater determinant expansion of Eq.~\eqref{eq:dual_many_body_expansion}. We single out two orbital labels and write $\boldsymbol{\alpha}=(\alpha_1,\alpha_2,\boldsymbol{\beta})$, where $\boldsymbol{\beta}=(\alpha_3,\ldots,\alpha_{N_e})$ is held fixed. We expand the $m=3$ bubble at $\mathbf R$ in the retained bubbles [Eq.~\eqref{eq:third_bubble_projection}, without the $\ket{\kappa_A}$ term] and contract the pair cancellation in Eq.~\eqref{eq:pair_cancellation}, including the torus normalization, with the bubble determinant of the other $N_e-2$ labels $\boldsymbol\beta$. This gives
\begin{equation}
    u_{(\mathbf R1,\mathbf R2,\boldsymbol\beta)}
    =-\sum_{\mathbf R'\neq\mathbf R}\sum_{m=0}^{2}
    D_{\mathbf R;\mathbf R'm}\,u_{(\mathbf R0,\mathbf R'm,\boldsymbol\beta)},
    \label{eq:dual_global_rule}
\end{equation}
where $D_{\mathbf R;\mathbf R'm}
=\sqrt{3}\,s\,\braket{\gamma_{\mathbf R3}|\eta^{\mathbf R'm}}$ (Appendix~\ref{app:doublon_elimination}), with the torus factor $s$ evaluated at $\mathbf R$ and $u$ is antisymmetric in its labels. The terms at $\mathbf R'=\mathbf R$ vanish by Pauli exclusion and the local rules.

On the left is the coefficient of a configuration with a doublon at $\mathbf R$. On the right, the labels $\mathbf R1,\mathbf R2$ are replaced by the central label $\mathbf R0$ and a label at another site. If a new doublon appears
there, Eq.~\eqref{eq:dual_global_rule} is applied again. Each substitution adds a central label and removes none. A site can carry only one central label, so the procedure terminates after at most $N_e$ substitutions. The reconstruction is compatible with the local rules and independent of the order in which doublons are eliminated (Appendix~\ref{app:doublon_elimination}). Every doublon coefficient is then fixed by the coefficients of configurations without doublons. Configurations with doublons remain in the state, but their coefficients are no longer free.

By Eq.~\eqref{eq:holon_doublon_counting}, a configuration without doublons has no holons either, and therefore has exactly one occupied bubble per site. There are $3^{N_e}$ such configurations, with singly occupied amplitudes
\begin{equation}
    u(m_1,\ldots,m_{N_e}),\qquad m_a\in\{0,1,2\}, \label{eq:singly_occupied_amplitudes}
\end{equation}
where $m_a$ is the orbital label at the $a$th site of sublattice $A$. 
These amplitudes can be assigned independently, and each assignment extends uniquely to a state satisfying the local rules and global rule~1. When $\mathbf k_*$ is allowed, Eq.~\eqref{eq:dual_global_rule} acquires additional terms from $\ket{\kappa_A}$, but the labels of the completed basis still give $3^{N_e}$ independent amplitudes (Appendix~\ref{app:doublon_elimination}).

The states that satisfy the two local rules and the first global rule at every site of $A$ form the subspace $\mathcal K_A=\ker(\mathcal R_A^{\mathrm L}+\mathcal R_A^{\mathrm G_1})$. Since every zero mode of $V_1$ obeys these rules (Sec.~\ref{sec:local_correlations_exclusion_rules}), the counting above gives
\begin{equation}
    \ker V_1\subseteq\mathcal K_A\subseteq\ker\mathcal R_A^{\mathrm L},
    \qquad \dim\mathcal K_A=3^{N_e}.
    \label{eq:reduced_many_body_space}
\end{equation}
At each site $\mathbf R\in A$, the three dual orbitals span the single-particle space
\begin{equation}
    \mathcal K_{\mathbf R}
    =\operatorname{span}\{\ket{\eta^{\mathbf R m}}:m=0,1,2\}.
    \label{eq:dual_site_span}
\end{equation}
The singly occupied amplitudes therefore define a vector-space isomorphism
\begin{equation}
    \mathcal K_A\simeq\bigotimes_{\mathbf R\in A}\mathcal K_{\mathbf R},
    \label{eq:singly_occupied_product_space}
\end{equation}
in which $u(m_1,\ldots,m_{N_e})$ is the coefficient of the basis vector $\bigotimes_{j}\ket{\eta^{\sitepos_jm_j}}$.

\subsection{Global rules 2 and 3: down to 3 amplitudes}
\label{sec:higher_derivatives_one_sublattice}

The higher global rules of Eq.~\eqref{eq:global_rules} now relate the $3^{N_e}$ singly occupied amplitudes to one another. After global rule~1, the label at each site can still be chosen independently. Global rules~2 and~3 tie these choices together, until three amplitudes describe the whole liquid. For the 12- and 64-electron tori of Table~\ref{tab:lattice_constraints}, global rule~2 leaves four independent states and global rule~3 leaves the three Laughlin states. The count after global rule~2 follows from numerical rank checks for four unpinned sites combined with the induction in Appendix~\ref{app:higher_pair_counts}. 

Global rule~2 raises the required order of the zero of the pair Wronskian at every site of $A$ from three to four. For generic positions of the other electrons, a nonzero pair Wronskian has $2N_\phi=6N_e$ zeros, including two at each of the $N_e-2$ other electrons (Sec.~\ref{sec:three_center_of_mass_functions}). The number of zeros left unaccounted for thus drops from $N_e+4$ after global rule~1 to just four after global rule~2. Global rule~3 requires one more zero at each of the $N_e$ sites. For $N_e>4$ this exceeds the four that remain, so the pair Wronskian vanishes everywhere, as it does in the Laughlin states (Appendix~\ref{app:higher_pair_counts}).

The extra state, left by global rule~2 and removed by global rule~3, is the Slater determinant that fills the
$N_e$-dimensional space of LLL orbitals vanishing to at least second order at every site of $A$. In the dual basis it has label $2$ at every site, since each $\ket{\eta^{\mathbf R2}}$ is orthogonal to every $m=0,1$ bubble on $A$. In this determinant the double zeros remain fixed at the lattice sites. In the Laughlin states, two additional zeros follow each of the other electrons, giving a cubic zero at every pair coincidence. Every pair in the local rules and global rules~1 and~2 contains a bubble with $m=0$ or $1$, so each pair removal separately annihilates this determinant. Global rule~3 is the first to contain the $23$ pair. At any site, one can choose two occupied orbitals with zeros of order two and three, respectively. The $23$ removal is therefore nonzero (Appendix~\ref{app:higher_pair_counts}). The $05$ and $14$ removals both vanish and cannot cancel it. Global rule~3 therefore excludes the extra determinant.

Choosing any site as the first, the three amplitudes $u(m,0,\ldots,0)$ with $m=0,1,2$ specify a Laughlin ground state superposition (Sec.~\ref{sec:laughlin_states_on_torus}). On both
tori at zero boundary twists, $\mathbf k_*$ is allowed (Appendix~\ref{app:kappa_bloch_sum}), so the label $2$ denotes the completed orbital of Eq.~\eqref{eq:completed_second_ring}. With all other electrons pinned to central bubbles, the last electron has no overlap with the bubbles at their sites. The vanishing $m=2$ Bloch sum in Eq.~\eqref{eq:kappa_bloch_sum} then forces its overlap with the $m=2$ bubble at the first site to vanish as well. The $\ket{\kappa_A}$ component of the completed orbital therefore supplies the third independent amplitude. 

Every central removal annihilates the extra determinant. Adding a multiple of it changes $u(2,\ldots,2)$ without changing the three pinned amplitudes. This is the only freedom left at fixed pinned amplitudes after global rule~2. Global rule~3 fixes this fourth amplitude in terms of the other three.

We use a fourth global rule only in the numerical reconstruction with all but two electrons pinned. When the bubbles are independent, the numerical reconstruction solves a linear system for $1+2N_e$ amplitudes with at most one label $m=1$ or $2$ and recovers $1+2N_e^2$ singly occupied amplitudes per state with at most two labels $m=1$ or $2$. At fixed pin positions, global rules~1--3 alone do not determine all these amplitudes on the 12- and 64- electron tori. Global rule~4 supplies two further equations for each pair of free sites in this restricted reconstruction, while leaving the full zero-mode space unchanged. Appendix~\ref{app:numerical_bubble_reconstruction} describes the reconstruction and compares the timings in Table~\ref{tab:pair_reconstruction_times}.

\subsection{From lattice rules to mobile zeros}
\label{sec:three_center_of_mass_functions}

The rules constrain pairs of electrons only at the sites of $A$, whereas the Laughlin states have a cubic zero wherever two electrons meet. Conditions at $N_e$ points can nevertheless determine the wavefunction everywhere, because LLL wavefunctions are holomorphic (up to a gaussian factor) and the magnetic flux fixes how many zeros they can have. We now show that, at $N_\phi=3N_e$, with $N_e\geq 3$, the local rules and global rules~1--3 imposed on $A$ enforce cubic pair zeros throughout the torus and recover the three-dimensional Laughlin ground space.
We consider two electrons approaching each other at an arbitrary position $z$ on the torus, keeping the positions of the remaining electrons fixed.

We write the many-electron wavefunction in Landau gauge as $e^{-\sum_i y_i^2/(2\ell_B^2)}f(z_1,\ldots,z_{N_e})$, where $f$ is holomorphic in every electron coordinate. For one electron, this is the form of the magnetic Bloch states in Eq.~\eqref{eq:app-ll-holomorphic}. The coefficient of $f$ linear in the pair
separation is the Wronskian $\mathcal W[f](z)$, a holomorphic function of the pair midpoint $z$
(Appendix~\ref{app:wronskian}). The operator $\mathcal W(z)$ of Eq.~\eqref{eq:wronskian_operator} gives this coefficient up to a nonvanishing holomorphic factor, so the successive pair rules impose the same zero multiplicities.
Translating the midpoint by a torus period translates both electrons by the same period. Since the wavefunction vanishes at coincidence, the coefficient of the linear term acquires the product of the two single-particle boundary factors evaluated at $z$ (see Eq.~\eqref{eq:app-holomorphic-boundary-conditions}). The Wronskian therefore satisfies the same conditions with twice the flux and twice the boundary twists. Unless it vanishes identically, it has precisely $2N_\phi$ zeros, counted with multiplicity.

At each center, the local rules set the Wronskian and its first derivative to zero (Appendix~\ref{app:wronskian}), and global rule $j$ sets its derivative of order $j+1$ to zero [Eq.~\eqref{eq:global_rules}]. Antisymmetry requires the holomorphic wavefunction to contain the factors $(z_1-z_2)(z_1-z_3)(z_2-z_3)$ locally. The coefficient of $z_1-z_2$ at coincidence thus contains $(z-z_3)^2$. The same argument gives zero of at least second order at the position of every other electron.

The local rules and global rules 1--3 on $A$ impose a zero of order at least five on the pair Wronskian at each site. When the other $N_e-2$ electrons are at distinct positions away from $A$, counting also their double zeros gives $5N_e+2(N_e-2)>2N_\phi$ zeros when $N_e\geq 5$. The Wronskian must therefore vanish everywhere on the torus. By continuity, it also vanishes for
nongeneric configurations of the fixed electrons. Appendix~\ref{app:higher_pair_counts} gives the same conclusion for $N_e=3,4$. The linear term in the relative separation thus vanishes. Since antisymmetry excludes even powers, the wavefunction vanishes at least cubically at every pair coincidence.

\begin{figure}[t]
    \centering
    \includegraphics[width=\columnwidth]{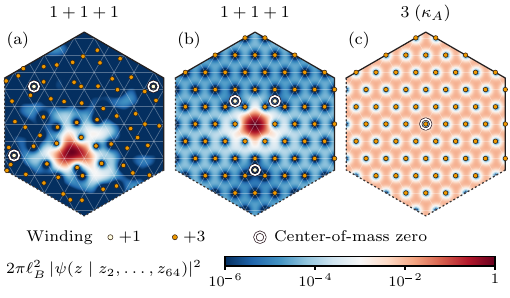}
    \caption{\textbf{The last electron in a 64-electron Laughlin state.} Each of the 63 fixed electrons binds three zeros, leaving three center-of-mass zeros (circled, counting multiplicity). (a) We fix 63 positions sampled from $|\Psi|^2$. (b) Same many-body state, with electrons pinned to every site of the $8\times8$ sublattice $A$ except the center. The circled zeros remain distinct. (c) With the same pins, a different superposition of the three ground states brings all three zeros to the center, leaving the electron in $\ket{\kappa_A}$. Each conditional density is normalized separately and plotted on the same logarithmic scale ($N_\phi=192$, triangular torus, zero twists).}
    \label{fig:conditional_laughlin_64}
\end{figure}

We imposed the rules only at the sites of $A$. In the resulting ground space the zeros are mobile: each electron moves over the entire torus, carrying three zeros of the wavefunction in the coordinate of every other electron. We fix the positions of all but one electron to make these zeros visible in Fig.~\ref{fig:conditional_laughlin_64}.
For distinct positions $z_2,\ldots,z_{N_e}$ anywhere on the torus, as in Fig.~\ref{fig:conditional_laughlin_64}(a), write the conditional orbital as $e^{-y^2/(2\ell_B^2)}h(z)$. The triple zeros at the fixed electrons leave $N_\phi-3(N_e-1)=3$ zeros. The same theta product as in Eq.~\eqref{eq:theta_product_A} now runs over the $N_e-1$ fixed positions. Factoring out their triple zeros gives
\begin{equation}
    h(z)=F(Z)
    \prod_{j=2}^{N_e}
    \vartheta_1\left(
        \frac{z-z_j}{L_1}\middle|\torustau
    \right)^3,
    \label{eq:dual_theta_factorization}
\end{equation}
where $Z=z+\sum_{j=2}^{N_e}z_j$. The quotient $F$ is holomorphic.
For a nonzero orbital, it carries the three remaining zeros, the center of mass zeros,
counted with multiplicity.

At zero boundary twists, combining the magnetic boundary conditions of $h$
[Eq.~\eqref{eq:app-holomorphic-boundary-conditions}] with the
quasi-periodicity of $\vartheta_1$ gives
(Appendix~\ref{app:analytical_reconstruction})
\begin{align}
    F(Z+L_1)&=(-1)^{N_e-1}F(Z),\nonumber\\
    F(Z+L_2)&=(-1)^{N_e-1}
    e^{-3\pi i(2Z/L_1+\torustau)}F(Z).
    \label{eq:com_boundary_conditions}
\end{align}
These are the boundary conditions of the center-of-mass factor
of the torus Laughlin wavefunction~\cite{Haldane_Rezayi_1985}.
Their solutions are spanned by the three theta functions with characteristics (Appendix~\ref{app:ll-gauge} and \ref{app:analytical_reconstruction})
\begin{equation}
    \Theta_a(Z)=\vartheta\begin{bmatrix}
        (a+\epsilon)/3\\ \epsilon
    \end{bmatrix}
    \left(\frac{3Z}{L_1}\middle|3\torustau\right),
    \quad a=0,1,2,
    \label{eq:com_theta_functions}
\end{equation}
with $\epsilon=0$ for odd $N_e$ and $\epsilon=1/2$ for even $N_e$.

Conversely, inserting any linear combination of the $\Theta_a$
into Eq.~\eqref{eq:dual_theta_factorization} gives an LLL orbital
with the prescribed triple zeros. The factorization thus defines
a linear isomorphism between the space of orbitals with these zeros and the
space of center-of-mass functions.

To determine the full many-electron ground
space, we now factor out the cubic zeros between every
pair of electrons. The holomorphic part of any zero mode can therefore be written as
\begin{equation}
    f(\{z_i\})=H(\{z_i\})\prod_{i<j}\vartheta_1\!\left(\frac{z_i-z_j}{L_1}\middle|\torustau\right)^3,
    \label{eq:many_body_factorization}
\end{equation}
where $H$ is holomorphic. In each electron coordinate, $H$ satisfies the boundary conditions of Eq.~\eqref{eq:com_boundary_conditions}, which depend only on $Z=\sum_i z_i$. Under $z_i\to z_i+w$ and $z_j\to z_j-w$, the boundary multipliers cancel when $w$ is shifted by
a torus period. The resulting function of $w$ is
holomorphic and doubly periodic, hence constant. Since
these variations span all relative-coordinate directions, $H(\{z_i\})=F(Z)$~\cite{Burban_Klevtsov_2025}, with $F$ in the span of the three center-of-mass functions of Eq.~\eqref{eq:com_theta_functions} at zero twists (Appendix~\ref{app:analytical_reconstruction}). Conversely, multiplying any allowed $F(Z)$ by the pair product gives a zero mode of $V_1$. Nonzero twists only multiply the right-hand sides of Eq.~\eqref{eq:com_boundary_conditions} by constant phases, which shifts the characteristics in Eq.~\eqref{eq:com_theta_functions} and leaves three solutions.
There are therefore exactly three Laughlin ground states for $N_e\geq3$ at $N_\phi=3N_e$ and arbitrary boundary twists. Fixing the other electrons at distinct positions changes the overall prefactor and shifts the argument of $F$ by $\sum_{j=2}^{N_e}z_j$. As $z$ runs over the torus, so does $Z$.

At fixed boundary twists, the three zeros
of $F(Z)$, counted with multiplicity, determine the
Laughlin state up to an overall factor by the same
uniqueness argument as in
Sec.~\ref{sec:holomorphic_zeros}.
The boundary conditions fix the sum of the three zeros
modulo the torus periods, so specifying two fixes the
third.

The zeros of the conditional orbital depend both on the positions of the fixed electrons and on the choice of state in the Laughlin ground space. In Fig.~\ref{fig:conditional_laughlin_64}(a),(b) we keep the same 64-electron state and change the position of the 63 fixed electrons. Since $z=Z-\sum_{j=2}^{64}z_j$, the three simple zeros of $F$ stay fixed in $Z$ and move together in $z$. In Fig.~\ref{fig:conditional_laughlin_64}(b),(c) we keep the positions fixed and change only the linear combination of ground states. For this $8\times8$
torus at zero twists, $Z\equiv0$ at the unpinned site,
modulo the torus periods. Choosing $F(Z)\propto\vartheta_1(Z/L_1\mid\tau)^3$, which satisfies Eq.~\eqref{eq:com_boundary_conditions} for even $N_e$, brings the three zeros together at the unpinned site. The resulting conditional orbital has triple zeros at
every site of $A$ and is therefore proportional to
$\ket{\kappa_A}$.

The rules on a fixed lattice thus describe a liquid with two kinds of zeros. Three zeros follow each electron, in all three ground states alike. The other three belong to the center of mass, and their positions tell one ground state from another.

\subsection{Bubble amplitudes of the Laughlin state}
\label{sec:laughlin_states_on_torus}

We now have two descriptions of the same ground space: the three zeros of $F(Z)$, and the three amplitudes that the rules leave on the lattice. To connect them, we express the center of mass functions in the basis of the three dual orbitals at a single site.

We pin $N_e-1$ electrons at the centers $\mathbf R_2,\ldots,
\mathbf R_{N_e}$ of $A$, leaving the coordinate $z$ of the remaining electron free. We denote the unpinned site by $\mathbf R=\mathbf R_1$. Annihilation in a central bubble evaluates an electron coordinate at its center up to a nonzero scalar (Sec.~\ref{sec:local_correlations_exclusion_rules}). Ordering the sites as $\mathbf R_1,\ldots,\mathbf R_{N_e}$ in the dual Slater determinants, we define the pinning map
\begin{equation}
    \operatorname{Pin}_{\mathbf R}
    =(-1)^{N_e-1}
    \gamma_{\mathbf R_{N_e}0}\cdots\gamma_{\mathbf R_2 0}.
    \label{eq:pinning_operator}
\end{equation}
Only determinants containing the
central label at every pinned site survive. The local rules exclude the labels $1$ and $2$ at each of these sites, so the remaining label belongs
to $\mathbf R$ [Eq.~\eqref{eq:dual_selection_rule}]. Applying
Eq.~\eqref{eq:pinning_operator} to the dual expansion in
Eq.~\eqref{eq:dual_many_body_expansion} gives the unnormalized conditional
orbital, for
$\ket{\Psi}\in\mathcal K_A$,
\begin{equation}
    \operatorname{Pin}_{\mathbf R}\ket{\Psi}
    =\sum_{m=0}^2 u(m,0,\ldots,0)\ket{\eta^{\mathbf R m}}.
    \label{eq:conditional_single_particle_state}
\end{equation}
This map is many-to-one on $\mathcal K_A$. Pinning retains only three of the $3^{N_e}$ independent amplitudes
of a general state in $\mathcal K_A$. Varying these three amplitudes
freely gives every orbital in $\mathcal K_{\mathbf R}$.

As shown in Sec.~\ref{sec:dual_representation_global_constraints}, every orbital in $\mathcal K_{\mathbf R}$ has a zero of at least third order at each pinned site. These are the prescribed triple zeros
of Sec.~\ref{sec:three_center_of_mass_functions}, whose
three-dimensional orbital space therefore coincides
with $\mathcal K_{\mathbf R}$.

Let $\ket{\phi_a}$
be the unnormalized orbital obtained by setting $F=\Theta_a$ in
Eq.~\eqref{eq:dual_theta_factorization}. For nonzero boundary twists, we use the
corresponding shifted theta characteristics. By duality,
\begin{equation}
    \ket{\phi_a}=\sum_{m=0}^2 M_{ma}\ket{\eta^{\mathbf R m}},
    \qquad
    M_{ma}=\braket{\gamma_{\mathbf R m}|\phi_a}.
    \label{eq:com_dual_map}
\end{equation}
These overlaps are fixed by the local Taylor coefficients of $\ket{\phi_a}$ at $\mathbf R$ (Eq.~\eqref{eq:local_com_overlap_matrix}).
Since the $\ket{\phi_a}$ and the $\ket{\eta^{\mathbf R m}}$
are two bases of $\mathcal K_{\mathbf R}$, $M$ is invertible.
The center-of-mass factor of each dual orbital is therefore
\begin{equation}
    F_m(Z)=\sum_{a=0}^2 c_{am}\Theta_a(Z),
    \qquad c=M^{-1}.
    \label{eq:dual_com_coefficients}
\end{equation}
Combining Eqs.~\eqref{eq:conditional_single_particle_state}
and~\eqref{eq:dual_com_coefficients}, we obtain the center-of-mass
factor of the conditional orbital,
\begin{equation}
    F(Z)=\sum_{m=0}^2 u(m,0,\ldots,0)F_m(Z).
    \label{eq:conditional_com_factor}
\end{equation}

For each dual orbital $\ket{\eta^{\mathbf R m}}$, we construct a many-electron wavefunction $f_m$ by choosing $H=F_m(Z)$ of Eq.~\eqref{eq:dual_com_coefficients} in Eq.~\eqref{eq:many_body_factorization}. It is a zero mode of $V_1$, and pinning it recovers $\ket{\eta^{\sitepos m}}$ up to a nonzero scalar independent of $m$ (Appendix~\ref{app:analytical_reconstruction}).
For $\ket{\Psi}\in\ker V_1$, the factor $F(Z)$ in Eq.~\eqref{eq:conditional_com_factor} is also the center-of-mass factor of the many-electron wavefunction in Eq.~\eqref{eq:many_body_factorization}. The three
amplitudes in Eq.~\eqref{eq:conditional_single_particle_state}
therefore determine the full holomorphic wavefunction,
\begin{equation}
    f(\{z_i\})\propto\sum_{m=0}^2 u(m,0,\ldots,0)\,f_m(\{z_i\}).
    \label{eq:reconstruction_from_amplitudes}
\end{equation} 
Pinning, which is many-to-one on $\mathcal{K}_A$, is therefore one-to-one on the
Laughlin ground space, establishing the linear isomorphism
\begin{equation}
    \operatorname{Pin}_{\mathbf R}:\ker V_1
    \xrightarrow{\sim}
    \mathcal K_{\mathbf R}.
    \label{eq:pinning_isomorphism}
\end{equation}
The three amplitudes $u(m,0,\ldots,0)$ therefore also fix every other coefficient in the dual-determinant expansion. Once all other electrons are pinned, the orbital of the last electron determines the entire Laughlin state.

On the torus of Fig.~\ref{fig:dual_bubbles}, pinning
eleven electrons still fixes $33$ zeros of the remaining
electron. With the completion in
Eq.~\eqref{eq:completed_second_ring}, coefficients with a single $02$ pair at pinned site no longer vanish and add terms to Eq.~\eqref{eq:conditional_single_particle_state}. The pinned space is then spanned by $\ket{\eta^{\mathbf R0}}$,
$\ket{\eta^{\mathbf R1}}$, and $\ket{\kappa_A}$
[Eq.~\eqref{eq:kappa_self_dual}].
The completed dual $\ket{\eta^{\mathbf R2}}$
has only double zeros at the pinned sites and does not
belong to this space. The first two pinned amplitudes
remain the coefficients of $\ket{\eta^{\mathbf R0}}$ and
$\ket{\eta^{\mathbf R1}}$, while the coefficient of
$\ket{\kappa_A}$ is
$\sqrt{N_e}\,e^{-i\mathbf k_*\cdot\mathbf R}
u(2,0,\ldots,0)$, as follows from
Eq.~\eqref{eq:completed_second_ring} and the vanishing overlap with the $m=2$ bubble at $\mathbf R$ (Sec.~\ref{sec:higher_derivatives_one_sublattice}). The three independent amplitudes left by global rules~2 and~3 (Sec.~\ref{sec:higher_derivatives_one_sublattice}) can thus be chosen as $u(m,0,\ldots,0)$, with $m=0,1,2$, at any single site of $A$. They determine the center-of-mass factor $F(Z)$ and hence the entire Laughlin state. 

The two local and three global rules on $A$ thus define a frustration-free lattice Hamiltonian acting on the full $N_e$-electron Hilbert space of the LLL, \begin{equation} H_A=\mathcal R_A^{\mathrm L}+\mathcal R_A^{\mathrm G}. \label{eq:bubble_lattice_hamiltonian} \end{equation} The ground state problem is exactly solvable. For $N_\phi=3N_e$ and $N_e\geq3$, $\ker H_A=\ker V_1$, and the three bubble amplitudes $u(m,0,\ldots,0)$ specify an arbitrary state in this space.

\section{Magnetic translation invariance}
\label{sec:choice_sublattice}

The bubble configurations of Sec.~\ref{sec:global_compatibility_electronic_organization} are defined relative to a chosen sublattice $A$. At fixed torus periods and boundary twists, shifting the auxiliary lattice changes this representation but leaves the reconstructed Laughlin ground space unchanged for $N_e\geq3$ (Sec.~\ref{sec:three_center_of_mass_functions}). We now relate the three sublattices, $A$, $B$ and $C$, by magnetic translations, show that their local rules together suffice to select this ground space, and represent its translation algebra using the three pinned amplitudes.

\subsection{Equivalence of the three sublattices}
\label{sec:sublattice_equivalence}

Any torus with $N_\phi=3N_e$ can be divided into three equivalent sublattices of $N_e$ sites each. In Fig.~\ref{fig:CNO_LLL}(e), the value of $n_1-n_2$ modulo three tells us whether a site belongs to $A$, $B$ or $C$. This works when moving by a torus period does not change the sublattice. On other tori, a different combination of $n_1$ and $n_2$ plays the same role. One always exists because the number of sites is a multiple of three.

For the pattern in Fig.~\ref{fig:CNO_LLL}(e), $B=A+\mathbf a_1$ and $C=A-\mathbf a_1$. We denote by $\mathcal K_B$ and $\mathcal K_C$ the spaces obtained by imposing the local rules and global rule 1 on $B$ and $C$, respectively. In the magnetic-translation convention of Appendix~\ref{app:ll-gauge}, $\hat T(\mathbf a_1)^{-1}$ [Eq.~\eqref{eq:sublattice_translations}] maps $\mathcal K_A$ onto $\mathcal K_B$, while $\hat T(\mathbf a_1)$ maps it onto $\mathcal K_C$. 
Both spaces therefore have the same dimension $3^{N_e}$ as $\mathcal K_A$. The translations by $\pm \mathbf{a}_1$ preserve the boundary twists, so all three are subspaces of the same many-electron Hilbert space. Since the translations also commute with $V_1$, they map the Laughlin ground state space onto itself. Each of the three spaces therefore contains it, and adding global rules~2 and 3 on $B$ or $C$ selects the same three states as on $A$.

When $\mathbf{k}_*$ is allowed, the magnetic translation $t(-\mathbf a_1)$ maps the triple zeros of $\ket{\kappa_A}$ in Eq.~\eqref{eq:theta_product_A} onto the sites of sublattice $B$, giving
\begin{equation}
t(-\mathbf a_1)\ket{\kappa_A}
\propto\ket{\kappa_B},
\label{eq:kappa_sublattice_covariance}
\end{equation}
and similarly for the translations from $B$ to $C$ and from $C$ to $A$.

\subsection{Local rules on the full lattice}
\label{sec:full_lattice_vs_one_sublattice}

Together, $A$, $B$, and $C$ give one site per flux quantum. The two local rules then give the Wronskian a double zero at each of the $N_{\phi}$ sites. These account for all $2N_{\phi}$ zeros of a nonzero Wronskian (Sec.~\ref{sec:three_center_of_mass_functions}). 

Each of the other electrons supplies a further double zero. For a generic position of the third electron, this zero lies away from the lattice sites and forces the Wronskian to vanish identically. By continuity this holds for all positions of the remaining electrons, and every global rule follows at every center. Let $\mathcal R_B^{\mathrm L}$ and $\mathcal R_C^{\mathrm L}$ denote the local penalties of Eq.~\eqref{eq:local_exclusion_operator} on $B$ and $C$. Since the penalties are positive semidefinite, the kernel of their sum is the intersection of their kernels. Together with Sec.~\ref{sec:three_center_of_mass_functions}, this gives, for $N_\phi=3N_e$ and $N_e\geq3$,
\begin{equation}
    \begin{aligned} \ker V_1 &= \ker\!\left(\mathcal R_A^{\mathrm L}+\mathcal R_A^{\mathrm G}\right)\\ &= \ker\!\left(\mathcal R_A^{\mathrm L}+\mathcal R_B^{\mathrm L}+\mathcal R_C^{\mathrm L}\right). \end{aligned}
    \label{eq:local_rule_kernel}
\end{equation}

The inclusions of Eq.~\eqref{eq:reduced_many_body_space} hold on each sublattice, so Eq.~\eqref{eq:local_rule_kernel} also gives
\begin{equation}
    \mathcal K_A\cap\mathcal K_B\cap\mathcal K_C
    =\ker V_1 .
    \label{eq:lattice_pair_kernel}
\end{equation}
Equivalently, the Laughlin ground space is the largest subspace of $\mathcal K_A$ preserved by the magnetic translations that cycle the sublattices.

The local rules on two sublattices alone
do not suffice. At the $2N_e$ sites of $A$ and $B$, at least $N_\phi-2N_e=N_e$ independent LLL orbitals vanish simultaneously. Filling $N_e$ of them gives a Slater determinant annihilated by every $\gamma_{\mathbf R0}$ with $\mathbf R\in A\cup B$, so it obeys both local rules on these sites. If it were a Laughlin state, fixing the other $N_e-1$ electrons at generic positions would give the last electron $2N_e$ zeros at the sites and three more at each fixed electron. Their total, $2N_e+3(N_e-1)=5N_e-3$, exceeds $N_\phi=3N_e$.

The double-zero count leading to Eq.~\eqref{eq:local_rule_kernel} is the first step in the proof at $\nu=1/5$ in Ref.~\cite{Herzog_2026}, Appendix~C.4, following Eq.~(C.78). In the lattice model of Zhao et al.~\cite{Zhao_2026}, zero counting establishes full rank of the pair constraints at each momentum. The ground state degeneracy then follows as in the continuum.

On a rectangular torus with periodic lattice boundary conditions and one site per flux quantum, the $01$ exclusion alone is sufficient to select the three Laughlin states for $N_e\geq13$~\cite{Herzog_2026}.

\subsection{Projective magnetic translations}
\label{sec:projective_magnetic_translations}

The three Laughlin states on the torus are related by magnetic translations of all electrons. If we fix all electrons but one, the effect of such translations is visible in a single orbital, whose three center of mass zeros move together.
A magnetic translation by a lattice vector $\mathbf R$ of $A$ leaves all relative coordinates unchanged and shifts $Z$ by $N_e z_\mathbf R$. Since $A$ has $N_e$ sites on the torus, $N_e\mathbf R$ is a torus period. All three center-of-mass functions obey the same boundary conditions. Including the magnetic translation phase, every Laughlin state therefore returns to itself up to the same overall phase.

A magnetic translation between sublattices may mix the three Laughlin states. The magnetic translations of the one-flux lattice are products of the elementary torus translations [Eqs.~\eqref{eq:many_body_magnetic_translations} and~\eqref{eq:sublattice_translations}]. To determine how the Laughlin ground state triplet on the torus~\cite{Tao_1984,Wen_Niu_1990} transforms in the dual basis, we translate all $N_e$ electrons and then pin $N_e-1$ of them at the same positions as before. The elementary magnetic translations $\hat T_i$ of Eq.~\eqref{eq:many_body_magnetic_translations} commute with $V_1$ and hence preserve its kernel. The isomorphism in Eq.~\eqref{eq:pinning_isomorphism} therefore defines a unique operator $\mathcal T_i$ on $\mathcal K_{\mathbf R}$ through
\begin{equation}
    \mathcal T_i\operatorname{Pin}_{\mathbf R}\ket{\Psi}
    =\operatorname{Pin}_{\mathbf R}\hat T_i\ket{\Psi},
    \qquad \ket{\Psi}\in\ker V_1 .
    \label{eq:pinning_translation_action}
\end{equation}

Translating each electron by $\mathbf L_i/N_\phi$ shifts $Z$ by only a third of a period, $N_e L_i/N_\phi=L_i/3$, again with all relative coordinates unchanged. Thus $\mathcal T_i$ acts only on the factor $F$ in Eq.~\eqref{eq:dual_theta_factorization}. Including the magnetic translation prefactor in Landau gauge gives (Appendix~\ref{app:magnetic_translations})
\begin{align}
    \mathcal T_1\colon F(Z)&\mapsto F(Z+L_1/3),\nonumber\\
    \mathcal T_2\colon F(Z)&\mapsto
    e^{2\pi i(Z+L_2/6)/L_1}F(Z+L_2/3).
    \label{eq:conditional_com_translations}
\end{align}
The prescribed triple zeros at the pinned positions stay fixed, while the three zeros of $F$ move by $-L_i/3$ modulo the torus periods. A magnetic translation of the free electron alone would move all the zeros.

The two shifts of $Z$ commute, and under $Z\to Z+L_1/3$ the factor $e^{2\pi i Z/L_1}$ in Eq.~\eqref{eq:conditional_com_translations} acquires the phase $e^{2\pi i/3}$. Hence, on $\mathcal K_{\mathbf R}$,
\begin{equation}
    \mathcal T_1\mathcal T_2
    =e^{2\pi i/3}\mathcal T_2\mathcal T_1 .
    \label{eq:dual_translation_algebra}
\end{equation}
This is precisely the projective algebra of the many-electron magnetic translations at $\nu=1/3$,
\begin{equation}
    \hat T_1\hat T_2=e^{2\pi i/3}\hat T_2\hat T_1,
    \label{eq:many_body_translation_algebra}
\end{equation}
where the single-electron phase $e^{2\pi i/N_\phi}$ is accumulated over all $N_e$ electrons.

To obtain the matrices of $\mathcal T_i$ in the dual basis, we first apply Eq.~\eqref{eq:conditional_com_translations} to the theta functions in Eq.~\eqref{eq:com_theta_functions} at zero boundary twists. With $a$ understood modulo three, we find (Appendix~\ref{app:magnetic_translations})
\begin{align}
    \mathcal T_1\ket{\phi_a}
    &=e^{2\pi i(a+\epsilon)/3}\ket{\phi_a},\nonumber\\
    \mathcal T_2\ket{\phi_a}
    &=e^{-2\pi i\epsilon/3}\ket{\phi_{a+1}}.
    \label{eq:com_clock_shift}
\end{align}
Let $D_i$ denote the matrices of $\mathcal T_i$ in the $\ket{\phi_a}$ basis and $\mathbf u_{\mathbf R}(\Psi)$ the column of amplitudes $u(m,0,\ldots,0)$ in Eq.~\eqref{eq:conditional_single_particle_state}. If $F(Z)=\sum_a b_a\Theta_a(Z)$, Eq.~\eqref{eq:com_dual_map} gives $\mathbf u_{\mathbf R}(\Psi)=M\mathbf b$. A magnetic translation sends $\mathbf b$ to $D_i\mathbf b$, so
\begin{equation}
    \mathbf u_{\mathbf R}(\hat T_i\Psi)
    =M D_i M^{-1}\mathbf u_{\mathbf R}(\Psi).
    \label{eq:dual_amplitude_translations}
\end{equation}
In particular, the dual orbitals transform as
\begin{equation}
    \mathcal T_i\ket{\eta^{\mathbf R m}}
    =\sum_{m'=0}^2 (M D_i M^{-1})_{m'm}
    \ket{\eta^{\mathbf R m'}}.
    \label{eq:dual_translation_matrices}
\end{equation}
Both translations generally mix the orbital labels $m$. Since $\mathcal T_1$ has three distinct eigenvalues and $\mathcal T_2$ cycles its eigenvectors [Eq.~\eqref{eq:com_clock_shift}], no smaller subspace is preserved by both. The three dual orbitals at a fixed site thus carry the irreducible projective representation of the Laughlin ground space. The threefold degeneracy is a property of the entire liquid on the torus, but it is already visible in the orbital of the last electron when all the others are pinned. When $\mathbf k_*$ is allowed, Eqs.~\eqref{eq:dual_amplitude_translations} and~\eqref{eq:dual_translation_matrices} keep the same form in the basis $\ket{\eta^{\mathbf R0}}$, $\ket{\eta^{\mathbf R1}}$, $\ket{\kappa_A}$ of $\mathcal K_{\mathbf R}$ (Sec.~\ref{sec:laughlin_states_on_torus}).

Let $\ket{\Psi_a}$ denote the Laughlin states with center-of-mass factors $\Theta_a$ [Eq.~\eqref{eq:com_theta_functions}]. By the pinning isomorphism [Eq.~\eqref{eq:pinning_isomorphism}] and the intertwining relation [Eq.~\eqref{eq:pinning_translation_action}], the same matrices $D_i$ act on these states. In particular,
\begin{equation}
    \ket{\Psi_a}
    =e^{2\pi i a\epsilon/3}\hat T_2^a\ket{\Psi_0},
    \qquad a=0,1,2.
    \label{eq:translation_ground_states}
\end{equation}
Writing the $\hat T_1$ eigenvalue as $e^{2\pi iK/N_\phi}$, where $K$ is the sum of the occupied Landau orbital indices modulo $N_\phi$, gives $K=(a+\epsilon)N_e$ modulo $N_\phi$.

For aligned periods $\mathbf L_i=N_i\mathbf a_i$ with both $N_1$ and $N_2$ multiples of three, the primitive magnetic translations $\hat T(\mathbf a_1)$ and $\hat T(\mathbf a_2)$ of Eq.~\eqref{eq:sublattice_translations} commute with both elementary translations. Since elementary translations act irreducibly on the Laughlin ground space, the primitive ones multiply all of its states by the same phase. Every superposition of the three ground states then has the same density at corresponding points of $A$, $B$ and $C$. A density wave distinguishing the three sublattices would violate this equality. For the superposition in  Eq.~\eqref{eq:pinned_global_rules}, translating the ten pinned sites and the origin from $A$ to $B$ or $C$ leaves the last electron on the same many-electron state in $\ket{\kappa_B}$ or $\ket{\kappa_C}$.

On the $6\times6$ torus at zero twists, invariance under a single translation can replace the rules on $B$ and $C$. The sectors $K=6,18,30$ all have eigenvalue one under $\hat T_1^6=\hat T(\mathbf a_1)$. Conversely, if a state in $\mathcal K_A$ is invariant under $\hat T_1^6$, translating the rules on $A$ by $\pm\mathbf a_1$ shows that the same state satisfies the rules on $B$ and $C$. Hence, by Eq.~\eqref{eq:lattice_pair_kernel},
\begin{equation}
    \mathcal K_A\cap\ker(\hat T_1^6-1)
    =\ker V_1 .
    \label{eq:sublattice_invariant_kernel}
\end{equation}

\section{Fractionalization and Hall response}
\label{sec:fractionalization_hall_response}

Removing an electron at fixed flux or adding magnetic flux through the surface of the torus at fixed electron number creates quasiholes. Threading flux quanta through a handle at fixed magnetic field cycles the three ground states.

\begin{figure}[t]
    \centering
    \includegraphics[width=\columnwidth]{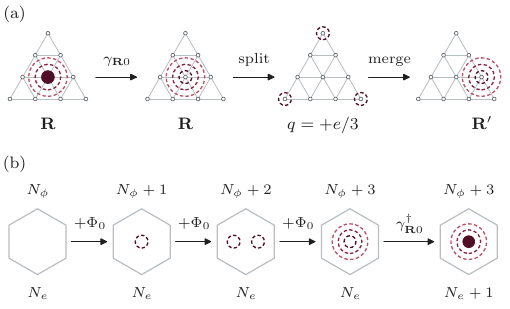}
    \caption{\textbf{Fractional charge and Hall response at $\nu=1/3$.} Filled disks mark electrons and dashed circles mark excluded orbitals. (a) Removing a central electron at $\mathbf R$ leaves three exclusions. The corresponding cubic zero can split into three quasiholes and recombine at $\mathbf R'$. Each quasihole carries charge $+e/3$ at large separation in the screened liquid. (b) At fixed area and electron number, each flux quantum $h/e$ added through the surface allows one more quasihole. After three flux quanta, $\gamma_{\mathbf R0}^\dagger$ schematically denotes electron addition where the three quasiholes coincide. Forming the new
    Laughlin ground state at $\nu=1/3$ without quasiholes
    requires a collective rearrangement. For a chemical potential in the incompressible gap, the St\v{r}eda formula gives $\sigma_{xy}=e^2/(3h)$.}
    \label{fig:fractionalization}
\end{figure}

\subsection{Fractional charge}
\label{sec:fractional_charge}

Removing an electron from a Laughlin state leaves its correlation hole in the wavefunction of the remaining electrons. At fixed magnetic flux $N_\phi$, we remove an electron from the central bubble at a site $\mathbf R$ of sublattice $A$,
\begin{equation}
    \ket{\Psi_{\sitepos}^-}=\gamma_{\sitepos 0}\ket{\Psi}.
\end{equation}
The local rules in Eq.~\eqref{eq:local_exclusion}, together with Pauli exclusion, imply
\begin{equation}
    \gamma_{\sitepos m}\ket{\Psi_{\sitepos}^-}=0,
    \qquad m=0,1,2.
    \label{eq:electron_removal}
\end{equation}
All three bubbles at $\mathbf R$ are therefore excluded from the remaining state. When the bubbles are linearly independent, the three labels at that center are absent from every term in the dual-determinant expansion. This differs from a holon in a single configuration of the original ground state expansion.
 
By Eq.~\eqref{eq:zeros_orbital_exclusion}, every remaining electron coordinate therefore has a cubic zero at $\mathbf R$. This cubic zero can be separated into three simple zeros at positions $\mathbf R_h$ anywhere on the torus, $h=1,2,3$. Each of these prescribed zeros is shared by every remaining electron coordinate and defines an elementary quasihole.

The state with three separated quasiholes $\ket{\Psi^-}$ obeys
\begin{equation}
    \gamma_{\sitepos_h 0}\ket{\Psi^-}=0,
    \qquad h=1,2,3,
    \label{eq:separated_quasiholes}
\end{equation}
as illustrated in Fig.~\ref{fig:fractionalization}(a). Adjusting the center-of-mass factor as the zeros move preserves the torus boundary conditions, while the cubic zeros between electrons remain intact. This gives a continuous family of zero modes of $V_1$ (see Appendix~\ref{app:quasihole_formation}).

At each separated quasihole, the cancellation in Eq.~\eqref{eq:pair_cancellation}, which holds at any center, restricts the pair amplitude on the two bubbles $m=1$ and $m=2$. Since the central orbital is excluded, the $03$ contribution vanishes, and hence
\begin{equation}
    \gamma_{\sitepos_h 2}\gamma_{\sitepos_h 1}
    \ket{\Psi^-}=0.
\end{equation}
A separated quasihole thus leaves the $m=0$ bubble empty. The $m=1$ and $m=2$ bubbles can each be occupied, but not both at once, because there is no $03$ pair to cancel the $12$ pair. Both conditions follow from the zeros of the wavefunction, so they hold wherever the quasihole is, including points where the three bubbles are not mutually orthogonal.
When two zeros coincide, the $m=1$ bubble is also excluded. When all three coincide, the exclusions of Eq.~\eqref{eq:electron_removal} are recovered.

The resolution of the identity $\hat P=\sum_\alpha\ket{\eta^\alpha}\bra{\gamma_\alpha}$ expresses each $\gamma_{\mathbf{R}_h0}$ through the same complete set of bubble annihilation operators on $A$. When $\mathbf{k}_*$ is allowed, we use the completed orbitals $\widetilde\gamma_\alpha$ of Eq.~\eqref{eq:completed_second_ring} and their duals in this identity. The motion of the quasiholes therefore requires no change of the reference sublattice.

The three quasiholes created by electron removal carry a total charge $+e$. Screening in the Laughlin liquid makes the integrated deficit near a well-separated quasihole insensitive to the other two. In the thermodynamic limit, with separations large compared with the correlation length, the missing electronic charge is shared by three equivalent quasiholes, each carrying $+e/3$~\cite{Laughlin_1983}. The local rules identify the three quasiholes, while screening is the additional physical ingredient that assigns a localized fractional charge to each.

\subsection{St\v{r}eda response\space and flux insertion}
\label{sec:streda_response}

The St\v{r}eda response measures the change in electron density with magnetic field at fixed chemical potential. On a torus of fixed area, increasing the field adds flux through the surface [Fig.~\ref{fig:fractionalization}(b)]. Adding one flux quantum $\Phi_0=h/e$ increases the LLL
dimension by one. The orbitals and their magnetic length must
be evaluated in the new field. At fixed electron number, the
additional flux allows one further zero in each electron
coordinate, corresponding to one quasihole.

We keep the centers of $A$ fixed as we vary the field. For $N_\phi>3N_e$ the $ 3N_e$ bubbles at the fixed centers are linearly independent. The number of orbitals orthogonal to them is therefore $N_\phi-3N_e$ [Eq.~\eqref{eq:app-remaining-single-particle-dimension}]. Each further flux quantum increases this number by one. If the bubbles already miss one orbital at $N_\phi=3N_e$, the first added flux quantum restores their independence, leaving the number of missing orbitals unchanged. For example, we hold the twelve centers of $A$ in Fig.~\ref{fig:CNO_LLL}(e) fixed at zero boundary twists and increase $N_\phi$ from 36 to 37. The rank of the 36 bubbles increases from 35 to 36, leaving one orbital orthogonal to them at each field. At $N_\phi=36$ the missing orbital is $\ket{\kappa_A}$ of Sec.~\ref{sec:kappa_construction}. The quasihole count changes from zero to one, while the number of missing orbitals stays one.

For $N_e\geq2$, cubic vanishing at all pair coincidences requires
\begin{equation}
    N_\phi\geq3N_e,
    \label{eq:maximum_laughlin_filling}
\end{equation}
as established by zero counting on the torus in Appendix~\ref{app:streda_response}. The Laughlin state saturates this bound.
Consequently, starting from $N_\phi=3N_e$, accommodating one additional electron requires three additional flux quanta [Fig.~\ref{fig:fractionalization}(b)]. 

Let $N_{\mathrm{qh}}$ denote the number of quasiholes. For the states constructed in Appendix~\ref{app:quasihole_formation}, $N_{\mathrm{qh}}=N_\phi-3N_e$, saturating the zero-counting bound [Eq.~\eqref{eq:app-quasihole-number}]. Let $r$ be the number of quasiholes created upon removing one
electron at fixed flux, and $k$ the number of quasiholes created upon
increasing the magnetic flux by one quantum at fixed electron number.
The change in the number of quasiholes is then
\begin{equation}
    \Delta N_{\mathrm{qh}}
    =k\Delta N_\phi-r\Delta N_e,
    \label{eq:defect_balance}
\end{equation}
with $r=3$ and $k=1$ for the $\nu=1/3$ Laughlin state.

Along the incompressible branch without additional quasiholes, $\Delta N_{\mathrm{qh}}=0$ gives $\Delta N_e/\Delta N_\phi=k/r=1/3$. Lower bounds on the Laughlin gap have been reported on the sphere~\cite{OpenAI_2026,Gao_2026,Scheer_2026}. Assuming that the incompressibility gap on our torus remains nonzero in the thermodynamic limit and that the chemical potential $\mu$ lies within this gap, the St\v{r}eda formula gives~\cite{Streda_1982}
\begin{equation}
    \sigma_{xy}
    =\frac{e^2}{h}
    \left.\frac{\partial N_e}{\partial N_\phi}\right|_\mu
    =\frac{1}{3}\frac{e^2}{h}.
    \label{eq:streda}
\end{equation}

The quasihole charge $e/r$ depends on the number $r$ of equivalent, screened quasiholes produced by removing one electron. The Hall conductivity also depends on the number $k$ of such quasiholes generated per flux quantum through the ratio $k/r$.

\begin{figure}[t]
    \centering
    \includegraphics[width=\columnwidth]{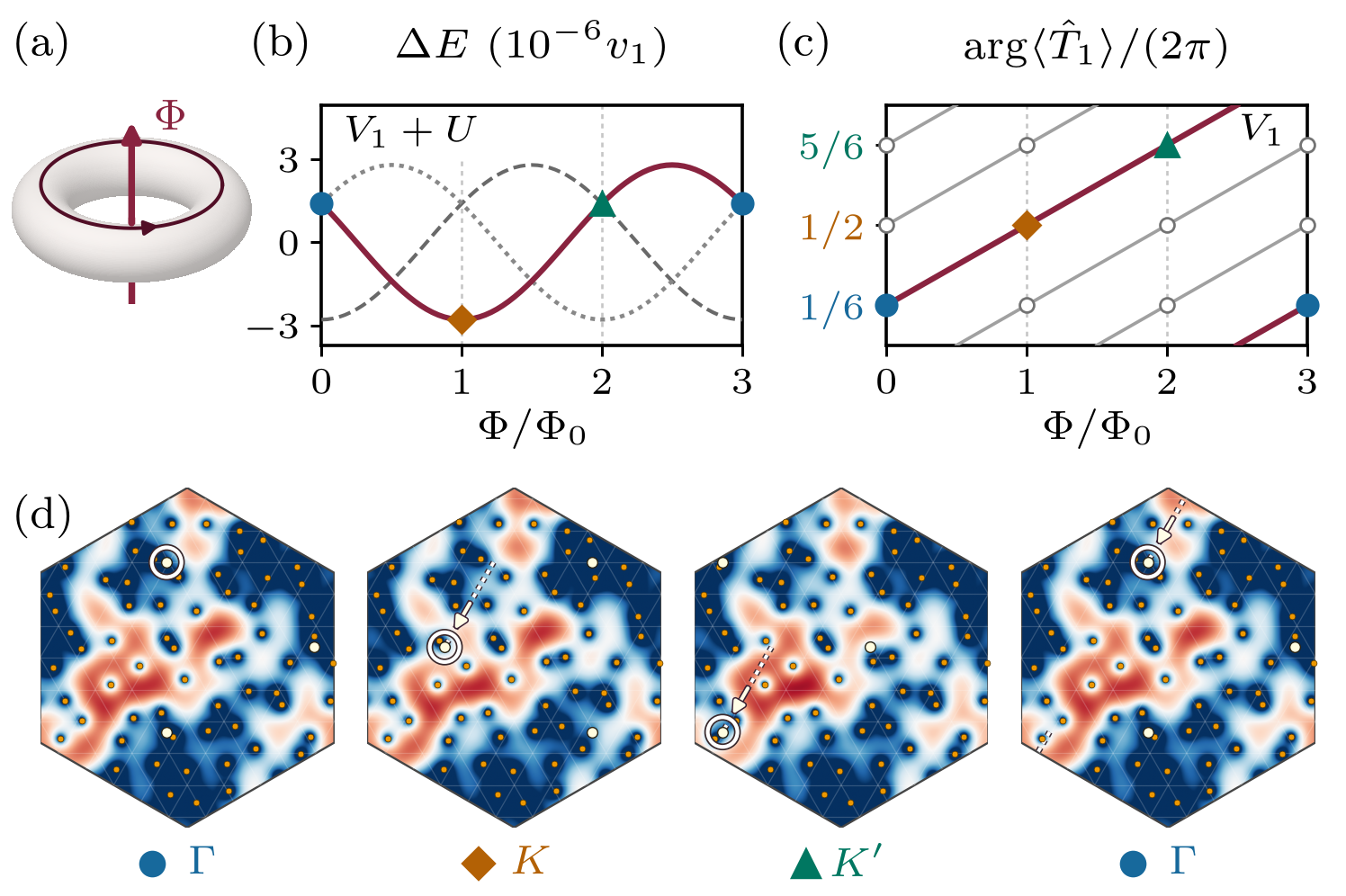}
    \caption{\textbf{Flux insertion cycles the three Laughlin ground states.} (a) Flux $\Phi$ threads a handle of the torus. (b) For six electrons, the potential $U=-0.01v_1\sum_j\cos(4\pi \xi_j)$ lifts the ground state degeneracy. Here $\xi_j$ is the fractional coordinate of electron $j$ along $\mathbf L_2$. We plot the exact energies relative to the triplet mean. (c),(d) For 64 electrons with $V_1$ alone, all three energies remain zero. Each flux quantum $\Phi_0=h/e$ advances the $\hat T_1$ eigenphase by $2\pi/3$ in (c). In (d), each lattice momentum state combines the three $\hat T_1$ sectors with equal weight. Starting from $\Gamma$,the conditional
    densities follow
    $\Gamma\to\mathrm K\to\mathrm K'\to\Gamma$
    with the same 63 electrons fixed.}
    \label{fig:handle_flux_cycle}
\end{figure}

On the torus, threading flux $\Phi$ through a handle leaves the magnetic field and the number of LLL orbitals fixed [Fig.~\ref{fig:handle_flux_cycle}(a)]. The Hall response can be formulated in terms of boundary twists~\cite{Shi_1985}. For the orientation shown, the boundary twist along $\mathbf L_1$ is $\varphi_1=2\pi\Phi/\Phi_0$. After $N_\phi$ applications of the many-electron translation $\hat T_1$ of Sec.~\ref{sec:projective_magnetic_translations}, each electron has traversed the torus once along $\mathbf L_1$, so $\hat T_1^{N_\phi}=e^{iN_e\varphi_1}$ [Eq.~\eqref{eq:app-torus-boundary-conditions}]. As we follow a $\hat T_1$ eigenstate continuously, each flux quantum advances its eigenphase by $2\pi N_e/N_\phi=2\pi/3$. After one flux quantum, the boundary conditions return to their initial values. The state thus enters the same sector as under $\hat T_2$~\cite{Oshikawa_Senthil_2006}. The translation $\hat T_2$ commutes with $V_1$ at every value of the flux, so the three sectors evolve in the same way. One flux quantum therefore acts on the whole Laughlin ground space as $\hat T_2$, up to an overall phase.

\begin{figure*}[!t]
\centering
\includegraphics[width=\textwidth]{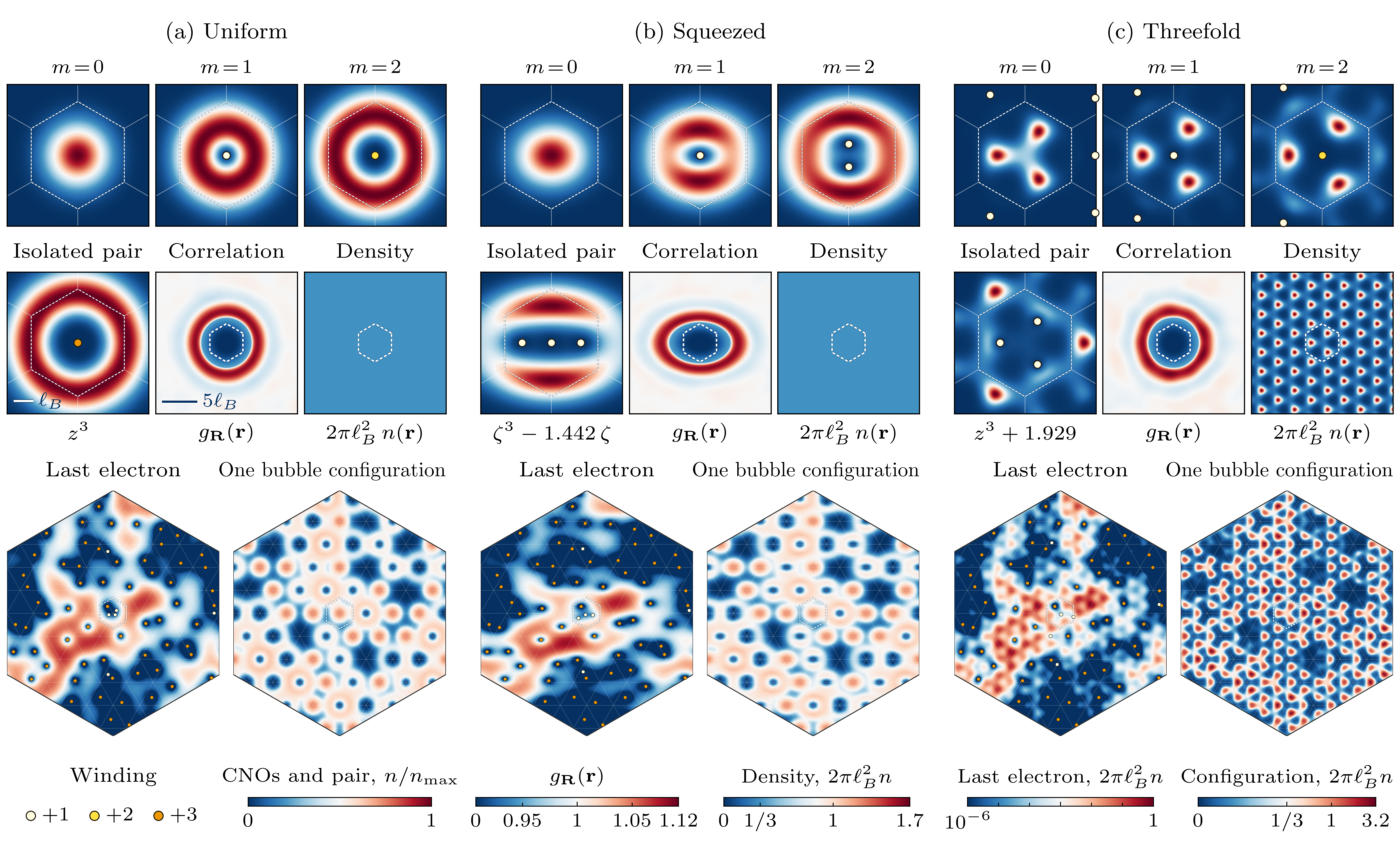}
\caption{\textbf{Pair correlations and orbital zeros.} The same three-flux cell is used for (a) the uniform field, (b) the squeezed band and (c) the threefold modulation. In each column the top panels show the projected cell natural orbitals (CNOs) and the middle left shows the electron left after central removal from a planar isolated pair. Only these densities are peak normalized. The index $m$ ranks cell concentration and need not denote angular momentum. For the 64-electron $\Gamma$ state [Fig.~\ref{fig:handle_flux_cycle}(d)], the center and right panels of the middle row show the pair correlation $g_{\mathbf R}(\mathbf r)$ at fixed $\mathbf R$ and the electron density $n(\mathbf r)$ with no electrons pinned, respectively. The dashed hexagon outlines the same cell in both maps. In all three bands, $g_{\mathbf R}$ vanishes as $r^6$ at short distances. At lower left, 62 fixed positions and one central removal leave the last electron (log scale). Even in (a), the hexagonal bubble mixes higher angular momenta into the central orbital, so the three zeros that coincide for point removal can split in the liquid. The lower right shows one illustrative Slater configuration with the same occupied sites and orbital labels in all three bands. We include the orbital overlaps. The scales for $g_{\mathbf R}$ and the Slater density are linear between ticks.}
\label{fig:bubble_pinning_symmetry}
\end{figure*}

For $N_e=64$ and $N_\phi=192$, the three sectors have $K=32,96,160$ at zero twist. Starting in the $K=32$ sector, successive flux quanta take the state through $K=96$ and $160$ and back to $32$ [Fig.~\ref{fig:handle_flux_cycle}(c)]. In the ground space, the common eigenstates of the translations of all electrons by $\mathbf a_1$ and $\mathbf a_2$ have lattice momenta $\Gamma$, $\mathrm K$ and $\mathrm K'$. Starting from the state at $\Gamma$, successive flux quanta give $\mathrm K$, $\mathrm K'$, and then $\Gamma$ [Fig.~\ref{fig:handle_flux_cycle}(d)]. With 63 electron positions fixed, each step shifts the three center-of-mass zeros by $-\mathbf L_2/3$ while the zeros bound to the fixed electrons remain in place [Eq.~\eqref{eq:conditional_com_translations}]. Three flux quanta through the handle return the state to itself up to a phase. For $V_1$ alone, this cycle of the three zero modes is exact on a finite torus and requires no assumption about the gap in the thermodynamic limit.

\section{Discussion}
\label{sec:discussion}

We have shown that constraints on pairs of electrons in the projected CNOs, which we call bubbles, determine the entire $\nu=1/3$ Laughlin ground space. We start from the interaction without assuming a trial wavefunction. On a triangular auxiliary lattice with one electron per site on average, requiring zero energy for $V_1$ gives two types of rules. The local rules act at each site: an electron in the $m=0$ bubble excludes the $m=1$ and $m=2$ bubbles, while these two can be occupied together. This is the correlation hole of the Laughlin state expressed in local orbitals. Taken alone on one sublattice, these local rules still allow exponentially many states. The global rules connect the sites, by requiring the amplitudes for removing pairs of electrons to cancel coherently across the lattice. On a torus with $N_e\geq 3$, the local rules and the first three global rules enforce a cubic zero wherever two electrons meet and leave exactly the three Laughlin states. In a uniform magnetic field the result is a bubbling liquid of uniform bulk density, in which every site fluctuates among five occupations. For the equal mixture of the three Laughlin states, and at a site where the three bubbles $m=0,1,2$ are mutually orthogonal, a single number, the doublon probability $p$, fixes how often each of them occurs. The site has one electron in the $m=0$ bubble with probability $1/3$, one electron in the $m=1$ or $m=2$ bubble with probability $1/3-p$ each, and holons and doublons are equally likely, with probability $p$ each. The same number fixes the coefficient of the $r^6$ law with which the pair distribution function vanishes at short distances, so it connects the local occupations to the correlation hole.

This description also gives a local and intuitive picture of fractionalization. When we remove an electron from $m=0$ bubble at one site, its correlation hole stays behind, and all three bubbles at that site are empty. This hole is not tied to the site. It can separate into three quasiholes, once they are far apart, screening in the liquid assigns a charge $+e/3$ to each one. The same counting underlies the St\v{r}eda response. In a filled Landau level, each additional flux quantum provides one orbital, which accommodates one electron. In the Laughlin liquid, each additional flux quantum instead creates one quasihole. Since an electron with its correlation hole takes the place of three quasiholes, three flux quanta are needed to accommodate one more electron. When the chemical potential lies in a nonzero incompressibility gap, this gives $\sigma_{xy}=e^2/(3h)$.

A central consequence of our construction is that the Laughlin states are the exact ground states of a frustration-free lattice Hamiltonian acting within the LLL. Each rule defines a positive term centered at one site, and the Laughlin states have zero energy for every term separately, even though the terms need not commute because the bubbles overlap. The ground space therefore does not depend on how strongly each rule is enforced. We can multiply every term by a different positive weight, which may vary from site to site, and the ground states remain exactly the same. This holds for the local and global rules on one sublattice, and also for the local rules alone on the full lattice [Eq.~\eqref{eq:local_rule_kernel}]. We thus obtain a large family of lattice Hamiltonians, including inhomogeneous ones without translation symmetry, whose ground-state wavefunctions are known exactly. The weights do change the excited states. How the excitation spectrum depends on them, and under which conditions the gap remains open in the thermodynamic limit, are questions that we leave for future work.

Our construction also suggests extensions to other fractional states. For the Laughlin states at $\nu=1/q$ with odd $q$, an electron in the central bubble excludes the bubbles $m=1,\dots,q-1$ at the same site, and the corresponding rules follow from the pseudopotentials $V_1,V_3,\dots,V_{q-2}$. For parent interactions involving more than two electrons~\cite{Read_Rezayi_1999}, we expect analogous constraints on the removal of larger clusters. The fractions of the Jain sequence $\nu=p/(2p+1)$ with $p\geq2$~\cite{Jain_1989} are a different challenge. Above $\nu=1/3$ the electrons can no longer avoid $V_1$ completely [Eq.~\eqref{eq:maximum_laughlin_filling}], so the rules cannot all be satisfied at once. Understanding which local correlations replace them is the subject of ongoing work.

More broadly, the bubbles are not specific to the LLL. They require only the projector onto the band and a real-space cut. We can therefore construct them for any single-particle Hamiltonian using the CNO method described here. The orbital overlaps and the projected interaction determine the pair constraints. For example, a uniform squeeze distorts the correlation hole but leaves the bulk density uniform, whereas a threefold modulation of the magnetic field produces a liquid with a strongly varying density (Fig.~\ref{fig:bubble_pinning_symmetry}). In both cases the projected contact interaction still has three Laughlin ground states, with three zeros following each electron.
In a generic Chern band the wavefunctions are not holomorphic, and we do not expect the constraints to be satisfied exactly. We can still identify the pairs of local orbitals that cost the most energy and ask to what extent the electrons avoid them at all sites simultaneously. In a companion paper, we apply this approach to twisted MoTe$_2$~\cite{Queiroz_FCI_dual}.

The same orbitals are also a natural starting point for crystalline phases, the competing phases with the liquid. In a crystal, the bubbles are occupied in a regular pattern. The three sublattices that we have identified can also be useful to understand crystallization. In the liquid they are equivalent, and any of them can be used to describe the same ground space (Sec.~\ref{sec:choice_sublattice}). A crystal with one electron per site of $A$, for example, singles out one sublattice and breaks this equivalence. We explore this description in a separate work~\cite{Paiva_Queiroz_crystalline}. Liquids and crystals are usually described by very different wavefunctions. Here, they differ in how the same local orbitals are occupied and correlated, which may offer a new way to understand how these phases compete.

\emph{Note added.} In the final stages of completing this manuscript, we became aware of a closely related argument in Ref.~\cite{Zhao_2026}, where they construct a two-band lattice Hamiltonian for which the three Laughlin-like states are the only ground states at $\nu=1/3$. In our notation, their lattice pair constraints require the Wronskian and its first derivative to vanish at both sites of each unit cell. As in Sec.~\ref{sec:full_lattice_vs_one_sublattice}, counting zeros then forces the Wronskian to vanish everywhere. 

\begin{acknowledgments}
We acknowledge fruitful discusions with Victor Lievens, Harshitra Mahalingham, Nish Verma, Steve Simon and Di Xiao. C.P. is supported by the Israel Science Foundation (ISF) grant No. 2307/24. C.P. thanks the Alexander Zaks scholarship for its support. R.Q. is supported by the Sloan Research Fellowship (FG-2025-24714), the National Science Foundation under CAREER Award No.~DMR-2340394, the Air Force Office of Scientific Research under agreement number FA9550261B299 and the Army Research Office Early Career Grant No. W911NF-26-1-A283. 
The development of the physical concepts in this work was entirely done by the authors. Generative AI models (Claude Opus 5.5 and Codex Astra 6.1) were used to help develop analytical proofs and numerical code, and the authors take full responsibility for the results and presentation.
The Flatiron Institute is a division of the Simons Foundation. 
\end{acknowledgments}

\bibliography{Bibliography}

\clearpage

\onecolumngrid

\appendix
\setcounter{secnumdepth}{2}
\section{Lowest Landau level conventions and CNOs}
\label{app:lll-conventions-CNOs}

In this appendix, we introduce the lowest-Landau-level wavefunctions and magnetic translation conventions used throughout the paper. We construct the magnetic-Bloch basis on the torus and derive the projected CNOs associated with the circular real-space cut defined in Sec.~\ref{sec:local_orbital_construction}. We then construct the periodized bubbles, establish their correspondence with local Taylor coefficients, and discuss their orthogonality properties.

\subsection{Landau gauge and LLL wavefunctions}
\label{app:ll-gauge}

We consider a single particle in a uniform magnetic field and work in the Landau gauge
\begin{equation}
\mathbf A=\ell_B^{-2}(-y,0),
\qquad
\mathbf B=\nabla\times\mathbf A=+\ell_B^{-2}\hat{\mathbf z},
\label{eq:app_Landau_gauge}
\end{equation}
with $\ell_B$ the magnetic length. Writing the kinetic momentum $\bm\pi=\mathbf p-\mathbf A$ with $\mathbf p=-i\nabla$, the LLL consists of states annihilated by the lowering operator
\begin{equation}
b=\frac{\ell_B}{\sqrt2}\left(\pi_x+i\pi_y\right),
\qquad
\pi_x=-i\partial_x+\ell_B^{-2}y,
\qquad
\pi_y=-i\partial_y .
\label{eq:app-ll-lowering}
\end{equation}
In the complex coordinate $z=x+iy$, using $\partial_x+i\partial_y=2\partial_{\bar z}$, we obtain
\begin{equation}
\pi_x+i\pi_y=-i\left(2\partial_{\bar z}+\tfrac{1}{2\ell_B^{2}}(z-\bar z)\right),
\end{equation}
The LLL condition $b\psi=0$ is solved by
\begin{equation}
\psi(z)=e^{-\frac{y^{2}}{2\ell_B^{2}}}\,f(z),
\label{eq:app-ll-holomorphic}
\end{equation}
with $f(z)$ an arbitrary holomorphic function.

Translating a charged particle in a uniform magnetic field requires a compensating gauge transformation, implemented by the magnetic translation operator for a shift by $\mathbf l$~\cite{Haldane_Rezayi_1985,Wen_2012},
\begin{equation}
t(\mathbf l)=e^{\mathbf l\cdot(\nabla-i\mathbf A)-i\ell_B^{-2}\mathbf l\times\mathbf{r}},
\qquad
\mathbf l\times\mathbf{r}\equiv l_xy-l_yx .
\label{eq:app-ll-magnetic-translation}
\end{equation}
In the Landau gauge defined in Eq.~\eqref{eq:app_Landau_gauge}, this becomes
\begin{equation}
t(\mathbf l)=e^{\,\mathbf l\cdot\nabla+i\ell_B^{-2}l_y x},
\end{equation}
which acts on a wavefunction as an ordinary translation dressed by a phase,
\begin{equation}
t(\mathbf l)\,\psi(\mathbf{r})=e^{\,i\ell_B^{-2}l_y\left(x+\frac{1}{2}l_x\right)}\,\psi(\mathbf{r}+\mathbf l).
\label{eq:app-ll-magnetic-translation-explicit}
\end{equation}
The generators of two magnetic translations have the central commutator $i\ell_B^{-2}\,\mathbf l_1\times\mathbf l_2$. The Baker--Campbell--Hausdorff formula therefore gives the magnetic translation algebra
\begin{equation}
t(\mathbf l_1)\,t(\mathbf l_2)
=e^{\frac{i}{2\ell_B^{2}}\,\mathbf l_1\times\mathbf l_2}\,t(\mathbf l_1+\mathbf l_2)
=e^{\frac{i}{\ell_B^{2}}\,\mathbf l_1\times\mathbf l_2}\,t(\mathbf l_2)\,t(\mathbf l_1).
\label{eq:app-ll-magnetic-algebra}
\end{equation}
For the magnetic Bloch expansion we choose axes with the first primitive vector along $x$ and place the orbital centers on an auxiliary lattice $\mathbf{R}=n_1\mathbf{a}_1+n_2\mathbf{a}_2$ with primitive vectors $\mathbf{a}_1=a(1,0)$ and $\mathbf{a}_2=a(\omega_1,\omega_2)$, which in complex notation read $a_1=a$ and $a_2=a\omega$, where $\omega=\omega_1+i\omega_2$, with $\omega=e^{i\pi/3}$ for the triangular lattice of the main text. The modulus of the full torus is $\tau=L_2/L_1=(N_2/N_1)\omega$. The elementary single-electron magnetic translations are
\begin{equation}
T_1=t(\mathbf{a}_1) = e^{a\partial_{x}},
\qquad
T_2=t(\mathbf{a}_2) = e^{a\left(\omega_1\partial_x+\omega_2\partial_y\right)+i\ell^{-2}_{B}a\omega_2 x},
\qquad
T_{\mathbf{R}}=T_1^{-n_1}T_2^{-n_2},
\label{eq:app-ll-T1T2}
\end{equation}
The operator $T_{\mathbf{R}}$ moves a state centered at the origin to $\mathbf{R}$. The phase in Eq.~\eqref{eq:app-ll-magnetic-algebra} is set by the magnetic flux through the unit cell, $\mathbf{a}_1\times \mathbf{a}_2=\mathrm{Im}(\bar a_1a_2)$. For one flux quantum per unit cell,
\begin{equation}
\mathrm{Im}(\bar a_1a_2)=2\pi\ell_B^{2} ,
\label{eq:app-ll-one-flux}
\end{equation}
so $T_1$ and $T_2$ commute,
\begin{equation}
[T_1,T_2]=0 ,
\end{equation}
and may be diagonalized simultaneously.

The simultaneous eigenstates of $T_1$ and $T_2$ within the LLL are constructed from theta functions with characteristics~\cite{Mumford_theta}. We use the definition
\begin{equation}
\vartheta
\begin{bmatrix}
a\\ b
\end{bmatrix}
(z,\omega)=\sum_{n\in\mathbb Z}
\exp\left[
i\pi\omega (n+a)^2
+
2\pi i(n+a)(z+b)
\right],
\qquad
\mathrm{Im}\,\omega>0 ,
\label{eq:theta-function-convention}
\end{equation}
which obeys the quasi-periodicity relations
\begin{align}
\vartheta\begin{bmatrix}a\\ b\end{bmatrix}(z+1,\omega)
&=e^{2\pi i a}\,
\vartheta\begin{bmatrix}a\\ b\end{bmatrix}(z,\omega),
\nonumber\\
\vartheta\begin{bmatrix}a\\ b\end{bmatrix}(z+\omega,\omega)
&=e^{-2\pi i b}\,e^{-i\pi\omega-2\pi iz}\,
\vartheta\begin{bmatrix}a\\ b\end{bmatrix}(z,\omega).
\label{eq:app-ll-theta-quasiperiodicity}
\end{align}
We look for an LLL state $\psi_{\mathbf k}(z)=\mathcal N e^{-y^2/(2\ell_B^2)}f_{\mathbf k}(z)$ that satisfies the magnetic-Bloch conditions
\begin{equation}
T_i\ket{\psi_{\mathbf k}}=e^{i\mathbf a_i\cdot\mathbf k}\ket{\psi_\mathbf{k}}=e^{2\pi i k_i}\ket{\psi_{\mathbf k}},
\label{eq:app-ll-bloch-conditions}
\end{equation}
where $\mathbf{k}=k_1 \mathbf{b}_1+k_2 \mathbf{b}_2$ and $\mathbf{b}_i$ are the reciprocal lattice vectors satisfying $\mathbf{a}_i\cdot \mathbf{b}_j=2\pi\delta_{ij}$. Acting with the explicit magnetic translations in Eq.~\eqref{eq:app-ll-magnetic-translation-explicit} reduces the magnetic-Bloch conditions to conditions on the holomorphic factor $f_{\mathbf{k}}(z)$.
For $T_1$, the translation is along the $x$ direction, so there is no gauge phase and the Gaussian factor is unchanged. For $T_2$, the gauge phase combines with the shifted Gaussian to give
\begin{equation}
e^{-y^2/(2\ell_B^2)}
    \exp\left[
    \frac{ia\omega_2}{\ell_B^2}z
    +
    \frac{ia^2\omega_2\omega}
    {2\ell_B^2}
    \right].
\label{eq:app-ll-T2-holomorphic-factor}
\end{equation}
Using the one-flux condition in Eq.~\eqref{eq:app-ll-one-flux}, the exponential factor reduces to $e^{2\pi iz/a+i\pi\omega}$. The magnetic-Bloch conditions therefore become
\begin{align}
f_{\mathbf{k}}\left(z+a_1\right)&=e^{2\pi i k_1}\,f_{\mathbf{k}}\left(z\right),
\nonumber\\
f_{\mathbf{k}}\left(z+a_2\right)&=e^{2\pi i k_2}\,e^{-i\pi\omega-2\pi i\frac{z}{a}}\,f_{\mathbf{k}}\left(z\right).
\label{eq:app-ll-f-conditions}
\end{align}
Comparing these conditions with the theta-function quasi-periodicity relations in Eq.~\eqref{eq:app-ll-theta-quasiperiodicity} fixes the characteristics to $a=k_1$ and $b=-k_2$. Since the space of holomorphic functions with these quasi-periodicity factors is one-dimensional, the solution is unique up to normalization with 
\begin{equation}
\psi_{\mathbf{k}}(z)=\mathcal{N}e^{-\frac{y^{2}}{2\ell_B^{2}}}\,f_{\mathbf{k}}\left(z\right)\qquad
f_{\mathbf{k}}\left(z\right)=\vartheta\begin{bmatrix}k_1\\-k_2\end{bmatrix}\!\left(\frac{z}{a},\omega\right).
\label{eq:app-ll-magnetic-bloch}
\end{equation}
On the torus, the magnetic boundary conditions restrict the allowed values of $\mathbf{k}$. For a torus with periods $\mathbf L_i=N_i\mathbf a_i$, we impose
\begin{equation}
    t(\mathbf L_i)\ket{\psi_{\mathbf{k}}}
    =e^{i\varphi_i}\ket{\psi_{\mathbf{k}}},
    \label{eq:app-torus-boundary-conditions}
\end{equation}
where $\varphi_i\in[0,2\pi[$ are the boundary twists along the two
noncontractible cycles of the torus. Since
$t(\mathbf L_i)=T_i^{N_i}$, the magnetic-Bloch conditions
in Eq.~\eqref{eq:app-ll-bloch-conditions} imply
\begin{equation}
    e^{2\pi i N_i k_i}=e^{i\varphi_i}.
\end{equation}
The allowed magnetic-Bloch momenta are therefore
\begin{equation}
    k_i=\frac{\alpha_i+\varphi_i/(2\pi)}{N_i},
    \qquad \alpha_i=0,\ldots,N_i-1.
    \label{eq:app-discrete-bloch-grid}
\end{equation}
Since the area of the torus is
\begin{equation}
    A=|\mathbf L_1\times\mathbf L_2|
    =2\pi\ell_B^2N_1N_2,
\end{equation}
the total number of magnetic flux quanta is
$N_\phi=N_1N_2$. The discrete magnetic-Bloch grid thus
contains precisely $N_\phi$ states, which form an
orthonormal basis of the LLL when normalized on the torus with $\mathcal{N}=(\sqrt{\pi}\ell_{B}aN_{\phi})^{-1/2}$, independent of $\mathbf{k}$. The projector onto the
LLL is consequently given by
\begin{equation}
    \hat P=\sum_{\mathbf{k}}\ket{\psi_{\mathbf{k}}}\bra{\psi_{\mathbf{k}}}.
    \label{eq:app-lll-projector}
\end{equation}

\subsection{Circular real-space cut}
\label{app:hard_cut}

As discussed in Sec.~\ref{sec:local_orbital_construction}, we consider a circular region of radius $r_c=\sqrt{6}\ell_B$, enclosing three magnetic flux quanta. On the plane, the corresponding real-space cut centered at $\mathbf R$ is defined by
\begin{equation}
    \Pi_{\mathbf R}
    =
    \int_{\mathbb R^2}d^2\mathbf r\,
    w(|\mathbf r-\mathbf R|)
    \ket{\mathbf r}\bra{\mathbf r},
    \label{eq:app-plane-cut}
\end{equation}
where $w(r)=\Theta(r_c-r)$.

We first consider the cut centered at the origin. Introducing polar coordinates through $z=re^{i\theta}$, the normalized angular-momentum orbitals of the LLL are given in the Landau gauge by
\begin{equation}
    \phi_m(z)
    =
    \frac{1}{\sqrt{2\pi\ell_B^2m!}}
    \left(\frac{z}{\sqrt{2}\ell_B}\right)^m
    e^{-y^2/(2\ell_B^2)-z^2/(4\ell_B^2)},
    \label{eq:app-angular-momentum-orbitals}
\end{equation}
where $m=0,1,\ldots$. Their probability densities are
\begin{equation}
    |\phi_m(\mathbf r)|^2
    =
    \frac{1}{2\pi\ell_B^2m!}
    \left(\frac{r^2}{2\ell_B^2}\right)^m
    e^{-r^2/(2\ell_B^2)}.
    \label{eq:app-angular-momentum-density}
\end{equation}

The angular-momentum orbitals belong to the LLL and satisfy $\hat P\ket{\phi_m}=\ket{\phi_m}$. The matrix elements of the projected real-space cut are
\begin{equation}
    \bra{\phi_m}\hat P\Pi_{\mathbf 0}\hat P\ket{\phi_{m'}}
    =
    \int_{\mathbb R^2}d^2\mathbf r\,
    \phi_m^*(\mathbf r)w(r)\phi_{m'}(\mathbf r).
    \label{eq:app-planar-CNO-matrix}
\end{equation}
For a rotationally symmetric weight $w(r)$, the angular dependence of the integrand is entirely contained in the factor $e^{i(m'-m)\theta}$. The angular integration therefore gives
\begin{equation}
    \bra{\phi_m}\hat P\Pi_{\mathbf 0}\hat P\ket{\phi_{m'}}
    =
    \delta_{mm'}\lambda_m,
\end{equation}
where
\begin{equation}
    \lambda_m
    =
    2\pi\int_0^\infty dr\,r\,w(r)|\phi_m(r)|^2.
    \label{eq:app-planar-lambda-integral}
\end{equation}
The angular-momentum orbitals thus diagonalize the projected real-space cut independently of the particular choice of radial weight.

For the circular cut, substituting Eq.~\eqref{eq:app-angular-momentum-density} into Eq.~\eqref{eq:app-planar-lambda-integral} and introducing the dimensionless radial coordinate $u=r^2/(2\ell_B^2)$ gives
\begin{equation}
    \lambda_m
    =
    \frac{1}{m!}\int_0^3du\,u^me^{-u}
    =
    1-e^{-3}\sum_{k=0}^m\frac{3^k}{k!},
    \label{eq:app-planar-CNO-spectrum}
\end{equation}
which reproduces the spectrum in Eq.~\eqref{eq:CNO_planar_spectrum}. Since $\lambda_m-\lambda_{m+1}
=e^{-3}3^{m+1}/(m+1)!>0$, the ordering of the projected CNOs by decreasing occupation of the cut coincides with the ordering of the angular-momentum orbitals by increasing angular momentum. The total spectral weight is
\begin{align}
    \sum_{m=0}^\infty\lambda_m
    &=
    \int_0^3du\,e^{-u}
    \sum_{m=0}^\infty\frac{u^m}{m!}
    \nonumber\\
    &=3,
\end{align}
corresponding to the number of magnetic flux quanta enclosed by the circular cut.

The projected CNOs centered at an arbitrary lattice site $\mathbf R$ are obtained by magnetic translation,
\begin{equation}
    \ket{\gamma_{\sitepos m}}
    =
    T_{\mathbf R}\ket{\phi_m},
    \label{eq:app-planar-CNO-translation}
\end{equation}
with the same eigenvalue spectrum. On the plane, these orbitals coincide with the bubbles introduced in Sec.~\ref{sec:local_orbitals}. Since $T_{\mathbf{R}}$ multiplies the translated orbitals by a phase that depends on the position but not on $m$, their ratios are those of Eq.~\eqref{eq:app-angular-momentum-orbitals} with $z\rightarrow z-z_{\sitepos}$, which gives Eq.~\eqref{eq:bubble_wavefunctions}.

The real-space cuts centered at different lattice sites are related by magnetic translations, $\Pi_{\mathbf R}
=T_{\mathbf R}\Pi_{\mathbf 0}T_{\mathbf R}^\dagger$. Since magnetic translations by auxiliary lattice vectors preserve the torus LLL, $[\hat P,T_{\mathbf R}]=0$, it follows that
\begin{equation}
    \hat P\Pi_{\mathbf R}\hat P
    =
    T_{\mathbf R}(\hat P\Pi_{\mathbf 0}\hat P)
    T_{\mathbf R}^\dagger.
    \label{eq:app-CNO-cut-translation}
\end{equation}
Consequently, the eigenvalue spectrum is independent of the lattice site, and we may choose the CNOs so that
\begin{equation}
    \hat P\ket{\tau_{\mathbf R m}}
    =
    T_{\mathbf R}\hat P\ket{\tau_{0m}}.
    \label{eq:app-CNO-translations}
\end{equation}
It is therefore sufficient to diagonalize the projected real-space cut at a single lattice site to construct the projected CNOs at all lattice sites. The resulting eigenvalue spectrum and the probability densities of the first three projected CNOs are shown in Fig.~\ref{fig:CNO_LLL} for $\omega=e^{i\pi/3}$ and $N_1=N_2=6$.

\subsection{Periodized bubbles and local Taylor coefficients}
\label{app:periodized_bubbles}

On a finite torus, we construct the bubbles by periodizing the planar angular-momentum orbitals with the appropriate magnetic boundary conditions.

We write the sum of magnetically translated orbitals as
\begin{equation}
    s_{\mathbf R m}\ket{\gamma_{\mathbf R m}}
    =
    \sum_{p,q\in\mathbb Z}
    e^{-i(p\varphi_1+q\varphi_2)}
    t(\mathbf L_1)^p
    t(\mathbf L_2)^q
    T_{\mathbf R}\ket{\phi_m},
    \label{eq:app-periodized-bubbles}
\end{equation}
with $\varphi_1$ and $\varphi_2$ the boundary twists of Eq.~\eqref{eq:app-torus-boundary-conditions}. Here $s_{\mathbf R m}$ is the norm of the right-hand side on the torus. For $m\leq N_\phi-2$, the counting in Appendix~\ref{app:bubble_completeness} guarantees an LLL state whose first nonzero Taylor coefficient at $\mathbf R$ is of order $m$, so $s_{\mathbf R m}>0$. Division by this norm then defines the normalized orbital $\ket{\gamma_{\mathbf R m}}$.
Since the torus encloses an integer number of magnetic flux quanta, $t(\mathbf L_1)$ and $t(\mathbf L_2)$ commute. The periodized orbitals therefore satisfy the magnetic boundary conditions in Eq.~\eqref{eq:app-torus-boundary-conditions}. We use the phase convention of Eq.~\eqref{eq:app-ll-T1T2} at lattice sites and $T_{\mathbf R}=t(-\mathbf R)$ elsewhere. At the lattice sites the two operators differ at most by a sign.

For centers on the auxiliary lattice, $T_{\mathbf R}$ commutes with the periodization
procedure, and the normalized bubbles satisfy
$\ket{\gamma_{\sitepos m}}=T_{\mathbf R}\ket{\gamma_{0m}}$.

To relate bubble overlaps to Taylor coefficients, we first place the center of the bubble at the origin. For an LLL wavefunction of the form of Eq.~\eqref{eq:app-ll-holomorphic}, we introduce the local analytic function
\begin{equation}
    h(z)
    =
    e^{z^2/(4\ell_B^2)}f(z).
\end{equation}
The wavefunction can then be expressed as
\begin{equation}
    \psi(z)
    =
    e^{-\frac{y^2}{2\ell_B^2}
       -\frac{z^2}{4\ell_B^2}}h(z).
\end{equation}

Using the angular-momentum orbitals in Eq.~\eqref{eq:app-angular-momentum-orbitals}, the overlap with the planar orbital $\phi_m$ is
\begin{align}
    \braket{\phi_m|\psi}_{\mathbb R^2}
    &=
    \frac{1}
    {\sqrt{2\pi\ell_B^2m!}
    (\sqrt{2}\ell_B)^m}
    \int_{\mathbb R^2}d^2\mathbf r\,
    \bar z^m h(z)e^{-|z|^2/(2\ell_B^2)}
    \nonumber\\
    &=
    \frac{\sqrt{2\pi\ell_B^2}
    (\sqrt{2}\ell_B)^m}{\sqrt{m!}}
    h^{(m)}(0).
    \label{eq:app-bubble-taylor-coefficient}
\end{align}
In the second equality, we use polar coordinates and the angular integration selects the term proportional to $z^m$ in the Taylor expansion of $h(z)$ around the origin, while the radial integration fixes the proportionality factor. Thus, the overlap with the $m$th bubble measures the $m$th Taylor coefficient of $h(z)$, which is proportional to $\psi/\phi_0$.

On the torus, the overlap with a periodized bubble still measures a local Taylor coefficient. Let $\mathrm{u.c.}_{\rm T}$ denote the fundamental unit cell of the torus spanned by $\mathbf L_1$ and $\mathbf L_2$, and define $\mathbf L_{pq}=p\mathbf L_1+q\mathbf L_2$.
Using the magnetic boundary conditions,
\begin{equation}
    t(\mathbf L_1)^p t(\mathbf L_2)^q\ket{\psi}
    =
    e^{i(p\varphi_1+q\varphi_2)}\ket{\psi},
\end{equation}
and substituting the periodized bubble defined in Eq.~\eqref{eq:app-periodized-bubbles}, we obtain
\begin{align}
&s_{0m}\braket{\gamma_{0m}|\psi}_{\mathbb T^2}
    \nonumber\\
    &=
    \sum_{p,q\in\mathbb Z}
    \int_{\mathrm{u.c.}_{\rm T}}d^2\mathbf r\,
    \left[
    t(\mathbf L_1)^p t(\mathbf L_2)^q\phi_m
    \right]^*(\mathbf r)
e^{i(p\varphi_1+q\varphi_2)}\psi(\mathbf r)
    \nonumber\\
    &=
    \sum_{p,q\in\mathbb Z}
    \int_{\mathrm{u.c.}_{\rm T}}d^2\mathbf r\,
    \left[
    t(\mathbf L_1)^p t(\mathbf L_2)^q\phi_m
    \right]^*(\mathbf r)
    \left[
    t(\mathbf L_1)^p t(\mathbf L_2)^q\psi
    \right](\mathbf r)
    \nonumber\\
    &=
    \sum_{p,q\in\mathbb Z}
    \int_{\mathrm{u.c.}_{\rm T}}d^2\mathbf r\,
    \phi_m^*(\mathbf r+\mathbf L_{pq})
    \psi(\mathbf r+\mathbf L_{pq})
    \nonumber\\
    &=
    \sum_{p,q\in\mathbb Z}
    \int_{\mathrm{u.c.}_{\rm T}+\mathbf L_{pq}}
    d^2\mathbf r\,
    \phi_m^*(\mathbf r)\psi(\mathbf r)
    \nonumber\\
    &=
    \int_{\mathbb R^2}d^2\mathbf r\,
    \phi_m^*(\mathbf r)\psi(\mathbf r).
    \label{eq:app-bubble-unfolding}
\end{align}
The magnetic translation phases cancel because the same translation acts on both wavefunctions, one of which is complex conjugated. The translated fundamental unit cells tile the entire plane, yielding the last equality. Here $\psi$ on the right-hand side denotes the magnetic-periodic extension of the torus wavefunction. Although this extension is not square-integrable on the plane, the integral converges because of the Gaussian localization of $\phi_m$.

Combining Eqs.~\eqref{eq:app-bubble-taylor-coefficient} and \eqref{eq:app-bubble-unfolding} gives
\begin{equation}
    \braket{\gamma_{0m}|\psi}_{\mathbb T^2}
    =
    \frac{\sqrt{2\pi\ell_B^2}
    (\sqrt{2}\ell_B)^m}
    {\sqrt{m!}\,
    s_{0m}}
    h^{(m)}(0).
\end{equation}
Normalization therefore changes only the proportionality factor between the orbital amplitude and the corresponding Taylor coefficient.

Since the factor $e^{z^2/(4\ell_B^2)}$ relating $h(z)$ and $f(z)$ is nonvanishing, the simultaneous vanishing of the first $q$ Taylor coefficients of $h(z)$ is equivalent to a zero of order at least $q$ of $f(z)$ at the origin. By magnetic translation, and using the same periodization procedure, this correspondence extends to bubbles centered at any position $\mathbf{R}$. Consequently,
\begin{equation}
    \psi(z)=O\bigl(|z-z_{\sitepos}|^q\bigr)
    \quad\Longleftrightarrow\quad
    \braket{\gamma_{\sitepos m}|\psi}=0,
    \qquad
    m=0,\ldots,q-1,
    \label{eq:app-torus-zeros-orbital-exclusion}
\end{equation}
for all bubbles with nonzero norm. This establishes the extension of Eq.~\eqref{eq:zeros_orbital_exclusion} to the torus.
For the magnetic Bloch state $ \ket{\psi_{\mathbf k}}$, the same expansion gives
\begin{equation}
    \braket{\gamma_{\mathbf R m}|\psi_{\mathbf k}}
    =\frac{(\sqrt{2}\ell_B)^m}{\sqrt{m!}\,s_{\mathbf R m}}
    \left.\partial_z^m
    \left[\frac{\mathcal N f_{\mathbf k}(z)}{q_{\mathbf R}(z)}\right]\right|_{z=z_{\mathbf R}} .
    \label{eq:app-normalized-bloch-overlap}
\end{equation}
Here $q_{\mathbf R}$ is the holomorphic part of the translated planar central orbital. For $\mathbf{R}=n_1\mathbf{a}_1+n_2\mathbf{a}_2$,
\begin{equation}
    q_{\mathbf R}(z)=\frac{(-1)^{n_1n_2}}{\sqrt{2\pi\ell_B^2}}
    \exp\!\left[-\frac{(z-z_{\mathbf R})^2}{4\ell_B^2}
    -\frac{iR_y}{\ell_B^2}\left(z-\frac{z_{\mathbf R}}{2}\right)\right].
    \label{eq:app-local-central-frame}
\end{equation}

\subsection{Orthogonality of bubbles}
\label{app:bubble_orthogonality}

On the plane, bubbles centered at the same site are mutually orthogonal since they carry distinct angular momenta and magnetic translations are unitary,
\begin{equation}
    \braket{\gamma_{\sitepos m}|\gamma_{\sitepos m'}}
    =
    \delta_{mm'}.
\end{equation}

On a finite torus, continuous rotational symmetry is absent and the periodized bubbles centered at the same site are not generally mutually orthogonal. If the torus geometry and magnetic boundary conditions preserve a discrete rotation about that site, bubbles with different eigenvalues under this rotation are orthogonal. Consider the triangular auxiliary lattice, $\omega=e^{i\pi/3}$, and denote by $C_3$ the rotation by $2\pi/3$. Its action on the primitive lattice vectors is
\begin{align}
    C_3\mathbf a_1
    &=
    \mathbf a_2-\mathbf a_1,
    \nonumber\\
    C_3\mathbf a_2
    &=
    -\mathbf a_1.
\end{align}
For a torus with periods $\mathbf{L}_i=N_i\mathbf{a}_i$, the rotation preserves the torus geometry only if it maps each period to an integer linear combination of the two unrotated periods. This requires $N_1=N_2$. The torus with $N_e=64$, with periods $\mathbf L_1=8(\mathbf a_1+\mathbf a_2)$ and $\mathbf L_2=8(2\mathbf a_2-\mathbf a_1)$, obeys the same relations, $C_3\mathbf L_1=\mathbf L_2-\mathbf L_1$ and $C_3\mathbf L_2=-\mathbf L_1$. The rotation must also preserve the magnetic boundary conditions. In both cases, the magnetic translation algebra in Eq.~\eqref{eq:app-ll-magnetic-algebra} gives
\begin{align}
    t(C_3\mathbf L_1)
    &=
    (-1)^{N_\phi}
    t(\mathbf L_2)t(\mathbf L_1)^{-1},
    \nonumber\\
    t(C_3\mathbf L_2)
    &=
    t(\mathbf L_1)^{-1}.
\end{align}
The magnetic boundary conditions are therefore preserved when
\begin{align}
    e^{i\varphi_1}
    &=
    (-1)^{N_\phi}e^{i(\varphi_2-\varphi_1)},
    \nonumber\\
    e^{i\varphi_2}
    &=
    e^{-i\varphi_1}.
\end{align}
In particular, for vanishing boundary twists, threefold rotational symmetry requires even $N_\phi$, as for the $6\times 6$ and $N_e=64$ torus of the main text. Since $T_{\mathbf{R}}$ preserves the magnetic boundary conditions, the same criterion applies to rotations about any site of the auxiliary lattice.

Suppose that the torus geometry and magnetic boundary conditions preserve threefold rotational symmetry about $\mathbf R$. Let $\hat R$ denote the corresponding unitary magnetic rotation acting on orbitals about this fixed center. The planar angular-momentum orbitals transform under this rotation with eigenvalues $e^{-2\pi im/3}$, up to a common phase. Since the rotation preserves the magnetic boundary conditions, it commutes with the periodization procedure. Consequently, the periodized bubbles retain the rotational eigenvalues of the planar angular-momentum orbitals,
\begin{equation}
    \hat R\ket{\gamma_{\sitepos m}}
    =
    e^{i\chi_{\sitepos}}e^{-2\pi im/3}
    \ket{\gamma_{\sitepos m}},
\end{equation}
where $e^{i\chi_{\sitepos}}$ is a common phase independent of $m$.

For bubbles centered at $\mathbf R$, the unitarity of $\hat R$ gives
\begin{align}
    \braket{\gamma_{\sitepos m}|\gamma_{\sitepos m'}}
    &=
    \bra{\gamma_{\sitepos m}}
    \hat R^\dagger\hat R
    \ket{\gamma_{\sitepos m'}}
    \nonumber\\
    &=
    e^{2\pi i(m-m')/3}
    \braket{\gamma_{\sitepos m}|\gamma_{\sitepos m'}}.
\end{align}
The two bubbles have distinct rotational eigenvalues whenever $m-m'$ is not a multiple of three. In this case, the phase factor $e^{2\pi i(m-m')/3}$ differs from unity, forcing their overlap to vanish. Consequently,
\begin{equation}
    \braket{\gamma_{\sitepos m}|\gamma_{\sitepos m'}}
    =
    0,
    \qquad
    m\not\equiv m'\pmod{3}.
    \label{eq:app-bubble-orthogonality}
\end{equation}
In particular, the first three bubbles centered at the same site, corresponding to $m=0,1,2$, have distinct rotational eigenvalues and are therefore mutually orthogonal. Bubbles centered at different sites, on the other hand, generally overlap. For example, on the plane the squared overlap between two Gaussian bubbles is
\begin{equation}
    |\braket{\gamma_{\sitepos 0}|\gamma_{\sitepos'0}}|^2
    =
    e^{-|\mathbf R-\mathbf R'|^2/(2\ell_B^2)},
\end{equation}
which is nonzero at any finite separation.

In contrast to orthogonality, the correspondence of the bubbles with local Taylor coefficients, established in Appendix~\ref{app:periodized_bubbles}, does not require rotational symmetry.

\subsection{Independence and completeness of the local orbital basis}
\label{app:bubble_completeness}

The bubbles $m=0,1,2$ on $A$ are $N_\phi$ states of the $N_\phi$-dimensional LLL, so they form a basis unless they are linearly dependent. Since magnetic translations generate these bubbles from three orbitals, their overlap matrix is block diagonal in the momenta of the reduced Brillouin zone of $A$, and rank is lost when the three Bloch sums at an allowed momentum are linearly dependent. On the $6\times6$ torus at zero twists this happens at the folded momentum $\mathbf k_*$, where the $m=2$ sum vanishes (Sec.~\ref{sec:kappa_construction}). Here we show that at most one state is lost in this way, and determine for which centers and boundary twists it happens.

Consider $M$ distinct centers $\mathbf R_1,\ldots,\mathbf R_M$ on the torus (not necessarily on the auxiliary lattice). As established in Appendix~\ref{app:periodized_bubbles}, orthogonality to the first three bubbles centered at $\mathbf R_i$ is equivalent to imposing a zero of at least third order at $z_{\sitepos_i}$ [Eq.~\eqref{eq:app-torus-zeros-orbital-exclusion} with $q=3$]. We therefore establish the linear independence of these bubbles by counting the LLL wavefunctions with the prescribed zeros.

Using the magnetic boundary conditions in
Eq.~\eqref{eq:app-torus-boundary-conditions}, the
holomorphic factor of a single-particle LLL wavefunction
on the torus satisfies
\begin{align}
    f(z+L_1)&=e^{i\varphi_1}f(z),
    \nonumber\\
    f(z+L_2)&=e^{i\varphi_2}
    e^{-i\pi N_\phi(2z/L_1+\torustau)}f(z),
    \label{eq:app-holomorphic-boundary-conditions}
\end{align}
where $L_1>0$ and $L_2$ are the torus periods in complex notation, with the $x$ axis along $\mathbf{L}_1$ and $\torustau=L_2/L_1$.
The phase of $f$ therefore winds by $2\pi N_\phi$ around a period cell, so a nonzero LLL wavefunction has precisely $N_\phi$ zeros in it, counted with multiplicity~\cite{Greiter_2016}.

Requiring the wavefunction to vanish cubically at the
$M$ selected centers allows us to factor its holomorphic
part as
\begin{equation}
    f(z)=
    \prod_{i=1}^{M}
    \vartheta_1\left(
        \frac{z-z_{\sitepos_i}}{L_1}\middle|\torustau
    \right)^3
    \widetilde f(z),
    \label{eq:app-factorization-prescribed-zeros}
\end{equation}
where $\widetilde f(z)$ is holomorphic.
Using the quasi-periodicity of the odd theta function, $\vartheta_1(u+1|\torustau)=-\vartheta_1(u|\torustau)$ and $\vartheta_1(u+\torustau|\torustau)=-e^{-i\pi(2u+\torustau)}\vartheta_1(u|\torustau)$,
we obtain
\begin{align}
    \widetilde f(z+L_1)
    &=C_1\widetilde f(z),
    \nonumber\\
    \widetilde f(z+L_2)
    &=C_2 e^{-i\pi d(2z/L_1+\torustau)}
    \widetilde f(z),
    \label{eq:app-residual-boundary-conditions}
\end{align}
where $d=N_\phi-3M$ and
\begin{align}
    C_1&=(-1)^{3M}e^{i\varphi_1},
    \nonumber\\
    C_2&=(-1)^{3M}e^{i\varphi_2}
    \exp\left(-\frac{6\pi i}{L_1}
    \sum_{i=1}^{M}z_{\sitepos_i}\right).
\end{align}

For $d>0$, the boundary conditions in Eq.~\eqref{eq:app-residual-boundary-conditions} define a
$d$-dimensional space of holomorphic functions.
Indeed, writing $C_1=e^{2\pi i\alpha}$, the first
boundary condition allows the Fourier expansion
\begin{equation}
    \widetilde f(z)=
    \sum_{k\in\mathbb Z}
    c_k e^{2\pi i(k+\alpha)z/L_1}.
\end{equation}
The second boundary condition relates coefficients
whose indices differ by $d$,
\begin{equation}
    c_{k+d}
    =
    C_2^{-1}
    e^{i\pi\torustau[2(k+\alpha)+d]}c_k,
    \label{eq:app-fourier-recursion}
\end{equation}
leaving one independent coefficient for each residue
class modulo $d$.

For $3M<N_\phi$, the LLL subspace orthogonal to the first three bubbles at all $M$ centers therefore has dimension
\begin{equation}
d=N_\phi-3M,
\label{eq:app-remaining-single-particle-dimension}
\end{equation}
so the $3M$ bubbles are linearly independent despite their overlap.

We now consider the critical case $3M=N_\phi$,
corresponding to all the centers of sublattice $A$.
A state orthogonal to all the bubbles then corresponds to a nonzero $\widetilde f$ with $d=0$, for which Eq.~\eqref{eq:app-fourier-recursion} becomes $c_k=C_2^{-1}e^{2\pi i\torustau(k+\alpha)}c_k$. Since $\operatorname{Im}\torustau>0$, the prefactor equals one for at most one integer $k$. Hence $\widetilde f$ either vanishes or is a single harmonic, $\widetilde f(z)\propto e^{2\pi i(k+\alpha)z/L_1}$, which fixes $c=2\pi i(k+\alpha)/L_1$ in Eq.~\eqref{eq:theta_product_A}. Inserting $C_1$ and $C_2$, such a $k$ exists if and only if
\begin{equation}
    3\sum_{\mathbf R\in A}z_{\sitepos}
    \equiv
    \frac{N_\phi}{2}(L_1+L_2)
    +\frac{L_1\varphi_2-L_2\varphi_1}{2\pi}
    \pmod{\Lambda},
    \label{eq:app-bubble-zero-sum}
\end{equation}
where $\Lambda=\mathbb ZL_1+\mathbb ZL_2$. Since $L_1$ and $L_2$ are linearly independent over the reals, for fixed centers Eq.~\eqref{eq:app-bubble-zero-sum} holds for a unique pair of twists $(\varphi_1,\varphi_2)$ modulo $2\pi$. Since the twists shift the allowed momenta, the three Bloch sums are thus linearly dependent at a single momentum of the reduced Brillouin zone.

When the centers satisfy Eq.~\eqref{eq:app-bubble-zero-sum}, there is thus exactly one LLL state orthogonal to all the bubbles, the state $\ket{\kappa_A}$ of Eq.~\eqref{eq:missing_orbital},
and the overlap matrix has precisely one zero
eigenvalue. Its null vector gives the single linear relation among the bubbles. Otherwise, no such state exists and the bubbles are linearly
independent and span the LLL.

For the sublattice $A$, defined by
$n_1-n_2=0$ modulo three with periods $\mathbf{L}_i=N_i\mathbf{a}_i$ and $N_1$ and $N_2$ multiples of three, summing over the centers gives
\begin{equation}
    3\sum_{\mathbf R\in A}z_{\sitepos}
    =
    \frac{N_2(N_1-1)}{2}L_1
    +\frac{N_1(N_2-1)}{2}L_2.
\end{equation}
At vanishing boundary twists,
Eq.~\eqref{eq:app-bubble-zero-sum} is therefore satisfied
if and only if both $N_1$ and $N_2$ are even. Appendix~\ref{app:kappa_bloch_sum} extends this criterion to every torus whose periods are vectors of $A$. The linear relation is then the vanishing $m=2$ Bloch sum of Sec.~\ref{sec:kappa_construction},
\begin{equation}
    \sum_{\mathbf R\in A}(-1)^{n_1+n_2}\ket{\gamma_{\sitepos 2}}=0.
    \label{eq:app-bubble-linear-relation}
\end{equation}

Since the zeros of $\ket{\kappa_A}$ at the centers
are of exactly third order, its third Taylor
coefficient is nonzero at every center.
By the correspondence established in
Appendix~\ref{app:periodized_bubbles}, this implies
$\braket{\gamma_{\sitepos 3}|\kappa_A}\neq 0$, as used in
Sec.~\ref{sec:kappa_construction}. For a bubble centered at the origin, Eqs.~\eqref{eq:theta_product_A} and~\eqref{eq:third_bubble_projection} give \begin{equation*} \begin{aligned} C_\kappa^{(m)*}&=\frac{\sqrt{2\pi\ell_B^2}\,(\sqrt{2}\ell_B)^m}{s_{0m}\sqrt{m!}}\,h^{(m)}(0),\\ h(z)&=\mathcal N_\kappa e^{z^2/(4\ell_B^2)+cz}\prod_{\mathbf R\in A}\vartheta_1\!\left(\frac{z-z_{\mathbf R}}{L_1}\,\middle|\,\torustau\right)^3 . \end{aligned} \end{equation*} Here $\mathcal N_\kappa$ fixes the norm and phase of $\ket{\kappa_A}$ so that $\braket{\kappa_A|\kappa_A}=1$ and $C_\kappa^{(3)}>0$.

The linear relations
among the bubbles and their connection to the topology
of the LLL are analyzed in a separate work~\cite{Paiva_Queiroz_crystalline}.

\subsection{Magnetic Bloch construction of the missing delocalized state}
\label{app:kappa_bloch_sum}

We consider any torus whose periods are vectors of $A$ and whose allowed momenta include $\mathbf k_*$, such as the $6\times6$ torus at zero boundary twists. The $N_\phi$ magnetic-Bloch states at the allowed momenta form a basis of the LLL. From the magnetic translations conventions of Appendix~\ref{app:ll-gauge}, we have
\begin{equation}
    T_{\mathbf R}\ket{\psi_{\mathbf k}}
    =
    e^{-2\pi i(k_1n_1+k_2n_2)}
    \ket{\psi_{\mathbf k}},
\end{equation}
where $\mathbf R=n_1\mathbf a_1+n_2\mathbf a_2$.
Since $\ket{\gamma_{\mathbf Rm}} =T_{\mathbf R}\ket{\gamma_{\mathbf 0m}}$, the Bloch sum over the full auxiliary lattice is
\begin{align}
    \sum_{\mathbf R}
    e^{i\mathbf k\cdot\mathbf R}
    \ket{\gamma_{\mathbf Rm}}
    =
    N_{\phi}\ket{\psi_{\mathbf k}}
    \braket{\psi_{\mathbf k}|\gamma_{\mathbf 0m}}.
\end{align}
For $(k_1,k_2)=(1/2,1/2)$, the holomorphic factor $f_{\mathbf k}$ in Eq.~\eqref{eq:app-ll-magnetic-bloch} has a simple zero at the origin. This is the only momentum for which $f_{\mathbf k}(0)=0$. It is the edge midpoint $\mathrm M$, a full-zone representative of the reduced momentum $\mathbf k_*$ of Sec.~\ref{sec:kappa_construction}. The correspondence established in Appendix~\ref{app:periodized_bubbles} gives
\begin{equation}
    \braket{\gamma_{\mathbf 0 0}|\psi_{\mathbf k_*}}=0,
    \qquad
    \braket{\gamma_{\mathbf 0 1}|\psi_{\mathbf k_*}}\neq0.
\end{equation}
The signed sum of the $m=0$ bubbles consequently vanishes,
\begin{equation}
    \sum_{\mathbf R}
    (-1)^{n_1+n_2}\ket{\gamma_{\mathbf R0}}=0,
\end{equation}
and $\ket{\psi_{\mathbf k_*}}$ is the single delocalized state missing from the one-flux construction.

Since $n_1-n_2=0$ modulo three on sublattice $A$, the momenta $(k_1,k_2)$ and $(k_1\pm1/3,k_2\mp1/3)$ have identical eigenvalues under translations $T_{\mathbf R}$ with $\mathbf R\in A$. Since the periods are vectors of $A$, these three momenta are allowed together. The $N_\phi$ allowed momenta therefore separate into $N_e=N_\phi/3$ groups of three. The group containing $\mathrm M$ is
\begin{equation}
    \mathcal K_*=
    \left\{
    \left(\frac12,\frac12\right),
    \left(\frac56,\frac16\right),
    \left(\frac16,\frac56\right)
    \right\}.
\end{equation}
For every $\mathbf k\in\mathcal K_*$ and $\mathbf R\in A$, we have
\begin{equation}
    e^{-i\mathbf k\cdot\mathbf R}
    =(-1)^{n_1+n_2}.
\end{equation}
For each angular momentum $m$, we define the unnormalized Bloch sum of the $N_e$ bubbles on $A$ in this momentum sector,
\begin{equation}
    \ket{B_m}
    =
    \sum_{\mathbf R\in A}
    (-1)^{n_1+n_2}
    T_{\mathbf R}\ket{\gamma_{\mathbf 0m}}
    =
    N_e\sum_{\mathbf k\in\mathcal K_*}
    \ket{\psi_{\mathbf k}}
    \braket{\psi_{\mathbf k}|\gamma_{\mathbf 0m}}.
    \label{eq:app_folded_bloch_sums}
\end{equation}
In the second equality, we expand $\ket{\gamma_{\mathbf 0m}}$ in the magnetic-Bloch basis and use the orthogonality of the translation phases on $A$.

The sums $\ket{B_m}$ do not depend on the periods, up to normalization. Since $\mathbf k_*$ is allowed, translating by a period multiplies the terms of $\ket{B_m}$ by the same phases as in the periodization of Eq.~\eqref{eq:app-periodized-bubbles}, and the norms $s_{\mathbf R m}=s_{\mathbf 0m}$ are the same at all sites of $A$. The sum over the $N_e$ sites and the sum over the periods therefore combine into a single sum of the planar orbitals $\ket{\phi_m}$ over the infinite sublattice $A$,
\begin{equation}
    \ket{B_m}
    =
    \frac{1}{s_{\mathbf 0m}}
    \sum_{\mathbf R\in A\subset\mathbb R^2}
    (-1)^{n_1+n_2}
    T_{\mathbf R}\ket{\phi_m}.
    \label{eq:app_planar_bloch_sums}
\end{equation}

To distinguish the $m=0$ and $m=3$ Bloch sums, which have the same eigenvalue under a threefold rotation, we consider the magnetic rotation $\hat{\mathcal R}_6$ by $\pi/3$ about the origin. This rotation need not preserve the periods of the torus, so we apply it to wavefunctions on the whole plane. Its action on the primitive vectors is
\begin{equation}
    \mathbf a_1\mapsto\mathbf a_2,
    \qquad
    \mathbf a_2\mapsto\mathbf a_2-\mathbf a_1.
\end{equation}
Consequently, a lattice vector $\mathbf R$ is mapped to $\mathbf R'$ with coordinates
\begin{equation}
    n'_1=-n_2,\qquad n'_2=n_1+n_2.
\end{equation}
The magnetic translation algebra gives $T_{\mathbf R}=(-1)^{n_1n_2}t(-\mathbf R)$ and hence
\begin{equation}
    \hat{\mathcal R}_6 T_{\mathbf R}
    \hat{\mathcal R}_6^{-1}
    =
    (-1)^{n_2}T_{\mathbf R'}.
    \label{eq:app_rotation_translation}
\end{equation}
The planar orbitals at the origin transform as
\begin{equation}
    \hat{\mathcal R}_6\ket{\phi_m}
    =
    e^{-im\pi/3}\ket{\phi_m},
\end{equation}
where we have fixed the common rotation phase, as in Appendix~\ref{app:bubble_orthogonality}. Applying the rotation to Eq.~\eqref{eq:app_folded_bloch_sums} gives
\begin{equation}
    \hat{\mathcal R}_6\ket{B_m}
    =
    \frac{e^{-im\pi/3}}{s_{\mathbf 0m}}
    \sum_{\mathbf R\in A\subset\mathbb R^2}
    (-1)^{n_1}T_{\mathbf R'}
    \ket{\phi_m}
    =
    e^{-im\pi/3}\ket{B_m},
    \label{eq:app_bloch_rotation}
\end{equation}
where we used $n'_1+n'_2=n_1$ and the invariance of sublattice $A$ under the rotation. The product of two wavefunctions in this momentum sector, one of them complex conjugated, is periodic on $A$. Their overlap on the torus is thus $N_e$ times its integral over one unit cell of $A$, which the rotation preserves. The nonvanishing Bloch sums with distinct values of $m$ modulo six are therefore mutually orthogonal.

Under $\hat{\mathcal R}_6$, the magnetic-Bloch momenta transform as
\begin{equation}
    (k_1,k_2)
    \mapsto
    (k_1-k_2+1/2,k_1)
    \pmod{1}.
\end{equation}
The rotation fixes $\mathrm M$ and exchanges the other two momenta in $\mathcal K_*$. All three momenta are therefore invariant under the threefold rotation $\hat{\mathcal R}_3=\hat{\mathcal R}_6^2$. Since $\ket{\psi_{\mathrm M}}$ has nonzero overlap with the $m=1$ bubble, and hence with $\ket{\phi_1}$ on the plane [Eq.~\eqref{eq:app-bubble-unfolding}], its eigenvalue under $\hat{\mathcal R}_3$ is $e^{-2\pi i/3}$. The other two magnetic-Bloch orbitals have nonzero overlap with the central bubble and therefore have eigenvalue one. It follows that $\ket{B_1}$ is proportional to $\ket{\psi_{\mathrm M}}$, whereas $\ket{B_0}$ is a nonzero combination of the other two orbitals. No state in this momentum sector has the threefold rotation eigenvalue $e^{-4\pi i/3}$ of $\ket{B_2}$, so
\begin{equation}
    \ket{B_2}=0.
\end{equation}
This establishes the linear relation
\begin{equation}
    \sum_{\mathbf R\in A}
    (-1)^{n_1+n_2}\ket{\gamma_{\mathbf R2}}=0.
    \label{eq:app_bubble_linear_relation}
\end{equation}
Since the rank deficiency is at most one (Appendix~\ref{app:bubble_completeness}), the overlap matrix has rank $N_{\phi}-1$, and the three Bloch sums at every other reduced momentum are linearly independent.

The missing delocalized state $\ket{\kappa_A}$ thus belongs to the momentum sector $\mathcal K_*$. As established in Appendix~\ref{app:bubble_completeness}, its overlap with the $m=3$ bubble at the origin is nonzero. Using Eq.~\eqref{eq:app_folded_bloch_sums}, we have
\begin{equation}
    \braket{\kappa_A|B_3}
    =
    N_e\braket{\kappa_A|\gamma_{\mathbf 0 3}}
    \neq0.
\end{equation}
Furthermore, Eq.~\eqref{eq:app_bloch_rotation} implies that $\ket{B_3}$ is orthogonal to both $\ket{B_0}$ and $\ket{B_1}$. It therefore spans the missing direction in this momentum sector,
\begin{equation}
    \ket{\kappa_A}=\mathcal N_A\ket{B_3},
    \qquad
    \mathcal N_A=\frac{1}{\sqrt{\braket{B_3|B_3}}},
\end{equation}
which establishes Eq.~\eqref{eq:kappa_bloch_sum}. The state $\ket{\kappa_A}$ has no weight at $\mathrm M$, since $\ket{B_1}$ is proportional to $\ket{\psi_{\mathrm M}}$. The rotation $\hat{\mathcal R}_6$ exchanges the other two momenta in $\mathcal K_*$ and multiplies $\ket{\kappa_A}$ by a phase, so the weight is $1/2$ at each of them [Fig.~\ref{fig:kappa_bloch_sum}(b)]. Since $\ket{\kappa_A}$ belongs to the momentum sector $\mathcal K_*$, its magnetic translation eigenvalues on sublattice $A$ satisfy
\begin{equation}
    T_{\mathbf R}\ket{\kappa_A}
    =(-1)^{n_1+n_2}\ket{\kappa_A}.
\end{equation}
Consequently,
\begin{equation}
    \braket{\kappa_A|\gamma_{\mathbf R3}}
    =
    (-1)^{n_1+n_2}
    \braket{\kappa_A|\gamma_{\mathbf 0 3}}.
\end{equation}
Taking the overlap of Eq.~\eqref{eq:kappa_bloch_sum} with $\bra{\kappa_A}$ gives
\begin{equation}
    1=N_e\mathcal N_A
    \braket{\kappa_A|\gamma_{\mathbf 0 3}},
\end{equation}
so that
\begin{equation}
    \braket{\kappa_A|\gamma_{\mathbf R3}}
    =
    \frac{(-1)^{n_1+n_2}}{N_e\mathcal N_A}.
    \label{eq:app_kappa_bubble_overlap}
\end{equation}
Using Eq.~\eqref{eq:app_folded_bloch_sums}, the corresponding weight can be evaluated directly in the magnetic-Bloch basis,
\begin{equation}
    \left|\braket{\kappa_A|\gamma_{\mathbf R3}}\right|^2
    =
    \sum_{\mathbf k\in\mathcal K_*}
    \left|
    \braket{\psi_{\mathbf k}|\gamma_{\mathbf 0 3}}
    \right|^2,
\end{equation}
where the overlaps are obtained from the local Taylor coefficients of the magnetic-Bloch wavefunctions as in Appendix~\ref{app:periodized_bubbles}. On the $6\times6$ torus at zero twists, this weight is approximately $0.232605$.

At zero twists, $T_{\mathbf R}=(-1)^{n_1n_2}t(-\mathbf R)$ shows that $\mathbf k_*$ is allowed if and only if $(-1)^{n_1n_2}=(-1)^{n_1+n_2}$ for both periods, that is, if the coordinates $n_1$ and $n_2$ of each period are even. This includes the $6\times6$ torus and the torus with $N_e=64$, whose periods are eight times the primitive vectors of $A$. On any torus whose periods are vectors of $A$, $\mathbf k_*$ is allowed at a single pair of twists, which is the pair selected by Eq.~\eqref{eq:app-bubble-zero-sum}. At all other twists the bubbles are independent.

\section{Pair constraints and local occupations}
\label{app:local_correlations}

In this appendix, we derive the Wronskian representation of the first Haldane pseudopotential, the resulting pair constraints on the plane and on the torus, the local occupation probabilities, and their relation to the pair distribution function at short distances.

\subsection{Wronskian representation of the first
Haldane pseudopotential}
\label{app:wronskian}

Consider an antisymmetric two-electron wavefunction
in the LLL,
\begin{equation}
    \Psi(z_1,z_2)
    =
    e^{-\frac{y_1^2+y_2^2}{2\ell_B^2}}
    F(z_1,z_2),
\end{equation}
where $F(z_1,z_2)$ is holomorphic. In terms of the midpoint $z=(z_1+z_2)/2$ and the separation $\delta z=z_1-z_2$ of the pair, antisymmetry leaves only odd powers of $\delta z$,
\begin{equation}
    F\left(
    z+\frac{\delta z}{2},
    z-\frac{\delta z}{2}
    \right)
    =
    \delta z\,\mathcal W[F](z)
    +\mathcal O((\delta z)^3).
    \label{eq:app-relative-expansion}
\end{equation}
The coefficient of the linear term defines the holomorphic Wronskian map
\begin{equation}
    \mathcal W[F](z)
    =
    \left.
    \partial_{\delta z}
    F\left(
    z+\frac{\delta z}{2},
    z-\frac{\delta z}{2}
    \right)
    \right|_{\delta z=0}
    =
    \left.
    \frac{1}{2}(\partial_{z_1}-\partial_{z_2})
    F(z_1,z_2)
    \right|_{z_1=z_2=z}.
    \label{eq:app-wronskian-map}
\end{equation}
For an antisymmetrized product of two single-particle orbitals, $\mathcal W[F](z)$ is proportional to the Wronskian of their holomorphic factors, which gives the map its name.

On the plane, $\Psi$ decomposes into relative
angular-momentum sectors with orthonormal relative orbitals $\phi^{\mathrm{rel}}_{m}$,
\begin{equation}
    \Psi(z,\delta z)
    =
    \sum_{m=1,3,\ldots}
    \chi_m(z)\phi_m^{\mathrm{rel}}(\delta z).
\end{equation}
Since $\phi_m^{\mathrm{rel}}$ vanishes as
$(\delta z)^m$ at coincidence,
only the $m=1$ sector contributes to the linear term
in Eq.~\eqref{eq:app-relative-expansion}.
The relative magnetic length is $\sqrt{2}\ell_B$, so $\phi_1^{\mathrm{rel}}(\delta z) =(\delta z)/(4\sqrt{\pi}\ell_B^2) +\mathcal O(|\delta z|^3)$. Comparing the linear terms gives
\begin{equation}
    \chi_1(z)
    =
    4\sqrt{\pi}\ell_B^2
    e^{-\frac{(\operatorname{Im}z)^2}{\ell_B^2}}
    \mathcal W[F](z).
\end{equation}
The expectation value of $V_1$ is therefore
\begin{align}
    \bra{\Psi}V_1\ket{\Psi}
    &=
    v_1\int_{\mathbb R^2}d^2z\,|\chi_1(z)|^2
    \nonumber\\
    &=
    16\pi v_1\ell_B^4
    \int_{\mathbb R^2}d^2z\,
    e^{-\frac{2(\operatorname{Im}z)^2}{\ell_B^2}}
    |\mathcal W[F](z)|^2.
    \label{eq:app-V1-wronskian-form}
\end{align}
Since this holds for every $\Psi$, the interaction factorizes,
\begin{equation}
    V_1=W^\dagger W,
    \qquad
    (W\Psi)(z)
    =
    4\sqrt{\pi v_1}\ell_B^2
    e^{-\frac{(\operatorname{Im}z)^2}{\ell_B^2}}
    \mathcal W[F](z).
    \label{eq:app-V1-factorization}
\end{equation}

On the torus, relative angular momentum is no longer
a good quantum number, and $V_1$ is defined as the LLL projection
of a periodized contact interaction
\cite{Haldane_Rezayi_1985,Trugman_1985,Thomale_2015},
\begin{equation}
    V_1
    =
    4\pi v_1\ell_B^2 \hat P^{(2)}
    \left[
    \delta_{\mathbb T^2}^{(2)}(\delta\mathbf r)
    +
    \ell_B^2\nabla_{\delta\mathbf r}^2
    \delta_{\mathbb T^2}^{(2)}(\delta\mathbf r)
    \right]
    \hat P^{(2)},
    \label{eq:app-V1-torus}
\end{equation}
where $\hat P^{(2)}=\hat P\otimes \hat P$,
$\delta\mathbf r=\mathbf r_1-\mathbf r_2$,
and $\delta_{\mathbb T^2}^{(2)}$ is the periodic
delta function. The normalization gives the interaction on the plane  the eigenvalue $v_1$ in the relative-momentum-one channel. The delta-function term does not contribute for antisymmetric wavefunctions. Integrating the other term by parts gives
\begin{equation}
    \bra{\Psi}V_1\ket{\Psi}
    =
    4\pi v_1\ell_B^4
    \int_{\mathbb T^2}d^2z\,
    \left.
    \nabla_{\delta\mathbf r}^2
    |\Psi(z,\delta z)|^2
    \right|_{\delta z=0}.
\end{equation}
By Eq.~\eqref{eq:app-relative-expansion}, the leading term of $|\Psi(z,\delta z)|^2$ near coincidence is $e^{-\frac{2(\operatorname{Im}z)^2}{\ell_B^2}} |\delta z|^2 |\mathcal W[F](z)|^2 +\mathcal O(|\delta z|^4)$. Since $\nabla_{\delta\mathbf r}^2
|\delta z|^2=4$, we recover Eq.~\eqref{eq:app-V1-wronskian-form}, with the integral over $z$ now taken over $\mathbb{T}^2$. The factorization in Eq.~\eqref{eq:app-V1-factorization} therefore also holds on the torus.

For $N_e$ electrons,
\begin{equation}
    V_1=\sum_{i<j}W_{ij}^\dagger W_{ij},
\end{equation}
where $W_{ij}$ acts on the coordinates of electrons
$i$ and $j$. Every term is nonnegative, so a many-body wavefunction has zero interaction energy if and only if its Wronskian vanishes for every pair of electrons and every midpoint $z$, independently of the positions of the remaining electrons.

To obtain the second-quantized representation, we note that the action of two electronic annihilation fields on an $N_e$-electron wavefunction carries a factor $\sqrt{N_e(N_e-1)}$, whereas the interaction sums over $N_e(N_e-1)/2$ unordered pairs. Restoring the common Gaussian, gauge phase, and normalization factors of $\Gamma(z)$ multiplies $\mathcal W^\dagger(z)\mathcal W(z)$ by $e^{-|z-z_{\mathbf R}|^2/\ell_B^2}/(2\pi\ell_B^2)^2$. Derivatives of these common factors do not contribute at coincidence since $\Gamma(z)^2=0$. Consequently, Eq.~\eqref{eq:app-V1-wronskian-form} gives
\begin{equation}
    V_1
    =
    \frac{16\pi v_1\ell_B^4}{2(2\pi\ell_B^2)^2}
    \int d^2z\,
    e^{-|z-z_{\mathbf R}|^2/\ell_B^2}
    \mathcal W^\dagger(z)\mathcal W(z)
    =
    \frac{2v_1}{\pi}
    \int d^2z\,
    e^{-|z-z_{\mathbf R}|^2/\ell_B^2}
    \mathcal W^\dagger(z)\mathcal W(z).
\end{equation}
This gives Eq.~\eqref{eq:V1_wronskian} of the main text. On the torus, the integral is taken over its fundamental cell, with $\Gamma(z)$ given by Eq.~\eqref{eq:app-local-field-torus}.

\subsection{Local pair constraints}
\label{app:local_pair_constraints}

We now express the vanishing of the Wronskian in terms of the local bubbles on the torus. In Eq.~\eqref{eq:app-periodized-bubbles}, the sum of magnetically translated orbitals is $s_{\mathbf R m}\ket{\gamma_{\mathbf R m}}$. By the correspondence between periodized bubbles and local Taylor coefficients given in Appendix~\ref{app:periodized_bubbles}, the same factor multiplies $\gamma_{\mathbf{R}m}$ in the local field of Eq.~\eqref{eq:local_field}
\begin{equation}
    \Gamma(z)
    =
    \sum_{m=0}^{\infty}
    \frac{s_{\sitepos m}}{\sqrt{m!}}
    \left(\frac{z-z_{\sitepos}}{\sqrt{2}\ell_B}\right)^m
    \gamma_{\sitepos m},
    \label{eq:app-local-field-torus}
\end{equation}
where the common Gaussian and normalization factors have been suppressed, and $s_{\sitepos m}=1$ on the plane.

The local field in Eq.~\eqref{eq:app-local-field-torus} gives the Wronskian annihilation operator
\begin{align}
    \mathcal W(z)
    &=
    \left.
    \partial_{\delta z}
    \left[
    \Gamma\left(z+\frac{\delta z}{2}\right)
    \Gamma\left(z-\frac{\delta z}{2}\right)
    \right]
    \right|_{\delta z=0}
    \nonumber\\
    &=
    \Gamma'(z)\Gamma(z).
\end{align}
The second equality and the derivatives $\mathcal W'=\Gamma''\Gamma$ and $\mathcal W''=\Gamma'''\Gamma+\Gamma''\Gamma'$ follow from anticommutation. At $z=z_{\sitepos}$, the Taylor expansion of the field gives $\Gamma^{(m)}(z_{\sitepos})=\sqrt{m!}\,s_{\sitepos m}\gamma_{\sitepos m}/(\sqrt{2}\ell_B)^m$. Substituting these derivatives into the Wronskian gives
\begin{align}
    \sqrt{2}\ell_B\,\mathcal W(z_{\sitepos})
    &=
    s_{\sitepos 1}s_{\sitepos 0}\gamma_{\sitepos 1}\gamma_{\sitepos 0},
    \nonumber\\
    \sqrt{2}\ell_B^2\,\mathcal W'(z_{\sitepos})
    &=
    s_{\sitepos 2}s_{\sitepos 0}\gamma_{\sitepos 2}\gamma_{\sitepos 0},
    \nonumber\\
    2\ell_B^3\,\mathcal W''(z_{\sitepos})
    &=
    \sqrt{3}s_{\sitepos 3}s_{\sitepos 0}\gamma_{\sitepos 3}\gamma_{\sitepos 0}+
    s_{\sitepos 2}s_{\sitepos 1}\gamma_{\sitepos 2}\gamma_{\sitepos 1}.
    \label{eq:app-local-wronskian-derivatives}
\end{align}

Since $\mathcal W(z)$ and its derivatives annihilate every zero mode of $V_1$, the first two equations give the local rules of Eq.~\eqref{eq:local_exclusion}, which hold exactly on the torus.  The third equation gives the pair cancellation behind global rule $1$,
\begin{equation}
    \left(\gamma_{\sitepos 2}\gamma_{\sitepos 1}
+\sqrt{3}\frac{s_{\sitepos 3}s_{\sitepos 0}}{s_{\sitepos 2}s_{\sitepos 1}}
\gamma_{\sitepos 3}\gamma_{\sitepos 0}\right)\ket{\Psi}=0.
    \label{eq:app-torus-pair-cancellation}
\end{equation}
Periodization thus multiplies the relative coefficient of the two pair amplitudes by $s=s_{\sitepos 3}s_{\sitepos 0}/(s_{\sitepos 2}s_{\sitepos 1})$. The planar expression in Eq.~\eqref{eq:pair_cancellation} is recovered in the thermodynamic limit, where $s_{\sitepos m}\to 1$ for fixed $m$.

The next three derivatives, $\mathcal W^{(3)}=\Gamma^{(4)}\Gamma+2\Gamma^{(3)}\Gamma'$, $\mathcal W^{(4)}=\Gamma^{(5)}\Gamma+3\Gamma^{(4)}\Gamma'+2\Gamma^{(3)}\Gamma''$ and $\mathcal W^{(5)}=\Gamma^{(6)}\Gamma+4\Gamma^{(5)}\Gamma'+5\Gamma^{(4)}\Gamma''$, give in the same way, suppressing the site index,
\begin{align}
    \tfrac{2}{\sqrt6}\,\ell_B^4\,\mathcal W^{(3)}(z_{\sitepos})
    &=s_4s_0\,\gamma_4\gamma_0+s_3s_1\,\gamma_3\gamma_1,
    \nonumber\\
    \tfrac{4}{\sqrt6}\,\ell_B^5\,\mathcal W^{(4)}(z_{\sitepos})
    &=\sqrt{10}\,s_5s_0\,\gamma_5\gamma_0+3\sqrt2\,s_4s_1\,\gamma_4\gamma_1+2s_3s_2\,\gamma_3\gamma_2,
    \nonumber\\
    2\ell_B^6\,\mathcal W^{(5)}(z_{\sitepos})
    &=3\sqrt5\,s_6s_0\,\gamma_6\gamma_0+2\sqrt{30}\,s_5s_1\,\gamma_5\gamma_1+5\sqrt3\,s_4s_2\,\gamma_4\gamma_2.
    \label{eq:app-higher-wronskian-derivatives}
\end{align}
Setting them to zero on $\ket{\Psi}$ gives global rules 2, 3 and 4 on the torus. Expanding the higher bubbles in the first two using Eq.~\eqref{eq:third_bubble_projection} gives Eq.~\eqref{eq:higher_global_rules}. The last follows from Eq.~\eqref{eq:global_rule_any_order} with $j=4$ and the torus normalization factors.

For global rule $j$, the two Taylor orders in Eq.~\eqref{eq:app-local-field-torus} satisfy $m+n=j+2$. Differentiating the first factor in $\Gamma'\Gamma$ gives $m$ in one removal order and $n$ in the other. Anticommutation gives the difference $m-n$ in Eq.~\eqref{eq:global_rule_any_order}. At a sixfold-symmetric center the projection of $\ket{\gamma_{\mathbf Rm}}$ onto $\ket{\kappa_A}$ vanishes unless $m\equiv3\pmod{6}$, because $\ket{\kappa_A}$ has the same rotation eigenvalue as the $m=3$ bubble (Appendix~\ref{app:kappa_bloch_sum}).

The last line of Eq.~\eqref{eq:pinned_global_rules} combines two terms of global rule 3 and requires one coefficient of the $m=4$ bubble at the origin in Eq.~\eqref{eq:third_bubble_projection}. Let $x=z/(\sqrt2\ell_B)$, let $\wp$ be the Weierstrass function of the torus in these units, and let $f$ and $f_\kappa$ be the holomorphic parts of an arbitrary LLL orbital and of $\ket{\kappa_A}$. The ratio $f/f_\kappa$ is doubly periodic with at most triple poles at the sites of $A$, so the residues of $(f/f_\kappa)\wp(x)$ sum to zero. By the sixfold symmetry about each site, the local expansion of $\ket{\kappa_A}$ contains only the orders $3,9,\ldots$, and $\wp(x)=x^{-2}+\mathcal O(x^4)$. The residue at the origin is therefore proportional to the $m=4$ amplitude of $f$, while the $m=2$ amplitude at $\mathbf R\neq\mathbf 0$ enters the residue there multiplied by $\wp(x_{\mathbf R})$. The orbital with holomorphic part $f_\kappa(x)\wp(x-x_{\mathbf R})$ overlaps with a single retained bubble, $m=1$ at $\mathbf R$, and its $m=3$ amplitude at the origin is proportional to the same $\wp(x_{\mathbf R})$. Comparing the two gives
\begin{equation}
    C^{(4)}_{\mathbf R2}
    =-\sqrt2\,\frac{s_3s_2}{s_4s_1}\,C_{\mathbf R1},
    \qquad \mathbf R\neq\mathbf 0,
    \label{eq:app-fourth-bubble-coefficient}
\end{equation}
with $s_m=s_{\mathbf 0m}$. Since $\sum_{\mathbf R\neq\mathbf 0}\wp(x_{\mathbf R})=0$ by rotation, these coefficients satisfy the condition imposed below Eq.~\eqref{eq:third_bubble_projection}.

For the pinned state in Eq.~\eqref{eq:pinned_global_rules}, terms with $\gamma_4\gamma_0$ or $\gamma_5\gamma_0$ vanish because $\gamma_0$ leaves $\ket{\kappa_A}$. Let $\xi$ and $\xi'$ be the coordinates of the two electrons measured from the origin and from $\mathbf R'$. The center-of-mass factor has a triple zero when one electron is at each of these sites, so the wavefunction starts as $(\xi+\xi')^3$. The amplitudes with $m=1$ at one site and $m=2$ at the other are therefore equal, those with a smaller sum of the two labels vanish, and the amplitude with $m=2$ at both sites vanishes by inversion. This leaves the single bubble at $\mathbf R'$ in the last two lines of Eq.~\eqref{eq:pinned_global_rules}. In the third global rule the $\gamma_{\mathbf R'2}$ term in $\gamma_4$ contributes $-3 C_{\mathbf R'1}^*$ after division by the prefactor of $\gamma_3\gamma_2$ [Eq.~\eqref{eq:app-fourth-bubble-coefficient}]. The $\gamma_3$ term contributes $+C_{\mathbf R'1}^*$ to the equal amplitude with the labels $1$ and $2$ exchanged, giving the factor $-2$ in the last line.

\subsection{Local occupation probabilities}
\label{app:occupation_probabilities}

On the torus, we consider the equal mixture of the three orthonormal Laughlin ground states,
\begin{equation}
    \rho_{\mathrm{GS}}
    =\frac{1}{3}\sum_{a=0}^2
    \ket{\Psi_a}\bra{\Psi_a}.
\end{equation}
Since the interaction commutes with the many-particle magnetic translations in Eq.~\eqref{eq:many_body_magnetic_translations}, these operators leave $\rho_{\mathrm{GS}}$ invariant. Its one-particle density matrix $\rho_1$, with $\operatorname{Tr}\rho_1=N_e$, therefore commutes with the single-particle magnetic translations compatible with the torus boundary conditions. In particular, the translations $t_i=t(\mathbf L_i/N_\phi)$ preserve these conditions and obey $t_1t_2=e^{2\pi i/N_\phi}t_2t_1$, with the orientation of the periods as in Appendix~\ref{app:ll-gauge}. They act irreducibly in the $N_\phi$-dimensional LLL: successive applications of $t_2$ to an eigenstate of $t_1$ generate $N_\phi$ distinct eigenvalues. Schur's lemma therefore implies that $\rho_1$ is proportional to the identity within the LLL. Using $\operatorname{Tr}\hat P=N_\phi$, we obtain
\begin{equation}
    \rho_1=\frac{N_e}{N_\phi}\hat P=\nu \hat P.
    \label{eq:app-single-particle-density-matrix}
\end{equation}
Every normalized LLL orbital therefore has mean occupation $\nu$. In particular,
\begin{equation}
    \langle n_{\sitepos m}\rangle
    =\bra{\gamma_{\sitepos m}}\rho_1\ket{\gamma_{\sitepos m}}
    =\nu.
    \label{eq:app-average-orbital-occupation}
\end{equation}
At a site where the first three bubbles are mutually orthogonal, their occupation number operators commute, and the probability of an occupation configuration $b$ is
\begin{equation}
    P(b)=\left\langle
    \prod_{m\in b}n_m
    \prod_{m\notin b}(1-n_m)
    \right\rangle,
    \label{eq:app-configuration-probability}
\end{equation}
where the products are restricted to $m=0,1,2$, and the site index is suppressed. The local rules leave five configurations in Eq.~\eqref{eq:allowed_configurations}. Eq.~\eqref{eq:app-average-orbital-occupation} then gives
\begin{align}
    P(0)&=\nu,\nonumber\\
    P(1)+P(12)&=\nu,\nonumber\\
    P(2)+P(12)&=\nu.
\end{align}
With $p=P(12)=\langle n_1n_2\rangle$ and the five probabilities adding up to one, we obtain Eq.~\eqref{eq:local_occupation_probabilities}. Since the $m=1$ and $m=2$ bubbles at the chosen site are orthogonal, the doublon probability is the squared norm of the pair removal state $\gamma_{\sitepos 2}\gamma_{\sitepos 1}\ket{\Psi_a}$, averaged over the groundstates.

We now derive Eq.~\eqref{eq:doublon_conditional_density} at the origin of any torus on which $\mathbf{k}_*$ is allowed and the first three bubbles at a site are mutually orthogonal, such as the $6\times6$ torus at zero boundary twists. We suppress the site index. After removing an electron through the central bubble, the normalized density operator of the remaining electrons is $\rho_{\mathrm{GS}}^{(0)} = \gamma_0\rho_{\mathrm{GS}}\gamma_0^\dagger/\langle n_0\rangle$ and $\rho^{(0)}_{ab}$ in Sec.~\ref{sec:local_occupation_probabilities} is its one-particle density matrix. Taking the squared norm of the pair cancellation in Eq.~\eqref{eq:app-torus-pair-cancellation} gives
\begin{equation}
    p
    =
    3s^2\langle\gamma_0^\dagger
    \gamma_3^\dagger\gamma_3\gamma_0\rangle
    =
    3s^2\langle n_0\rangle
    \operatorname{Tr}\left(
    \rho_{\mathrm{GS}}^{(0)}
    \gamma_3^\dagger\gamma_3\right).
\end{equation}
At $\nu=1/3$, the factor $3\langle n_0\rangle$ equals unity. Substituting $\gamma_3=C_\kappa^{{(3)}}\gamma_\kappa+
\sum_\alpha C_\alpha^{{(3)}*}\gamma_\alpha$ from Eq.~\eqref{eq:third_bubble_projection} gives Eq.~\eqref{eq:doublon_conditional_density}. Separating the contribution of $\ket{\kappa_A}$, that of the retained bubbles and their interference, we obtain the three contributions quoted in Sec.~\ref{sec:local_occupation_probabilities}, divided by $s^2$,
\begin{equation}
    p/s^2={}{(}C_\kappa^{{(3)}}{ )}^2\rho^{(0)}_{\kappa\kappa}
    +\sum_{\alpha\beta}
    C_\alpha^{{ (3)}*}\rho^{(0)}_{\alpha\beta}C_\beta^{{ (3)}}
    +2C_\kappa^{{(3)}}\,\mathrm{Re}
    \sum_\alpha C_\alpha^{{(3)}}\rho^{(0)}_{\kappa\alpha}.
\end{equation}

For the numerical evaluation of $p$ and $\rho^{(0)}$, we express the bubble annihilation operators in the orthonormal magnetic-Bloch basis,
\begin{equation}
    \gamma_{\sitepos m}=\sum_{\bk}
    \braket{\gamma_{\sitepos m}|\psi_{\bk}}c_{\bk},
\end{equation}
where $c_{\bk}$ are the corresponding annihilation operators and the overlaps are given by Eq.~\eqref{eq:app-normalized-bloch-overlap}. 
The same expansion applies to $\gamma_\kappa$ and allows us to evaluate both $p$ and $\rho^{(0)}$ from the two-body density matrix in this basis.

\subsection{Relation to the pair distribution function}
\label{app:pair_distribution}

We derive Eq.~\eqref{eq:doublon_pair_distribution_torus}, which relates the doublon probability to the pair distribution function at short distances. Restoring the Gaussian, gauge, and normalization factors in the local field of Eq.~\eqref{eq:app-local-field-torus}, the LLL-projected electronic annihilation field in the local frame at $\mathbf R$ is
\begin{equation}
    \widehat\psi(z)
    =\frac{u_{\sitepos}(z)}{\sqrt{2\pi\ell_B^2}}
    \sum_{m=0}^{\infty}
    \frac{s_{\sitepos m}}{\sqrt{m!}}
    \left(\frac{z-z_{\sitepos}}{\sqrt{2}\ell_B}\right)^m
    \gamma_{\sitepos m},
    \label{eq:app-normalized-local-field}
\end{equation}
where $|u_{\sitepos}(z)|^2=e^{-|z-z_{\sitepos}|^2/(2\ell_B^2)}$. To make the dependence on the center explicit, we write $p_{\sitepos}=||\gamma_{\sitepos 2}\gamma_{\sitepos 1}||^2_{GS}$, with $||A||^2_{GS} = \mathrm{Tr}(\rho_{GS}A^{\dagger}A)$. When the two bubbles are orthogonal $p_{\sitepos} = \langle n_{\mathbf R1}n_{\mathbf R2}\rangle$ is the doublon probability and $p_{\sitepos}=p$ at every lattice site, because $\rho_{GS}$ is invariant under magnetic translations. 

The one-particle and ordered two-particle densities are
\begin{align}
    \rho^{(1)}(\mathbf r)
    &=\langle\widehat\psi^\dagger(\mathbf r)
    \widehat\psi(\mathbf r)\rangle,\nonumber\\
    \rho^{(2)}(\mathbf r,\mathbf r')
    &=\langle\widehat\psi^\dagger(\mathbf r)
    \widehat\psi^\dagger(\mathbf r')
    \widehat\psi(\mathbf r')\widehat\psi(\mathbf r)\rangle,
    \label{eq:app-particle-densities}
\end{align}
where the expectation values are taken in the ground-state mixture on the torus. At the center,
$\widehat\psi(z_{\sitepos})=u_{\sitepos}(z_{\sitepos})s_{\sitepos 0}\gamma_{\sitepos 0}/\sqrt{2\pi\ell_B^2}$, and Eq.~\eqref{eq:app-average-orbital-occupation}, gives the one-particle density 
\begin{equation}
    \rho^{(1)}(\mathbf R)
    =\frac{|u_{\sitepos}(z_{\sitepos})|^2s^2_{\sitepos 0}}{2\pi \ell^2_B}\langle \gamma^{\dagger}_{\sitepos 0}\gamma_{\sitepos 0}\rangle=\frac{\nu s_{\sitepos 0}^2}{2\pi\ell_B^2}.
    \label{eq:app-density-at-center}
\end{equation}

Let $\zeta=r_x+ir_y$ and $r=|\zeta|$. The pair-removal field acting on any Laughlin ground state has no contributions from $m=0,1,2$, by Pauli exclusion and the local rules. Its leading term is thus
\begin{equation}
\widehat\psi(z_{\sitepos}+\zeta)\widehat\psi(z_{\sitepos})\ket{\Psi_a}
=\frac{u_{\sitepos}(z_{\sitepos}+\zeta)u_{\sitepos}(z_{\sitepos})}{2\pi\ell_B^2}
 \frac{s_{\sitepos 3}s_{\sitepos 0}}{\sqrt{3!}}
 \left(\frac{\zeta}{\sqrt{2}\ell_B}\right)^3
    \gamma_{\sitepos 3}\gamma_{\sitepos 0}\ket{\Psi_a}
    +\mathcal O((r/\ell_B)^4).
    \label{eq:app-leading-pair-removal}
\end{equation}
Taking the squared norm and averaging over the ground
states, the leading term of the ordered two-particle
density is
\begin{equation}
    \lim_{r\to0}
    \frac{\rho^{(2)}(\mathbf R,\mathbf R+\mathbf r)}{(r/\ell_B)^6}
    =\frac{s_{\sitepos 3}^2s_{\sitepos 0}^2}{48(2\pi\ell_B^2)^2}
    \|\gamma_{\sitepos 3}\gamma_{\sitepos 0}\|_{\mathrm{GS}}^2,
\end{equation}
where the factor $48$ arises from $2^3\,3!$. The pair cancellation on the torus in Eq.~\eqref{eq:app-torus-pair-cancellation} gives
\begin{equation}
    p_{\sitepos}=3\frac{s_{\sitepos 3}^2s_{\sitepos 0}^2}{s_{\sitepos 2}^2s_{\sitepos 1}^2}
    \|\gamma_{\sitepos 3}\gamma_{\sitepos 0}\|_{\mathrm{GS}}^2.
\end{equation}
On the plane, the central and third bubbles are
orthogonal, and this equation gives $p=3\langle n_0n_3\rangle$, which is Eq.~\eqref{eq:doublon_third_ring}. The two-particle density becomes
\begin{equation}
    \lim_{r\to0}
    \frac{\rho^{(2)}(\mathbf R,\mathbf R+\mathbf r)}{(r/\ell_B)^6}
    =\frac{s_{\sitepos 1}^2s_{\sitepos 2}^2p_{\sitepos}}{144(2\pi\ell_B^2)^2}.
\end{equation}
The coefficient is independent of the direction of approach, even if the finite-torus pair distribution function is anisotropic at finite separation.

In the pair distribution function $g_{\sitepos}(\mathbf r)$ of Eq.~\eqref{eq:pair_distribution}, $\rho^{(1)}(\mathbf R+\mathbf r)\to\rho^{(1)}(\mathbf R)$ as $r\to0$ by continuity. Dividing the two-particle density by the square of Eq.~\eqref{eq:app-density-at-center}, setting $\nu=1/3$, and writing $\bar g_{\sitepos}(r)$ for the average of $g_{\sitepos}(\mathbf r)$ over the direction of $\mathbf r$, we find
\begin{equation}
    p_{\sitepos}=16\frac{s_{\sitepos 0}^4}{s_{\sitepos 1}^2s_{\sitepos 2}^2}
    \lim_{r\to0}(\ell_B/r)^6\,\bar g_{\sitepos}(r),
    \label{eq:app-doublon-pair-distribution-torus}
\end{equation}
which is Eq.~\eqref{eq:doublon_pair_distribution_torus}
of the main text. In the planar limit $s_{\sitepos m}\to1$, it reduces to Eq.~\eqref{eq:doublon_pair_distribution}, $p=16\lim_{r\to0}(\ell_B/r)^6\, g(r)$.

\section{Global rules in the dual basis}

In this appendix, we show how the global rules on $A$ reduce the number of independent amplitudes. Global rule~1 leaves $3^{N_e}$ of them, global rule~2 leaves four on the 12- and 64-electron tori, and global rule~3 leaves three, one for each Laughlin state. We then describe how we reconstruct the amplitudes of these states numerically

\subsection{The first global rule}
\label{app:doublon_elimination}

Repeated use of global rule 1 expresses every doublon amplitude in terms of the $3^{N_e}$ singly occupied amplitudes. These amplitudes can be chosen freely only if the result is independent of which doublon we eliminate first. We derive the coefficients $D_{\mathbf R;\mathbf R'm}$ in Eq.~\eqref{eq:dual_global_rule} and show that every order gives the same result. We then show that the counts are the same when $\mathbf{k}_*$ is allowed.

For this first derivation we take the $3N_e$ bubbles on $A$ to be linearly independent (Appendix~\ref{app:bubble_completeness}). The duality condition in Eq.~\eqref{eq:dual_orbitals} then gives
\begin{equation}
\sum_\alpha\ket{\gamma_\alpha}\bra{\eta^\alpha}=\mathbf{1}_{\mathrm{LLL}}.
\label{eq:app-duals-from-overlap}
\end{equation}
Applying Eq.~\eqref{eq:app-duals-from-overlap} to the $m=3$ bubble at any site $\mathbf R$ of $A$ gives
\begin{equation}
    \ket{\gamma_{\mathbf R3}}
    =\sum_{\mathbf R'\in A}\sum_{m=0}^{2}
    \braket{\eta^{\mathbf R'm}|\gamma_{\mathbf R3}}
    \ket{\gamma_{\mathbf R'm}}.
    \label{eq:app-displaced-third-ring}
\end{equation}
We substitute the adjoint of this expansion into Eq.~\eqref{eq:app-torus-pair-cancellation}. The terms at $\mathbf R'=\mathbf R$ vanish by the Pauli principle and the local rules, which leaves global rule $1$ at $\mathbf R$,
\begin{equation}
    \left(\gamma_{\mathbf{R}2}\gamma_{\mathbf{R}1}
    +\sum_{\mathbf{R'}\neq \mathbf{R}}\sum_{m=0}^{2} D_{\mathbf{R};\mathbf{R}'m}\,\gamma_{\mathbf{R}'m}\gamma_{\mathbf{R}0}\right)
    \ket{\Psi}=0,
    \label{eq:app:intersite_cancellation_2}
\end{equation}
with the coefficients 
\begin{equation}
D_{\mathbf{R};\mathbf{R}'m}  = \sqrt{3}s\braket{\gamma_{\mathbf{R}3}|\eta^{\mathbf{R'}m}},
\end{equation}
where $s=s_3s_0/(s_2s_1)$ is evaluated at $\mathbf R$. Magnetic translations relate the bubbles at different sites, so $D_{\mathbf R;\mathbf R'm}$ depends only on $\mathbf R'-\mathbf R$, up to the phase of a translation by a torus period. When $\mathbf k_*$ is allowed, we translate Eq.~\eqref{eq:kappa_cancellation} from the origin to $\mathbf R=n_1\mathbf a_1+n_2\mathbf a_2$ instead. Since $T_{\mathbf R}\ket{\kappa_A}=(-1)^{n_1+n_2}\ket{\kappa_A}$, its $\gamma_\kappa$ term becomes $\sqrt3\,s\,(-1)^{n_1+n_2}C_\kappa\gamma_\kappa\gamma_{\mathbf R0}$ in the normalization of Eq.~\eqref{eq:app:intersite_cancellation_2}.

From any two orbital labels $i$, $j$ and the bubble determinant $\ket{\Phi_{\boldsymbol\beta}}$ of an ordered list $\boldsymbol\beta$ of the remaining $N_e-2$ labels [Eq.~\eqref{eq:bubble_determinant}], Eq.~\eqref{eq:dual_many_body_expansion} gives
\begin{equation}
\langle \Phi_{\boldsymbol\beta}|\gamma_j \gamma_i|\Psi\rangle = u_{(i,j,\boldsymbol\beta)}.
\label{eq:app-pair-matrix-element}
\end{equation}
Contracting Eq.~\eqref{eq:app:intersite_cancellation_2} with
$\bra{\Phi_{\boldsymbol\beta}}$ and applying Eq.~\eqref{eq:app-pair-matrix-element} to each pair of operators gives Eq.~\eqref{eq:dual_global_rule}. We impose this relation at every site of $A$.

Consider a configuration with doublons at two distinct sites $\mathbf R$ and $\mathbf R'$, and denote the remaining orbital labels by $\boldsymbol\beta$. When eliminating the doublon at $\mathbf R$ using Eq.~\eqref{eq:dual_global_rule}, all terms involving an orbital at $\mathbf R'$ vanish. Indeed, adding either bubble $m=1$ or $m=2$ at $\mathbf R'$ repeats an occupied label, while adding the central orbital violates the local rules. These terms also vanish if the doublon at $\mathbf R'$ is eliminated first, since its replacement contains the central label at $\mathbf R'$. The same holds with the two sites exchanged.

Eliminating both doublons therefore gives
\begin{equation}
    u_{(\mathbf R1,\mathbf R2,
    \mathbf R'1,\mathbf R'2,\boldsymbol\beta)}
    =
    \sum_{\alpha,\alpha'}
    D_{\mathbf R;\alpha}
    D_{\mathbf R';\alpha'}
    u_{(\mathbf R0,\alpha,
    \mathbf R'0,\alpha',\boldsymbol\beta)},
    \label{eq:app-two-doublon-elimination}
\end{equation}
where $\alpha$ and $\alpha'$ run over the orbital labels at sites other than $\mathbf R$ and $\mathbf R'$. Eliminating the doublons in the opposite order gives the same expression, since exchanging two pairs of fermionic labels requires four transpositions and therefore introduces no additional sign. Since the procedure terminates (Sec.~\ref{sec:doublon_reconstruction}), induction on the number of sites without a central label shows that the final expression is independent of the order of elimination. Every choice of the singly occupied amplitudes then defines coefficients that satisfy Eq.~\eqref{eq:dual_global_rule} for each doublon, because that doublon can be eliminated first.

The elimination is also compatible with the local rules. If $\boldsymbol\beta$ contains a label at $\mathbf R$, every term in Eq.~\eqref{eq:dual_global_rule} has either a repeated label or a forbidden pair, and both sides vanish. A forbidden pair at any other site remains forbidden.

When $\mathbf k_*$ is allowed, as for the array of Fig.~\ref{fig:CNO_LLL}(e,f), the sole relation among the bubbles is the vanishing signed sum of the $m=2$ bubbles. We use Eq.~\eqref{eq:completed_second_ring} to label amplitudes. Fix the central labels in a product of $N_e$ removals. At each occupied center the local rules eliminate both the $m=1$ and the $m=2$ bubble. If $r>0$ sites remain, the $m=2$ bubbles on these sites obey one signed relation. The corresponding signed sum of completed orbitals acts as $r\gamma_\kappa/\sqrt{N_e}$ in this product. These $r$ completed removals span the $r-1$ independent $m=2$ bubbles and $\gamma_\kappa$. Together with the $m=1$ bubbles on these sites they give $2r$ independent orbitals for the remaining $r$ electrons. Antisymmetry gives $\binom{2r}{r}$ amplitudes, including the single all-central amplitude when $r=0$. Summing over the choices of central sites reproduces Eq.~\eqref{eq:allowed_space_dimension} as an upper bound. The same sum fixes the coefficients with a $02$ pair. At an occupied center only the $\ket{\kappa_A}$ component of the completed orbital acts, as $(-1)^{n_1+n_2}\gamma_\kappa/\sqrt{N_e}$, and the signed sum expresses $\gamma_\kappa$ through the completed orbitals on the $r$ remaining sites.

Now impose global rule~1. Start with all central labels and proceed in decreasing order of their number. A $12$ pair of bubbles can be replaced by a $03$ pair, whose amplitude is already known because it contains one more central label. For fixed central and $m=1$ labels this leaves only $m=2$ bubbles on the remaining sites and $\gamma_\kappa$. As above, the signed relation holds on these sites up to terms already determined. If $r'>0$ sites remain, the $r'$ completed orbitals span the remaining directions by the same signed sum. Their antisymmetric product leaves just one amplitude. When no site remains the product is already fixed by its labels. Thus one label per site suffices, giving at most $3^{N_e}$ independent amplitudes.

For the reverse bound, keep $A$ fixed and vary the boundary twists. At nearby twists the bubbles are independent (Appendix~\ref{app:bubble_completeness}), so the preceding elimination gives $3^{N_e}$ amplitudes. The pair constraints depend continuously on the twists. Their rank cannot increase in the limit, so at least $3^{N_e}$ independent amplitudes remain. Applied to the local rules alone, the same argument shows that the count in Eq.~\eqref{eq:allowed_space_dimension} is also exact.

\subsection{Global rules 2 and 3}
\label{app:higher_pair_counts}

We first show that global rule~2 leaves four states on the 12- and 64-electron tori of Table~\ref{tab:lattice_constraints} and that global rule~3 leaves three. We then treat $N_e=3,4$, where the zero counting of Sec.~\ref{sec:three_center_of_mass_functions} does not suffice.

\emph{Global rule 2.} The three Laughlin states and the extra determinant of Sec.~\ref{sec:higher_derivatives_one_sublattice} obey the local rules and global rules~1 and~2. To show that there are no other states, we first pin all but four electrons to central bubbles. The remaining problem is small, and a numerical rank calculation gives exactly these four states for every choice of the four free sites.

We then free one site at a time. With $n>4$ free sites, let $\ket D$ be the determinant that fills the $n$ orbitals with double zeros at the free sites and triple zeros at the pinned sites. Suppose that $n-1$ free sites allow only the four states. A central removal at a free site $\mathbf R$ then turns any allowed state into a pinned Laughlin state plus a multiple of the determinant for the other free sites, which is proportional to $\gamma_{\mathbf R2}\ket D$. A second central removal annihilates this determinant. Since central removals anticommute and pinning is one-to-one on the Laughlin states [Eq.~\eqref{eq:pinning_isomorphism}], the Laughlin state is the same for every $\mathbf R$. Subtracting it leaves a state $\ket{\Psi'}$ with
\begin{equation}
    \gamma_{\mathbf R0}\ket{\Psi'}=c_{\mathbf R}\gamma_{\mathbf R2}\ket D.
    \label{eq:app-induction-remainder}
\end{equation}

It remains to show that $\ket{\Psi'}$ is a multiple of $\ket D$. We first remove $m=1$ electrons from $\ket{\Psi'}$ at two or more free sites. At each of these sites the $12$ and $13$ removals then vanish. Global rule~1 replaces the $12$ removal by the $03$ removal and global rule~2 replaces the $13$ removal by the $04$ removal. By Eq.~\eqref{eq:app-induction-remainder} the central removal leaves $\gamma_{\mathbf R2}\ket D$, which has no $m=1$ electron to remove at another site. The other electrons therefore avoid the bubbles $m=0,1,2,3$ at each of these sites and have fourth-order zeros there.

This leaves too few orbitals. Let $k\geq2$ be the largest number of sites at which $m=1$ electrons can be removed. The remaining $n-k$ electrons have fourth-order zeros at these $k$ sites, double zeros at the other $n-k$ free sites and triple zeros at the pinned sites. Of the $3N_e$ orbitals of the LLL, these zeros leave at most $n-2k$, or one if $n=2k$, fewer than the number of electrons. For $k=n$, the last electron removed would already have more than $N_\phi$ zeros. Hence $m=1$ electrons can be removed at one site at most.

After a single $m=1$ removal at $\mathbf R$, the remaining $n-1$ electrons have double zeros at every free site and thus occupy orbitals of $\ket D$. We can write $\gamma_{\mathbf R1}\ket{\Psi'}=a\ket D$, where $a$ removes one electron from these orbitals. With Eq.~\eqref{eq:app-induction-remainder}, global rules~1 and~2 at $\mathbf R$ [Eqs.~\eqref{eq:app-torus-pair-cancellation} and~\eqref{eq:app-higher-wronskian-derivatives}] become
\begin{equation}
\begin{aligned}
    \left(\gamma_{\mathbf R2}\,a+\sqrt3\,s\,c_{\mathbf R}\,\gamma_{\mathbf R3}\gamma_{\mathbf R2}\right)\ket D&=0,\\
    \left(\gamma_{\mathbf R3}\,a+s'c_{\mathbf R}\,\gamma_{\mathbf R4}\gamma_{\mathbf R2}\right)\ket D&=0,
\end{aligned}
\label{eq:app-induction-rules}
\end{equation}
with $s'=s_4s_0/(s_3s_1)$. The orbitals of $\ket D$ include zeros of order two, three and four at $\mathbf R$, so $\gamma_{\mathbf R2}$, $\gamma_{\mathbf R3}$ and $\gamma_{\mathbf R4}$ remove independent electrons from it. The first line then requires $a=\sqrt3\,s\,c_{\mathbf R}\gamma_{\mathbf R3}+b\,\gamma_{\mathbf R2}$ with a constant $b$. In the second line the $32$ and $42$ removals cannot cancel each other, so $b=c_{\mathbf R}=0$. No electron of $\ket{\Psi'}$ can then be removed from an $m=0$ or $m=1$ bubble at a free site. All $n$ electrons fill the $n$ orbitals of $\ket D$, so $\ket{\Psi'}$ is a multiple of $\ket D$. Repeating this step until no electron is pinned gives the four states.

\emph{Global rule 3.} After global rule~2, any allowed state is a Laughlin state plus $c\ket{D_A}$, where $\ket{D_A}$ is the extra determinant and $c$ a constant. The Laughlin states satisfy global rule~3, so the rule acts only on $\ket{D_A}$. Its orbitals have at least double zeros at every site of $A$, so the $05$ and $14$ removals vanish. On the torus, global rule~3 at $\mathbf R$ reduces to
\begin{equation}
    2s_3s_2\,c\,\gamma_{\mathbf R3}\gamma_{\mathbf R2}\ket{D_A}=0.
    \label{eq:app-rule-three-determinant}
\end{equation}
The $23$ removal is nonzero. Double zeros at every site of $A$ prescribe $2N_e$ of the $3N_e$ zeros and leave $N_e$ orbitals. Requiring a third zero at $\mathbf R$ leaves $N_e-1$ of them, and a fourth leaves $N_e-2$. For $N_e\geq3$ the determinant thus contains one orbital with exactly a double zero at $\mathbf R$ and one with exactly a triple zero. The removal takes out these two electrons and leaves a nonzero determinant of the other $N_e-2$. Equation~\eqref{eq:app-rule-three-determinant} therefore gives $c=0$, and only the three Laughlin states remain.

\emph{Three and four electrons.} For $N_e=4$, the five zeros at each site of $A$ and the double zeros at the other two electrons exhaust the $2N_\phi=24$ zeros of the pair Wronskian. The boundary conditions fix the sum of their positions, but this sum changes when one of the other electrons moves. The Wronskian therefore vanishes.

For $N_e=3$, one zero is left. With the pair at $z$ and the third electron at $w$, the boundary conditions place it at $z=c-2w$, with a constant $c$. It meets the third electron at the nine points of the torus where $3w=c$, modulo the periods. At least one of them, $w_0$, is not in $A$. Near $w_0$ we divide the holomorphic wavefunction by $(z_1-z_2)(z_1-z_3)(z_2-z_3)$. With two electrons at $z$ and one at $w$, the quotient is proportional to $(w-w_0)^p\,[(z-w_0)+2(w-w_0)]$ at leading order, with an integer $p\geq0$. The quotient is symmetric in the three electrons, so at $z=w$ its derivative with respect to $z$ must be twice that with respect to $w$. This requires $1=2(3p+2)$, which no integer satisfies. The Wronskian therefore vanishes. For three electrons on the $3\times3$ torus at zero boundary twists, a direct rank calculation gives the nine states of Table~\ref{tab:lattice_constraints} after global rule~2.

\subsection{Numerical reconstruction of bubble amplitudes}
\label{app:numerical_bubble_reconstruction}

For the calculations in Table~\ref{tab:pair_reconstruction_times}, we use linearly independent bubbles. We fix $N_e-2$ central occupations on $A$ and leave two sites free. The two remaining electrons can occupy the sites separately in nine ways or form a doublon on either site, leaving the other empty. Global rules $1$ through $4$ at the two free sites give eight equations for these eleven amplitudes. Eliminating the two doublon amplitudes and the four amplitudes with both electrons in bubbles $m=1$ and $m=2$ leaves two relations per pair of sites. Collecting them for all pairs gives a reduced system for $ 1+2N_e$ unknowns, the all-central amplitude and two single-bubble amplitudes per site, with three independent solutions. Back substitution then gives the four amplitudes with one bubble electron at each of two sites, for a total of
\begin{equation}
1+2N_e+4\binom{N_e}{2}=1+2N_e^2
\label{eq:reconstructed_ring_count}
\end{equation}
amplitudes per state with one electron per site and at most two electrons in bubbles $m=1$ and $m=2$. We count these amplitudes in the dual basis of a single sublattice $A$. The local rules and global rules~1--4 on $A$ suffice to reconstruct them. Repeating the elimination with bubble $m=1$ and $m=2$ occupations among the fixed labels, in order of increasing number of these labels, yields the remaining singly occupied amplitudes. Global rule~1 expresses any amplitude with a doublon at one of the fixed sites through amplitudes with fewer $m=1$ and $m=2$ labels, which are already known.

\section{The Laughlin states on the torus}
\label{app:laughlin_states_torus}

In this appendix, we derive the center-of-mass functions of the Laughlin states and their relation to the dual orbitals, and then the action of magnetic translations on them.

\subsection{Analytical reconstruction of the Laughlin liquid}
\label{app:analytical_reconstruction}

We first establish the boundary conditions of the
center-of-mass factor introduced in
Eq.~\eqref{eq:dual_theta_factorization}.
For this purpose, denote the product of prescribed
zeros at the pinned centers by, where electrons $j=2,\dots,N_e$ sit at $z_j=z_{\mathbf{R}_j}$, by
\begin{equation}
    J_{\sitepos}(z)=
    \prod_{j=2}^{N_e}
    \vartheta_1\left(
        \frac{z-z_j}{L_1}\middle|\torustau
    \right)^3.
\end{equation}
The holomorphic part $h_{\mathbf R m}(z)$ of the dual orbital vanishes to at least third order at each $z_j$ [Eq.~\eqref{eq:zeros_orbital_exclusion} with $q=3$, Sec.~\ref{sec:dual_representation_global_constraints}]. Since the odd theta function has a simple zero at the origin, the ratio $h_{\mathbf R m}/J_{\mathbf R}$ is regular at each pinned position. The holomorphic part of each dual orbital can then
be written as $h_{\sitepos m}(z)=F_m(Z)J_{\sitepos}(z)$, where
$Z=z+\sum_{j=2}^{N_e}z_j$.

For the product of pair factors $J_{\mathbf R}(z)$, the quasi-periodicity of the odd theta function
gives
\begin{align}
    J_{\sitepos}(z+L_1)
    &=\sigma J_{\sitepos}(z),
    \nonumber\\
    J_{\sitepos}(z+L_2)
    &=\sigma
    \exp\left\{
    -3\pi i\left[
    (N_e-1)(2z/L_1+\torustau)
    -\frac{2}{L_1}\sum_{j=2}^{N_e}z_j
    \right]\right\}J_{\sitepos}(z),
\end{align}
where $\sigma=(-1)^{N_e-1}$.
Dividing the single-particle boundary conditions
in Eq.~\eqref{eq:app-holomorphic-boundary-conditions}
at zero twists by these factors, and using
$N_\phi=3N_e$, directly gives the center-of-mass
boundary conditions in Eq.~\eqref{eq:com_boundary_conditions}.

The boundary conditions on $F_m$ in Eq.~\eqref{eq:com_boundary_conditions} define a degree-three theta-function
space. By the same Fourier-coefficient argument used
in Appendix~\ref{app:bubble_completeness}, its dimension
is three. In the Fourier expansion of $F_m(Z)$ we have $d=3$, $\alpha=\epsilon$ and $C_2=\sigma$. Denoting the coefficient of $e^{2\pi i(n+\epsilon)Z/L_1}$ by $b_n$, we find
\begin{equation}
    b_{n+3}=\sigma e^{i\pi\tau[2(n+\epsilon)+3]}b_n .
    \label{eq:app-com-fourier-recurrence}
\end{equation}
For each $a=0,1,2$, set $n=3k+a$ with $k\in\mathbb Z$. The recurrence gives
\begin{equation}
    b_n\propto\exp\!\left[\frac{i\pi\tau}{3}(n+\epsilon)^2
        +\frac{2\pi i\epsilon}{3}(n+\epsilon)\right].
    \label{eq:app-com-fourier-sequence}
\end{equation}
The proportionality constant is free for each $a$. Setting it to one and summing the harmonics in that sequence gives the series in Eq.~\eqref{eq:theta-function-convention} with first characteristic $(a+\epsilon)/3$, second characteristic $\epsilon$, argument $3Z/L_1$ and modulus $3\tau$. The functions $\Theta_a(Z)$ introduced in
Eq.~\eqref{eq:com_theta_functions} satisfy the required
boundary conditions and are linearly independent,
since they have distinct eigenvalues under
$Z\to Z+L_1/3$.
They therefore form a basis of this space.

To determine the combinations associated with the
dual orbitals, we insert $F_m(Z)=\sum_a c_{am}\Theta_a(Z)$ into Eq.~\eqref{eq:dual_theta_factorization}. For each $a$, the corresponding term in the wavefunction, without its coefficient, is
\begin{equation}
    e^{-y^2/(2\ell_B^2)}J_{\mathbf R}(z)\Theta_a(Z).
    \label{eq:app-conditional-theta-orbital}
\end{equation}
The product $J_{\mathbf R}$ supplies a triple zero at each pinned position, so all three overlaps there vanish. At $\mathbf R$ we use the local Taylor expansion of Appendix~\ref{app:periodized_bubbles}. We divide by the translated planar central orbital, with holomorphic part $q_{\mathbf{R}}(z)$ [Eq.~\eqref{eq:app-local-central-frame}]. This removes the Gaussian and the local magnetic phase. The matrix element $(\mathsf G_{\mathbf R})_{m'a}$ is the overlap of bubble $m'$ at $\mathbf R$ with this term. Unfolding the periodized bubble as in Eq.~\eqref{eq:app-bubble-unfolding} gives
\begin{equation}
    M_{m'a}
    =\frac{(\sqrt{2}\ell_B)^{m'}}
    {\sqrt{m'!}\,s_{\mathbf R m'}}
    \left.\partial_z^{m'}\!
    \left[\frac{J_{\mathbf R}(z)\Theta_a(Z)}{q_{\mathbf R}(z)}\right]\right|_{z=z_{\mathbf R}} .
    \label{eq:local_com_overlap_matrix}
\end{equation}
Each column gives the value and the first two derivatives of a single ratio, with the normalization of each bubble included. 

For a conditional orbital with center-of-mass factor $\sum_a c_a\Theta_a(Z)$, the three bubble amplitudes are $u(m',0,\ldots,0)=\sum_a M_{m'a}c_a$. To obtain $\ket{\eta^{\mathbf R m}}$, duality requires these amplitudes to be $\delta_{m'}^{\,m}$. Solving for $c_{am}$ gives
\begin{equation}
    F_m(Z)=\sum_{a=0}^2\Theta_a(Z)(M^{-1})_{am}.
    \label{eq:dual_com_transformation}
\end{equation}
A nonzero vector in the kernel of $M$ would give a nonzero
linear combination of the three products above
orthogonal to all three bubbles at $\sitepos$.
By construction, this orbital would also be orthogonal
to the first three bubbles at every other center.
This contradicts the completeness of the bubble basis, which holds when $\mathbf{k}_*$ is not allowed.
Hence $M$ is invertible, and the duality condition
uniquely determines the combinations in
Eq.~\eqref{eq:dual_com_transformation}. When $\mathbf k_*$ is allowed, this orbital exists and is $\ket{\kappa_A}$, so $\ket{\kappa_A}$ replaces $\ket{\eta^{\mathbf R2}}$ as the third basis state of $\mathcal K_{\mathbf R}$, and the last row of $M$ becomes the overlap with $\ket{\kappa_A}$ (Sec.~\ref{sec:laughlin_states_on_torus}).

For a many-electron zero mode, the pair factors can be extracted without fixing any electron positions.
Denote the product of pair factors in
Eq.~\eqref{eq:many_body_factorization} by $J(\{z_i\})$.
Since a zero mode vanishes cubically at every
particle coincidence, the quotient
$H(\{z_i\})=f(\{z_i\})/J(\{z_i\})$ is holomorphic.
Because $f(\{z_i\})$ is divisible by the cubic factor of each pair, this also holds when several pairs coincide.

As a function of any single coordinate $z_i$, the pair product $J(\{z_i\})$ is proportional to $J_{\sitepos}(z_i)$ with the pinned centers replaced by the other electron coordinates. The calculation above therefore applies to each coordinate, and shows that $H(\{z_i\})$ acquires precisely the multipliers in
Eq.~\eqref{eq:com_boundary_conditions}, now with $Z=\sum_i z_i$, when any
one coordinate is translated. These multipliers depende only on $Z$, so by the argument below Eq.~\eqref{eq:many_body_factorization} $H$ is a function of $Z$ alone.

Every zero mode of $V_1$ at $N_\phi=3N_e$ thus has the form
given in Eq.~\eqref{eq:many_body_factorization},
with a center-of-mass factor belonging to the
span of the three theta functions in Eq.~\eqref{eq:com_theta_functions}.
Conversely, multiplying any function in this space
by $J(\{z_i\})$ produces an antisymmetric LLL
wavefunction with the required boundary conditions
and cubic pair zeros.

Fixing the coordinates $z_j$ at the centers $\mathbf R_j$ for $j\geq2$ the zero mode $f_m$ with $H=F_m(Z)$
\begin{equation}
    f_m(z,z_2,\ldots,z_{N_e})
    =
    h_{\sitepos m}(z)
    \prod_{2\leq i<j\leq N_e}
    \vartheta_1\left(
        \frac{z_i-z_j}{L_1}\middle|\torustau
    \right)^3.
\end{equation}
The remaining product is nonzero because the
pinned centers are distinct, and is independent of
$m$. The Gaussian factors and the normalization of
the central bubbles contribute only a further common
nonzero scalar.

Thus every orbital in $\mathcal K_{\mathbf R}$
has a corresponding Laughlin zero mode.
Conversely, varying the remaining electron coordinate
determines the center-of-mass function over the
entire torus, so two different zero modes cannot
give the same conditional orbital.
This establishes the isomorphism in
Eq.~\eqref{eq:pinning_isomorphism} and hence the
three-dimensionality of the Laughlin ground space.

\subsection{Magnetic translations}
\label{app:magnetic_translations}

We derive the action of the elementary many-electron
magnetic translations on the center-of-mass functions
introduced in Sec.~\ref{sec:three_center_of_mass_functions} used in Sec.~\ref{sec:projective_magnetic_translations}.
We use the magnetic translation conventions established
in Appendix~\ref{app:ll-gauge}.

Consider a simultaneous magnetic translation of all
electrons by $\mathbf l$, with complex representation
$l=l_x+il_y$. Using
Eq.~\eqref{eq:app-ll-magnetic-translation-explicit}
and extracting the common Landau-gauge Gaussian,
the holomorphic part of the many-electron wavefunction
transforms as
\begin{equation}
    f(\{z_i\})
    \longmapsto
    e^{\frac{il_y}{\ell_B^2}(Z+N_el/2)}
    f(z_1+l,\ldots,z_{N_e}+l),
    \label{eq:app-many-body-holomorphic-translation}
\end{equation}
where $Z=\sum_i z_i$.

Since the pair factors in
Eq.~\eqref{eq:many_body_factorization} depend only on
relative coordinates, they remain unchanged under
this simultaneous translation. The translation
therefore acts entirely on the center-of-mass factor, replacing $F(Z)$ by $F(Z+N_el)$ with the same prefactor.

For the elementary translations defined in
Eq.~\eqref{eq:many_body_magnetic_translations},
we have $l=L_i/N_\phi$.
By Eq.~\eqref{eq:app-ll-magnetic-algebra}, these translations commute with the boundary translations $t(\mathbf L_j)$ of each electron and therefore preserve the magnetic boundary conditions. Since they also preserve the cubic pair zeros, they map the ground-state space onto itself.
Using $N_\phi=3N_e$, choosing $L_1$ real, and using
$L_1\operatorname{Im}L_2=2\pi\ell_B^2N_\phi$,
the corresponding action on the center-of-mass
functions is
\begin{align}
    \hat T_1:\quad F(Z)
    &\longmapsto F(Z+L_1/3),
    \nonumber\\
    \hat T_2:\quad F(Z)
    &\longmapsto
    e^{\frac{2\pi i}{L_1}(Z+L_2/6)}
    F(Z+L_2/3).
    \label{eq:app-com-magnetic-translations}
\end{align}

At zero boundary twists, we apply the translations in Eq.~\eqref{eq:app-com-magnetic-translations}
to the theta functions $\Theta_a(Z)$ defined in
Eq.~\eqref{eq:com_theta_functions} and obtain
\begin{align}
    \hat T_1 \Theta_a
    &=e^{2\pi i(a+\epsilon)/3}\Theta_a,
    \nonumber\\
    \hat T_2 \Theta_a
    &=e^{-2\pi i\epsilon/3}\Theta_{a+1},
    \label{eq:app-com-translation-action}
\end{align}
where the index $a$ is understood modulo three. In the second relation, the shift by $L_2/3$ raises the upper characteristic of $\Theta_a$ by $1/3$, and the accompanying $Z$-dependent factor cancels the prefactor in Eq.~\eqref{eq:app-com-magnetic-translations}.
These relations reproduce the magnetic translation algebra in
Eq.~\eqref{eq:many_body_translation_algebra}, and the three functions $\Theta_a$ realize, up to phases, the states in Eq.~\eqref{eq:translation_ground_states} with $K=\epsilon N_e$ for $a=0$.
When $N_1$ and $N_2$ are multiples of three, the sublattice translations $\hat T_1^{N_2}$ and $\hat T_2^{N_1}$ in Eq.~\eqref{eq:sublattice_translations} multiply every $\Theta_a$ by the common phases $e^{2\pi i\epsilon N_2/3}$ and $e^{-2\pi i\epsilon N_1/3}$, respectively, and therefore act as scalars on the ground-state space.

\begin{table}[t]
\caption{\textbf{Time to compute bubble amplitudes for the Laughlin triplet (ms).}
In the dual basis of $A$, we recover amplitudes with at most two sites labeled $m=1$ or $m=2$ (left) or all singly occupied amplitudes (right). Times include setup, solution and reconstruction for all three states. We give the median of seven runs after warm-up on one Apple M3 Ultra core. A dash marks an unmeasured time. For the full reconstruction, ``$A$ with $V_1$'' uses the $V_1$ pair constraints to determine the amplitudes with at most two sites labeled $m=1$ or $m=2$, then recovers the rest recursively using the global rules on $A$. The $A,B,C$ calculation uses only the local rules on all three sublattices.}
\label{tab:pair_reconstruction_times}
\centering
\setlength{\tabcolsep}{2pt}
\renewcommand{\arraystretch}{1.0}
\small
\noindent\begin{tabular*}{\columnwidth}{@{\extracolsep{\fill}}lrrrr@{}}
\toprule
Unknowns per solve & \multicolumn{2}{c}{$1+2N_e$} & \multicolumn{2}{c}{$1+2N_e^2$}\\
Recovered per state & \multicolumn{2}{c}{$1+2N_e^2$} & \multicolumn{2}{c}{$3^{N_e}$}\\
\cmidrule(lr){2-3}\cmidrule(lr){4-5}
$N_e$ & $A$ & $A,B,C$ & $A$ with $V_1$ & $A,B,C$ \\
\midrule
$4$  & $1.04$ & $0.84$ & $3.60$ & $3.66$ \\
$5$  & $1.44$ & $1.08$ & $7.34$ & $7.36$ \\
$6$  & $1.96$ & $1.46$ & $13.56$ & $14.79$ \\
$12$ & $6.88$ & $5.25$ & $4\,059$ & $4\,182$ \\
$64$ & $190.84$ & $309.74$ & \textemdash & \textemdash \\
$256$ & $3\,515$ & $13\,192$ & \textemdash & \textemdash \\
\bottomrule
\end{tabular*}
\end{table}

\section{Fractionalization and the Hall response}
\label{app:fractionalization}

In this appendix, we establish the correspondence
between the three orbital exclusions left by a removed
electron and three independently movable quasiholes.
We then derive the minimum magnetic flux required to
accommodate electrons satisfying the Laughlin pair
constraints, and the resulting balance between quasiholes, electrons and flux quanta in Eq.~\eqref{eq:defect_balance}.

\subsection{Electron removal and quasihole formation}
\label{app:quasihole_formation}

The three orbital exclusions in
Eq.~\eqref{eq:electron_removal} impose a cubic zero
at $\mathbf R$ in every remaining electron coordinate.

By Eq.~\eqref{eq:app-torus-zeros-orbital-exclusion}, which holds for any center, a simple zero at $\mathbf R_h$ excludes the central bubble at that position, while a double or triple zero excludes the first two or three bubbles.
The counting argument of
Appendix~\ref{app:bubble_completeness}
applies to any three prescribed zeros, including
their multiplicities. For $N_\phi>3$, these impose
three independent constraints irrespective of
their positions. The space of excluded orbitals therefore remains three-dimensional and changes continuously as the cubic zero at $\mathbf{R}$ is separated into simple zeros at $\mathbf{R}_{h}$, with $h=1,2,3$.

To show that separating the three quasihole zeros is compatible
with the many-electron Laughlin correlations,
we construct the corresponding zero modes explicitly.
Consider $N$ electrons at magnetic flux
\begin{equation}
    N_\phi=3N+n_{\mathrm{qh}},
\end{equation}
where $n_{\mathrm{qh}}$ is the number of prescribed
quasiholes.
Let $w_h=R_{h,x}+iR_{h,y}$ denote their complex positions and
define
\begin{equation}
    \mathcal Z
    =
    Z+\frac{1}{3}
    \sum_{h=1}^{n_{\mathrm{qh}}}w_h,
    \qquad
    Z=\sum_{i=1}^{N}z_i.
\end{equation}
The holomorphic part of the wavefunction is then~\cite{Greiter_2016}
\begin{equation}
    f_{\mathrm{qh}}(\{z_i\};\{w_h\})
    =
    F(\mathcal Z)
    \prod_{i<j}
    \vartheta_1\left(
        \frac{z_i-z_j}{L_1}\middle|\torustau
    \right)^3
    \prod_{i=1}^{N}
    \prod_{h=1}^{n_{\mathrm{qh}}}
    \vartheta_1\left(
        \frac{z_i-w_h}{L_1}\middle|\torustau
    \right).
    \label{eq:app-quasihole-wavefunction}
\end{equation}
The full wavefunction is obtained by restoring
the Landau-gauge Gaussian at the corresponding
magnetic field.

We now determine the boundary conditions on $F$.
Under translation of one electron coordinate by
$L_2$, its quasihole factors acquire the multiplier
\begin{equation}
    (-1)^{n_{\mathrm{qh}}}
    \exp\left\{
    -i\pi\left[
        n_{\mathrm{qh}}(2z_i/L_1+\torustau)
        -\frac{2}{L_1}\sum_h w_h
    \right]\right\}.
\end{equation}
Combining this multiplier with those of the pair
factors derived in
Appendix~\ref{app:analytical_reconstruction},
we find that at zero boundary twists the required
single-electron boundary conditions are recovered
provided
\begin{align}
    F(\mathcal Z+L_1)
    &=\sigma_{\mathrm{qh}}F(\mathcal Z),
    \nonumber\\
    F(\mathcal Z+L_2)
    &=
    \sigma_{\mathrm{qh}}
    e^{-3\pi i(2\mathcal Z/L_1+\torustau)}
    F(\mathcal Z),
    \label{eq:app-quasihole-com-boundaries}
\end{align}
where
$\sigma_{\mathrm{qh}}=(-1)^{N-1+n_{\mathrm{qh}}}$.
These conditions define a three-dimensional space
of center-of-mass theta functions, by the same argument as
in Appendix~\ref{app:analytical_reconstruction}.

The dependence of $\mathcal Z$ on
the quasihole positions compensates for the changes
in the boundary multipliers of the quasihole
factors. The positions $w_h$ can therefore
be varied independently while preserving the
magnetic boundary conditions.

For electron removal at fixed flux, we have
$N=N_e-1$ and $n_{\mathrm{qh}}=3$.
When the three quasiholes coincide at $z_{\sitepos}$,
Eq.~\eqref{eq:app-quasihole-wavefunction} reduces to
\begin{equation}
    f_{\mathrm{qh}}(\{z_i\};z_{\sitepos},z_{\sitepos},z_{\sitepos})
    =
    f(z_1,\ldots,z_{N_e-1},z_{\sitepos}),
\end{equation}
where $f$ is the $N_e$-electron Laughlin wavefunction
with the same center-of-mass factor, since $\sigma_{qh}=(-1)^{N_e-1}$ and $\mathcal{Z}$ is then the sum of all $N_e$ coordinates.
By the evaluation property of the central bubble,
this is precisely the state obtained by removing
an electron with $\gamma_{\sitepos 0}$, up to normalization
and an overall phase.

Separating the three quasiholes created by electron removal gives a continuous
family of wavefunctions that retain the cubic
zeros between every pair of electrons.
They therefore remain zero modes of $V_1$. Each member vanishes at every $w_{h}$ in all electron coordinates, and hence satisfies Eq.~\eqref{eq:separated_quasiholes}.

\subsection{Minimum magnetic flux and the St\v{r}eda response}
\label{app:streda_response}

Equation~\eqref{eq:app-quasihole-wavefunction}
constructs zero modes with prescribed quasiholes
at $N_\phi=3N+n_{\mathrm{qh}}$.
We now establish that this is the minimum magnetic
flux compatible with the corresponding zeros
on the torus.

Consider a nonzero $N$-electron LLL wavefunction,
with $N\geq2$, satisfying the cubic-zero condition
at every pair coincidence.
We vary two electronic coordinates in opposite
directions,
\begin{equation}
    z_1=z_1^{(0)}+t,
    \qquad
    z_2=z_2^{(0)}-t,
\end{equation}
keeping the remaining coordinates fixed at generic
positions.
The initial configuration is chosen such that the wavefunction is nonzero at $t=0$, so that the resulting holomorphic function $G(t)$ does not vanish identically.

Using the single-particle boundary conditions
in Eq.~\eqref{eq:app-holomorphic-boundary-conditions},
we obtain, for any boundary twist,
\begin{align}
    G(t+L_1)&=G(t),
    \nonumber\\
    G(t+L_2)
    &=
    \exp\left\{
        -2\pi iN_\phi
        \left[
        \frac{2t+z_1^{(0)}-z_2^{(0)}}{L_1}
        +\torustau
        \right]
    \right\}G(t).
\end{align}
By the argument principle, as in Appendix~\ref{app:bubble_completeness}, $G(t)$ has precisely $2N_\phi$ zeros on
the torus, counted with multiplicity.

The two moving electrons coincide whenever
\begin{equation}
    2t\equiv z_2^{(0)}-z_1^{(0)}
    \pmod{\Lambda},
\end{equation}
where $\Lambda=\mathbb ZL_1+\mathbb ZL_2$.
There are four distinct solutions to this equation
on the torus.
Since each coincidence imposes a zero of at least third order,
these four solutions contribute at least twelve zeros.

Each moving electron additionally coincides once
with each of the $N-2$ fixed electrons,
contributing at least a further $6(N-2)$ zeros.
If $n_{\mathrm{qh}}$ quasihole zeros are prescribed
in every electronic coordinate, these contribute
an additional $2n_{\mathrm{qh}}$ zeros, counted
with multiplicity. For generic fixed coordinates, the zeros from these different sources occur at different values of $t$.
The total number of prescribed zeros must
therefore satisfy
\begin{equation}
    2N_\phi
    \geq
    12+6(N-2)+2n_{\mathrm{qh}},
\end{equation}
which gives
\begin{equation}
    N_\phi\geq3N+n_{\mathrm{qh}}.
    \label{eq:global_electronic_compatibility}
\end{equation}
In the absence of quasiholes, this establishes
Eq.~\eqref{eq:maximum_laughlin_filling}.
The bound is saturated by the Laughlin wavefunctions
constructed in Appendix~\ref{app:analytical_reconstruction} and, for $n_{\mathrm{qh}}>0$, by Eq.~\eqref{eq:app-quasihole-wavefunction}. If every pair zero were at least fifth order, the same count without quasiholes would give $2N_\phi\geq20+10(N-2)$, or $N_\phi\geq5N$. The cubic pair weight therefore cannot vanish everywhere at $\nu=1/3$ (Sec.~\ref{sec:local_occupation_probabilities}).

The largest number of quasiholes that $N$ electrons can accommodate at flux $N_\phi$ is therefore
\begin{equation}
    N_{\mathrm{qh}}=N_\phi-3N.
    \label{eq:app-quasihole-number}
\end{equation}
Each flux quantum added at fixed electron number allows one further quasihole, and each electron removed at fixed flux leaves three. This gives Eq.~\eqref{eq:defect_balance} with $k=1$ and $r=3$.

When we insert three flux quanta starting from $N_{\phi}=3N_e$ the flux equals $3(N_e+1)$, and a Laughlin state with $N_e+1$ electrons
exists at the new magnetic field.

Pinning one of the $N_e+1$ electrons
at $\mathbf R$ produces an $N_e$-electron state
with three coincident quasihole zeros at that
position, as shown above. The two states share the same center-of-mass factor $F$, which determines each of them. The correspondence is therefore one to one. To recover the Laughlin state we let the position of the three recombined quasiholes become the coordinate of the additional electron. This restores the pair factors between that electron and all the others, as illustrated in Fig.~\ref{fig:fractionalization}(b).

\end{document}